\newif\ifarxiv
\arxivtrue 
\ifarxiv
  \documentclass[11pt,onecolumn,journal]{IEEEtran}
  \usepackage[letterpaper,margin=1in,footskip=28pt]{geometry}
\else
  \documentclass[10pt,journal]{IEEEtran}
\fi
\usepackage[T1]{fontenc}
\usepackage{amsmath,amssymb}
\usepackage{newtxtext,newtxmath}
\usepackage{cite,booktabs}
\usepackage{microtype}
\usepackage[hidelinks]{hyperref}
\hypersetup{pdftitle={The Zhang--Yeung Inequality via Convexity and Optimal Transport},
  pdfsubject={Information inequalities},pdfauthor={Fan Cheng, Raymond W. Yeung, Yun Shen, Kenneth W. Shum, Sheng Yang, and Lin Zhou}}
\newtheorem{theorem}{Theorem}
\newtheorem{lemma}{Lemma}
\newtheorem{proposition}{Proposition}
\newtheorem{corollary}{Corollary}
\renewcommand{\Pr}{\operatorname{Pr}}
\newcommand{\E}{\mathbb E}

\newcommand{\cX}{\mathcal X}
\newcommand{\mP}{\mathbf P}
\newcommand{\mW}{\mathbf W}
\newcommand{\mR}{\mathbf R}
\newcommand{\mM}{\mathbf M}
\newcommand{\mD}{\mathbf D}
\newcommand{\mQ}{\mathbf Q}
\newcommand{\vq}{\mathbf q}
\newcommand{\vr}{\mathbf r}
\newcommand{\vl}{\boldsymbol{\lambda}}

\newcommand{\post}{\boldsymbol{\eta}}
\newcommand{\Dkl}[2]{D(#1\Vert #2)}
\newcommand{\TC}{\operatorname{TC}}
\newcommand{\supp}{\operatorname{supp}}
\newcommand{\given}{\mid}
\newcommand{\eqn}[1]{\eqref{eq:#1}}
\newcommand{\el}[1]{\label{eq:#1}}

\newcommand{\wtW}{\widetilde{\mathbf W}}
\newcommand{\steprel}[2]{\mathrel{\overset{\text{\normalfont\scriptsize(#1)}}{#2}}}
\newcommand{\se}[1]{\steprel{#1}{=}}
\newcommand{\slt}[1]{\steprel{#1}{\le}}
\newcommand{\sgt}[1]{\steprel{#1}{\ge}}
\newcommand{\why}[1]{\textup{(#1)}\nobreak\ }
\newcommand{\rowt}{\mathbf q^{(t)}}
\newcommand{\rowa}{\mathbf q^{(a)}}

\newcommand{\side}{\{A,B\}}
\newcommand{\inp}{\{C,D\}}
\newcommand{\ir}{[\vr]_{cd}}

\newcommand{\prfhead}[1]{\par\smallskip\noindent\emph{#1.}\enspace}
\newcommand{\prfquestion}[1]{\par\smallskip\noindent\emph{#1}\enspace}
\begin{document}
\interdisplaylinepenalty=10000
\ifarxiv\postdisplaypenalty=9500\else\postdisplaypenalty=100\fi
\ifarxiv
  \pagestyle{plain}
  \raggedbottom
  \clubpenalty=10000\widowpenalty=10000
\fi
\title{The Zhang--Yeung Inequality via\\Convexity and Optimal Transport}
\author{Fan~Cheng, Raymond~W.~Yeung, Yun~Shen,\ifarxiv\\\else\space\fi%
Kenneth~W.~Shum, Sheng~Yang, and~Lin~Zhou%
\thanks{Fan Cheng is with the School of Cryptology, East China Normal
University, Shanghai 200062, China. He is also with the Department of
Computer Science and Engineering, Shanghai Jiao Tong University,
Shanghai, China (\mbox{e-mail:} \href{mailto:chengfan85@gmail.com}{\mbox{chengfan85@gmail.com}}).}%
\thanks{Raymond W. Yeung is with the Institute of Network Coding and
the Department of Information Engineering, The Chinese University of
Hong Kong, N.T., Hong Kong (\mbox{e-mail:} \href{mailto:whyeung@ie.cuhk.edu.hk}{\mbox{whyeung@ie.cuhk.edu.hk}}).}%
\thanks{Yun Shen is with Sagehas Capital, Shanghai 200232, China
(\mbox{e-mail:} \href{mailto:yun.shen3@gmail.com}{\mbox{yun.shen3@gmail.com}}).}%
\thanks{Kenneth W. Shum is with the School of Science and Engineering,
The Chinese University of Hong Kong (Shenzhen), Shenzhen 518172, China
(\mbox{e-mail:} \href{mailto:wkshum@cuhk.edu.cn}{\mbox{wkshum@cuhk.edu.cn}}).}%
\thanks{\ifarxiv\else\rightskip=0pt plus 0.65em\relax\fi Sheng Yang is with the Laboratory of Signals and Systems at
CentraleSup\'elec--\allowbreak CNRS--\allowbreak Universit\'e Paris-Sud, 91192 Gif-sur-Yvette,
France (\mbox{e-mail:} \href{mailto:sheng.yang@centralesupelec.fr}{\mbox{sheng.yang@centralesupelec.fr}}).}%
\thanks{Lin Zhou is with the School of Automation and Intelligent
Manufacturing, Southern University of Science and Technology, Shenzhen
518055, China (\mbox{e-mail:} \href{mailto:zhoul9@sustech.edu.cn}{\mbox{zhoul9@sustech.edu.cn}}).}}
\ifarxiv\else
\markboth{IEEE Transactions on Information Theory, Manuscript}%
{The Zhang--Yeung Inequality via Convexity and Optimal Transport}
\fi
\maketitle
\ifarxiv\thispagestyle{plain}\fi

\begin{abstract}
Zhang and Yeung's ingenious 1998 proof of the first
unconditional non-Shannon-type information inequality passes
from four random variables to six. The inequality itself gives
little indication of how to choose the two auxiliary variables.
We give two proofs within a common variational framework.
We factor the joint law into an input distribution and a channel
and vary one factor at a time. Fixing the channel reveals a
convexity property implicit in both the original proof and the
single-copy proof of Dougherty, Freiling, and Zeger.
The coefficients of the inequality suggest a linear combination
of information measures
that is convex in the input distribution even though individual
terms need not be. Jensen's inequality applied to a mixture
of conditional input laws gives the bound. The mixture label
recovers the single copy, and five nonnegative terms in each
earlier proof sum to the Jensen gap. Our second proof uses optimal transport.
With the input law and both conditional marginals fixed,
we bound the mutual information between the outputs by
nonnegativity of relative entropy and Kantorovich weak
duality. We extend both arguments to the
inequality of Makarychev, Makarychev, Romashchenko, and
Vereshchagin and compare their remainders.
\end{abstract}

\section{Introduction}
\IEEEPARstart{I}{n} 1998, Zhang and Yeung \cite[Th.~3]{zy} proved
the first unconditional linear information inequality that does
not follow from the basic Shannon inequalities. For three or
fewer discrete random variables, these inequalities characterize
the closure of the entropy region \cite{yeung02,yeung08}.
Zhang and Yeung showed that this characterization fails for
four variables. They exhibited a vector that satisfies every
Shannon inequality but violates their new bound
\cite[Th.~4]{zy}.

This first unconditional non-Shannon-type inequality laid the
foundation for the systematic study of further constraints on
entropy vectors \cite{dfz}. Mat\'u\v{s} \cite{matus} later proved
that for four or more variables no finite set of linear
inequalities characterizes the closure of the entropy region.

Zhang and Yeung's most ingenious step is also the hardest
to anticipate. They pass from four variables to six
\cite[Sec.~III, eq.~(44)]{zy}. The four-variable statement
offers no obvious reason to introduce two more variables
or to impose the particular conditional independence used
in the proof.

We revisit the Zhang--Yeung inequality to ask how its
coefficients and marginal distributions can guide a proof.
Our two proofs use a common variational framework. Both start with the same question.
\emph{Which part of the joint law should we vary, and
which part should we hold fixed?}

Our main insight is that individual information measures may
lack convexity as functions of an underlying probability
distribution, whereas suitable linear combinations of these
measures may possess a hidden convex structure. By identifying
an appropriate variation of the probability distribution and
exploiting its convex decompositions, one can translate this
structure into information inequalities, including inequalities
of non-Shannon type. We call this convexity principle for
entropy inequalities the \emph{Convex Entropy Principle}~(CEP).

Let $A,B,C,D$ denote the four variables in \eqn{zy}.
Write $XY$ for an ordered pair and $xy$ for one of its
values. Regard $CD$ as the input and $AB$ as the output.
Arrange the probabilities $\Pr(abcd)$ in a matrix $\mP$
with rows $cd$ and columns $ab$. The row sums form the
input distribution $\vq$. Dividing each row of positive mass by
its sum gives the channel $\mW$. With $\mD_{\vq}$ the
diagonal matrix of input probabilities, we have
$\mP=\mD_{\vq}\mW$ on the input support.
The two arrows below show the two variations. The row
$\vr$ is a trial input distribution and $\wtW$ is a trial
channel with the prescribed conditional marginals.
\[
 \mD_{\vr}\mW
 \ \xleftarrow{\text{vary input weights}}\ \mD_{\vq}\mW\
 \xrightarrow{\text{vary conditional couplings}}\ \mD_{\vq}\wtW
\]
Our first proof applies the CEP by fixing the channel $\mW$
and varying the input law $\vr$. The mutual information
$I_{\vr}(C;D)$ need not be convex or concave in $\vr$.
The linear combination suggested by the coefficients of \eqn{zy},
however, is convex in $\vr$ for every fixed channel
(Lemma~\ref{lem:fixedconvex}). Jensen's inequality applied to
a convex decomposition of $\vq$ then gives \eqn{zy}.
Within the one-parameter family of Corollary~\ref{cor:zycoefficient},
the coefficient $2$ of $I(C;D)$ is the unique choice that
ensures convexity for every fixed channel.

In the optimal transport proof we fix $\Pr_{ACD}$ and $\Pr_{BCD}$.
Only $I(A;B)$ in \eqn{zy} can then vary. How small can it be
as we vary the conditional coupling of $A$ and $B$?

Both proofs use the laws of $CD$ given $A=a$. They give the
convex decomposition in the first proof and, with the marginal
channels, the cost and potentials in the second.

Section~\ref{sec:zy} gives both proofs of \eqn{zy}. In the transport argument
we verify feasibility and evaluate the two marginal averages.
We treat optimality separately in Section~\ref{sec:ot}.

The original proof of Zhang and Yeung \cite[Sec.~III]{zy}
and the single-copy proof of Dougherty, Freiling, and Zeger
\cite[Th.~3]{dfz} both use the conditional independence
underlying the \emph{copy lemma} \cite[Lemma~2]{dfz}.
The convexity in the input distribution is far from apparent
in either argument. Our first proof makes it explicit and
then recovers the single copy as the label of the convex
decomposition (Lemma~\ref{lem:labelcopy}).

Our two proofs reveal complementary structures in \eqn{zy}.
The first combines information measures into a convex function
of the input law. The second uses relative entropy to bound $I(A;B)$ from
below by an expected cost, linear in the joint output law.
Kantorovich weak duality gives a lower bound on this expectation
as a sum of two averages, one under $\Pr_{ACD}$ and one under
$\Pr_{BCD}$. We bound each separately and add the results to obtain \eqn{zy}.

Makarychev, Makarychev, Romashchenko, and Vereshchagin (MMRV)
\cite{mmrv} gave two proofs of a more general inequality,
one using conditional independence and the other using coding.
Kaced \cite{kaced} compares the inference rules. Csirmaz
\cite[Th.~24]{csirmaz} maximizes the entropy of an extension
under marginal constraints. Section~\ref{sec:setup} explains
how allowing an arbitrary mixture of input laws leads to
the MMRV inequality. Sections~\ref{sec:convex} and~\ref{sec:ot}
extend the two proofs. Section~\ref{sec:gap} compares the
remainders, identifies the mixture label with the variable
in the single-copy proof, and examines the sharpness of
the transport bound. Section~\ref{sec:countable} treats
countable alphabets.

Appendix~\ref{sec:holder} gives a third proof by a weighted
H\"older inequality. Its group version counts cosets of the
original four subgroups without simulating conditional resampling.
Related work includes the finite-group proof of Nieuwboer and
Pathirana \cite{np} and Matveev's study of bilinear norms for
biregular graphs \cite{matveev}. Appendix~\ref{sec:variation}
derives the convexity in Section~\ref{sec:zyvar} by second variation.

\section{Two Proofs of the 1998 Zhang--Yeung Inequality}\label{sec:zy}

\emph{Notation.}
As in \cite[Sec.~2.1]{yeung08}, a random variable $X$
takes values $x$ in an alphabet $\mathcal X$. For pairs
we use the shorthand
\[
 \mathcal{XY}=\mathcal X\times\mathcal Y,\qquad
 XY=(X,Y),\qquad xy=(x,y)\in\mathcal{XY}.
\]
We write $\Pr(x)=\Pr(X=x)$, $\Pr(xy)=\Pr(X=x,Y=y)$
and $\Pr(x\given y)=\Pr(X=x\given Y=y)$.
The symbols $\Pr_X$, $\Pr_{XY}$ and $\Pr_{X\given Y=y}$
denote the corresponding laws. A pair $xy\in\mathcal{XY}$
may have probability zero.

Alphabets are finite through Section~VI. We use natural
logarithms and $0\log 0=0$. We condition only on values
of positive probability under the relevant law and sum
over the corresponding supports. In averages of log ratios
we omit zero weights before taking logarithms. We write $\mu\ll\nu$ if $\supp\mu\subseteq\supp\nu$ and take $D(\mu\Vert\nu)=+\infty$ otherwise. Only Corollary~\ref{cor:eq} assumes a strictly positive four-variable law. In derivations, letters above relation signs refer to the explanations immediately below the display.

\begin{theorem}[Zhang and Yeung, 1998]\label{thm:zy}
For every joint distribution of $A,B,C,D$,
\begin{equation}
\begin{aligned}
2I(C;D)\le {}& I(A;B)+I(A;CD)\\
 &+3I(C;D\given A)+I(C;D\given B).
\end{aligned}
\el{zy}
\end{equation}
\end{theorem}

We use Yeung's notation for the symmetric three-way information \cite[Ch.~3]{yeung08}, with the sign convention
\[
 I(A;C;D)=I(C;D)-I(C;D\given A).
\]
Keep one occurrence of $I(C;D\given A)$ next to $I(C;D\given B)$ in \eqn{zy}. Moving the other two and $I(A;CD)$ to the left gives the equivalent target
\begin{equation}
\begin{aligned}
 2I(A;C;D)-I(A;CD)
 \le {}& I(A;B)+I(C;D\given A)\\
       &+I(C;D\given B).
\end{aligned}
\el{target}
\end{equation}

\prfquestion{What can we vary?}
Think of a trial as choosing an input pair $cd$ and then generating $AB$ according to $\Pr(ab\given cd)$. Keep this second rule fixed. Let $\vq$ be the given probability row of $CD$ and let $\vr$ be any probability row on $\supp\Pr_{CD}$. In what follows, $\sum_{cd}$ ranges over the pairs with $\Pr(cd)>0$. Under the new experiment,
\[
 \Pr_{\vr}(cdab)=\ir\Pr(ab\given cd).
\]
The row $\vr$ gives the distribution of $CD$. Its entry $\ir=\Pr_{\vr}(CD=cd)$ is a single probability. For example, suppose all four binary pairs are possible. In the order $00,01,10,11$, the row
\[
 \vr=(1/4,\,1/8,\,1/8,\,1/2)
\]
assigns probability $1/4$ to $00$, $1/8$ to each of $01$ and $10$, and $1/2$ to $11$. The subscript in $I_{\vr}(C;D)$ specifies the law used for the calculation. The choice $\vr=\vq$ recovers our given law.

\prfquestion{Why not apply Jensen's inequality to each term?}
The fixed-channel concavity property \cite[Example~3.14]{yeung08} applies to $I_{\vr}(A;CD)$. The other four terms in \eqn{target} need not be convex or concave. We first illustrate both failures for $I_{\vr}(C;D)$.

Use inputs in the order $00,01,10,11$ and take the original law positive on all four. In each example flip a fair coin to choose one of two rows and then draw $CD$ from that row. If the coin is hidden, the probability of each pair is the arithmetic mean of its two entries. The last column gives the mutual information computed from the row beside it.
\begin{center}
\renewcommand{\arraystretch}{1.12}
\begin{tabular}{@{}lccccr@{}}\toprule
Input law & $00$ & $01$ & $10$ & $11$ & $I(C;D)$\\\midrule
First row & 1&0&0&0&0\\
Second row & 0&0&0&1&0\\
Average & $1/2$&0&0&$1/2$&$\log 2$\\\midrule
First row & $1/2$&0&0&$1/2$&$\log 2$\\
Second row & 0&$1/2$&$1/2$&0&$\log 2$\\
Average & $1/4$&$1/4$&$1/4$&$1/4$&0\\\bottomrule
\end{tabular}
\end{center}
In the first example each component is deterministic. After averaging, $C$ is fair and $D=C$, so $H(C)=\log 2$ and $H(C\given D)=0$. The value at the average exceeds the average of the values, violating convexity.

In the second example each component makes $C$ fair and determines it from $D$, either by equality or by complementation. After averaging, all four pairs are equiprobable, so $C,D$ are independent. The value at the average is now smaller, violating concavity.

The fixed channel $A=C$, $B=D$ makes $I_{\vr}(A;B)$ and $I_{\vr}(A;C;D)$ both equal to $I_{\vr}(C;D)$, since conditioning on $A$ fixes $C$. A channel with both outputs constant makes each conditional mutual information on the right of \eqn{target} equal to $I_{\vr}(C;D)$. The two examples therefore test all four remaining terms.

\prfquestion{What does observing $A$ mean?}
Return to the given law. For each $a$ with $\Pr(A=a)>0$, let $\rowa$ be the conditional distribution of $CD$ given $A=a$ and let $\lambda_a$ be the probability of this observation. Thus
\begin{align*}
 \rowa&=\Pr_{CD\given A=a},\\
 \lambda_a&=\Pr(A=a).
\end{align*}
The entry $[\rowa]_{cd}$ is $\Pr(CD=cd\given A=a)$. We compute $I_{\rowa}(C;D)$ from this row and weight it by $\lambda_a$ when averaging over $a$.

The definitions of conditional mutual information and conditional entropy \cite[Defs.~2.15 and~2.20]{yeung08} give
\begin{equation}
\begin{aligned}
 I(C;D\given A)&=\sum_a\lambda_a I_{\rowa}(C;D),\\
 H(CD\given A)&=\sum_a\lambda_a H_{\rowa}(CD).
\end{aligned}
\el{twoaverages}
\end{equation}
The observation need not reduce mutual information. The two identities we need follow directly.
\begin{align*}
 I(A;C;D)&\se{a} I(C;D)-I(C;D\given A)\\
 &\se{b}I_{\vq}(C;D)-\sum_a\lambda_a I_{\rowa}(C;D),\\
 I(A;CD)&\se{c} H(CD)-H(CD\given A)\\
 &\se{d}H_{\vq}(CD)-\sum_a\lambda_a H_{\rowa}(CD).
\end{align*}
\why{a}Use the sign convention above.
\why{b}Use the first line of \eqn{twoaverages}.
\why{c}Use the entropy formula for mutual information \cite[Prop.~2.19]{yeung08}.
\why{d}Use the second line of \eqn{twoaverages}.

\prfquestion{Which function do these differences select?}
The same weights and the same conditional rows occur twice. Multiplying the first difference by two and subtracting the second suggests
\begin{equation}
 g(\vr)=2I_{\vr}(C;D)-H_{\vr}(CD).\el{g2}
\end{equation}
Write $K(\vr)$ for the right side of \eqn{target} computed under $\Pr_{\vr}$. Then
\begin{equation}
\begin{aligned}
 &2I(A;C;D)-I(A;CD)\\
 &\se{a}2I_{\vq}(C;D)-H_{\vq}(CD)\\
 &\quad-\sum_a\lambda_a[2I_{\rowa}(C;D)-H_{\rowa}(CD)]\\
 &\se{b}g(\vq)-\sum_a\lambda_a g(\rowa).
\end{aligned}
\el{origJ}
\end{equation}
\why{a}Collect the two marginal terms and then the two averages.
\why{b}Apply \eqn{g2} once to $\vq$ and once to each $\rowa$.

With this notation, our target is
\begin{equation}
 \underbrace{g(\vq)-K(\vq)}_{\text{given input}}
 \ \slt{a}\ 
 \underbrace{\sum_a\lambda_a g(\rowa)}_{\text{conditional inputs}}.
 \el{strategy}
\end{equation}
\why{a}Substitute \eqn{origJ} in \eqn{target}. Move the sum to the right and $K(\vq)$ to the left.

The left side of \eqn{strategy} uses the original input law $\vq$. On the right, we evaluate $g$ at each conditional law $\rowa$ and average with weights $\lambda_a$. To see how these rows recover $\vq$, fix a pair $cd$. Sum over $a$ with $\Pr(a)>0$.
\begin{align*}
 [\vq]_{cd}
 &\se{a}\Pr(cd)\se{b}\sum_a\Pr(acd)\\
 &\se{c}\sum_a\Pr(a)\Pr(cd\given a)\\
 &\se{d}\sum_a\lambda_a[\rowa]_{cd}.
\end{align*}
\why{a}Read entry $cd$ of the input row.
\why{b}Sum over the disjoint events $A=a$.
\why{c}Use the product rule.
\why{d}Substitute the definitions of $\lambda_a$ and $\rowa$.

Since these equalities hold for every $cd$, we can assemble the entries into rows.
\[
 \vq\se{e}\sum_a\Pr(a)\Pr_{CD\given A=a}
    \se{f}\sum_a\lambda_a\rowa.
\]
\why{e}Use (c) for every coordinate of $\vq$.
\why{f}Write each conditional row and its weight as in (d).
The weights are positive because we sum only over $\supp\Pr_A$. They sum to one since the events $A=a$ exhaust the possible observations. Thus $\vq$ is a convex combination of the rows $\rowa$.

\prfhead{Two ways forward}
This convex combination suggests Jensen's inequality. But $g$ vanishes at the first two rows of the binary table and equals $\log 2$ at their average. Section~\ref{sec:zyvar} instead applies Jensen's inequality to $g-K$, which is convex and lies below $g$ since $K\ge0$.

The second proof fixes $\Pr_{ACD}$ and $\Pr_{BCD}$. Only $I(A;B)$ in \eqn{target} can then vary. Sections~\ref{sec:guide} and~\ref{sec:zyot} show how to bound its smallest possible value. Both proofs use the same conditional rows.

\subsection{Changing the Input Law}\label{sec:zyinput}
\prfhead{From probabilities to matrices}
Use the individual marginal supports as alphabets. For each $cd$ with $q_{cd}=\Pr(cd)=\sum_{ab}\Pr(abcd)>0$, form the joint table and the channel by
\[
 \Pr(abcd)=[\mP]_{cd,ab},\qquad
 \Pr(ab\given cd)=[\mW]_{ab\given cd}.
\]
Both entries lie in row $cd$, column $ab$. A joint table uses \emph{row, column}. A channel uses \emph{output given input}, so the index after the bar selects the row. Dividing each joint mass by $q_{cd}$ gives the channel. Equivalently, $\mP=\mD_{\vq}\mW$, where $\mD_{\mathbf v}=\operatorname{diag}(\mathbf v)$.

Summing out $B$ or $A$ gives the marginal channels
\begin{align*}
 \Pr(a\given cd)&\se{a}\sum_b[\mW]_{ab\given cd}=[\mM_A]_{a\given cd},\\
 \Pr(b\given cd)&\se{b}\sum_a[\mW]_{ab\given cd}=[\mM_B]_{b\given cd}.
\end{align*}
\why{a}Fix $a,cd$ and sum over $b$. \why{b}Fix $b,cd$ and sum over $a$.

\prfhead{Weights and conditional input laws}
Sum over $b$ to obtain $\Pr(acd)$. The row vector $\vl$ collects the weights of $A=a$ in \eqn{twoaverages}. The letter $\mR$ stands for \emph{reverse}. Row $a$ of $\mR$ gives the conditional law of $CD$ given $A=a$. Thus
\begin{equation}
\begin{aligned}
 \Pr(A=a)&=\sum_{cd}\Pr(acd)=\lambda_a=[\vl]_a,\\
 \Pr(cd\given A=a)&=\frac{\Pr(acd)}{\Pr(a)}=[\rowa]_{cd}=[\mR]_{cd\given a}.
\end{aligned}\el{originalsplit}
\end{equation}
Here $\lambda_a>0$ since $a\in\mathcal A=\supp\Pr_A$. Table~\ref{tab:matrices} distinguishes rows from entries.

\begin{table}[!ht]
\caption{Input Rows and Their Entries in the Order $00,01,10,11$}
\label{tab:matrices}
\centering\small
\begin{tabular}{@{}lll@{}}\toprule
Symbol & Meaning & Example\\\midrule
$\vq$ & Original row & $(1/4,1/4,1/4,1/4)$\\
$\vr$ & Trial row & $(1/4,1/8,1/8,1/2)$\\
$[\vr]_{11}$ & Entry for $11$ & $1/2$\\
$\mathbf q^{(1)}$ & Row given $A=1$ & $(3/8,1/8,1/8,3/8)$\\
$[\mathbf q^{(1)}]_{11}$ & $[\mR]_{11\given 1}$ & $3/8$\\\bottomrule
\end{tabular}
\end{table}

\prfhead{Forward and reverse channels}
Summing out $B$ in $\mW$ gives $\mM_A$. For the input law $\vq$, $\mR$ is the Bayesian reverse of $\mM_A$. Reversing the full channel $\mW$ would require conditioning on both $A$ and $B$.
\[
 CD\xrightarrow{\mW}AB,\qquad
 CD\xrightarrow{\mM_A}A,\qquad
 A\xrightarrow{\mR}CD.
\]
The two factorizations of $\Pr(acd)$ give
\[
 q_{cd}[\mM_A]_{a\given cd}=\Pr(acd)=\lambda_a[\mR]_{cd\given a}.
\]
Hence
\begin{equation}
 \vl\se{a}\vq\mM_A,\quad
 \mR\se{b}\mD_{\vl}^{-1}\mM_A^\top\mD_{\vq},\quad
 \vq\se{c}\vl\mR .\el{bayesmatrix}
\end{equation}
\why{a}Sum $\Pr(acd)$ over $cd$.
\why{b}Transpose the joint table $\mD_{\vq}\mM_A$ and divide row $a$ by $\lambda_a$.
\why{c}Sum $\Pr(acd)$ over $a$.

\prfhead{Changing the input distribution}
Fix $\mW$. For each input row $\vr$ on $\supp\Pr_{CD}$, let $\mP_{\vr}$ denote the joint probability matrix of $ABCD$ induced by $\vr$ and $\mW$. Its entries and matrix form are
\begin{equation}
\begin{aligned}
 {}[\mP_{\vr}]_{cd,ab}&=\Pr_{\vr}(abcd)\se{a}\ir[\mW]_{ab\given cd},\\
 \mP_{\vr}&\se{b}\mD_{\vr}\mW.
\end{aligned}\el{reweight}
\end{equation}
\why{a}Use the input weight times the channel probability.
\why{b}Left multiplication by $\mD_{\vr}$ scales each row $cd$ by $\ir$, even when that weight is zero. In particular, $\mP_{\vq}=\mP$.

The output law of $A$ is the row $\vr\mM_A$. Indeed,
\begin{align*}
 \Pr_{\vr}(a)&\se{a}\sum_{cd,b}\Pr_{\vr}(cdab)
 \se{b}\sum_{cd}\ir[\mM_A]_{a\given cd},\\
 \Pr_{\vr}(cd\given a)&\se{c}\frac{\ir[\mM_A]_{a\given cd}}{[\vr\mM_A]_a}.
\end{align*}
\why{a}Sum out $CD,B$.
\why{b}Use \eqn{reweight} and the row marginal of $\mW$.
\why{c}Apply Bayes' rule at an output of positive probability.
The reverse channel can change with $\vr$. The matrix $\mR$ uses $\vr=\vq$.

\prfhead{Using a conditional row as input}
Conditioning on $A=a_0$ fixes $A$ at $a_0$. If we instead feed $\vq^{(a_0)}$ into $\mW$, the probability of output $A=a$ is
\begin{align*}
 \Pr_{\vq^{(a_0)}}(A=a)
 &\se{a}\sum_{cd}\sum_b\Pr_{\vq^{(a_0)}}(cdab)\\
 &\se{b}\sum_{cd}[\mR]_{cd\given a_0}\sum_b[\mW]_{ab\given cd}\\
 &\se{c}\sum_{cd}\Pr(cd\given A=a_0)\Pr(a\given cd)\\
 &\se{d}[\mR\mM_A]_{a\given a_0}.
\end{align*}
\why{a}Marginalize over $CD,B$.
\why{b}Use \eqn{reweight} with input row $a_0$ of $\mR$.
\why{c}Use \eqn{originalsplit} and sum over $b$.
\why{d}Multiply row $a_0$ of $\mR$ by column $a$ of $\mM_A$. Since $\mR\mM_A$ need not be the identity, $a$ may differ from $a_0$.
Both procedures give the same $CD$ law, as required in \eqn{twoaverages}.

\prfhead{Numerical check}
We now derive the conditional row in Table~\ref{tab:matrices}. Order $CD$ as $00,01,10,11$ and $A$ as $0,1$. Take $\vq=(1/4,1/4,1/4,1/4)$. Set $\Pr(A=1\given cd)$ to $3/5$ if $c=d$ and to $1/5$ otherwise. Subtracting each of these probabilities from one gives the column for $A=0$. Thus
\[
 \mM_A=\frac15\begin{pmatrix}2&3\\4&1\\4&1\\2&3\end{pmatrix},
 \qquad
 \mD_{\vq}\mM_A\se{a}\frac1{20}\begin{pmatrix}2&3\\4&1\\4&1\\2&3\end{pmatrix}.
\]
\why{a}Multiply each channel row by its input probability $1/4$.

\emph{Step 1. Find the weights.} Sum each column of the joint table as in \eqn{bayesmatrix}.
\begin{align*}
 \vl&\se{b}\tfrac1{20}(2+4+4+2,\,3+1+1+3)\\
    &\se{c}\tfrac1{20}(12,8)\se{d}(3/5,2/5).
\end{align*}
\why{b}The first column gives $\Pr(A=0)$ and the second gives $\Pr(A=1)$.
\why{c}Add the four numerators in each column.
\why{d}Reduce both fractions.

\emph{Step 2. Reverse the channel.} Use Bayes' rule in \eqn{originalsplit} for each column.
\[
 \mathbf q^{(0)}\se{e}\frac{(2,4,4,2)/20}{12/20},
 \qquad
 \mathbf q^{(1)}\se{f}\frac{(3,1,1,3)/20}{8/20}.
\]
\why{e}Transpose column $0$ and divide by $\lambda_0$.
\why{f}Do the same for column $1$ with $\lambda_1$.

\[
 \mR\se{g}\begin{pmatrix}
 2/12&4/12&4/12&2/12\\
 3/8 &1/8 &1/8 &3/8
 \end{pmatrix}.
\]
\why{g}Cancel $1/20$ and stack the rows. The last entry gives $\Pr(CD=11\given A=1)=3/8$.

\emph{Step 3. Recover the input row.} Check the convex combination in \eqn{bayesmatrix}.
\begin{align*}
 \vl\mR
 &\se{h}\tfrac35\,\mathbf q^{(0)}+\tfrac25\,\mathbf q^{(1)}\\
 &\se{i}\tfrac1{20}(2,4,4,2)+\tfrac1{20}(3,1,1,3)\\
 &\se{j}\tfrac1{20}(5,5,5,5)\se{k}\vq.
\end{align*}
\why{h}Weight the rows in (g) by (d).
\why{i}Use $(3/5)/12=(2/5)/8=1/20$.
\why{j}Add entry by entry.
\why{k}Each entry is $5/20=1/4$.

\emph{Step 4. Draw a fresh output.} In each dot product the four terms correspond to $00,01,10,11$.
\begin{align*}
 \mR\mM_A&\se{l}\begin{pmatrix}
 \frac{2\cdot2+4\cdot4+4\cdot4+2\cdot2}{12\cdot5}&\frac{2\cdot3+4\cdot1+4\cdot1+2\cdot3}{12\cdot5}\\[3pt]
 \frac{3\cdot2+1\cdot4+1\cdot4+3\cdot2}{8\cdot5}&\frac{3\cdot3+1\cdot1+1\cdot1+3\cdot3}{8\cdot5}
 \end{pmatrix}\\
 &\se{m}\begin{pmatrix}40/60&20/60\\20/40&20/40\end{pmatrix}
 \se{n}\begin{pmatrix}2/3&1/3\\1/2&1/2\end{pmatrix}.
\end{align*}
\why{l}Take the dot product of each row of $\mR$ in (g) with each column of $\mM_A$ given at the start of the example.
\why{m}Add the four products in each numerator and multiply the denominators.
\why{n}Reduce the fractions.
The second row uses $\mathbf q^{(1)}$ as input. Its second entry gives the probability of the new output $A=1$. Hence $\Pr_{\mathbf q^{(1)}}(A=1)=1/2$, whereas conditioning on $A=1$ fixes the output and gives $\Pr(A=1\given A=1)=1$.

\prfhead{An identity used in both proofs}
For any observation $U$ use
\begin{equation}
\begin{aligned}
 I_{\vr}(C;D;U)
 &\se{a}I_{\vr}(C;D)-I_{\vr}(C;D\given U)\\
 &\se{b}I_{\vr}(U;C)+I_{\vr}(U;D)-I_{\vr}(U;CD)\\
 &\se{c}H_{\vr}(U)+H_{\vr}(U\given CD)\\
 &\quad-H_{\vr}(U\given C)-H_{\vr}(U\given D).
\end{aligned}\el{interaction}
\end{equation}
\why{a}Use the definition of three-way information.
\why{b}Expand the two mutual informations by \cite[Props.~2.19 and~2.22]{yeung08}. Match the entropy terms for $C,D,CD$, with a minus sign for $CD$.
\why{c}Write $I_{\vr}(U;V)=H_{\vr}(U)-H_{\vr}(U\given V)$ in each of the three terms.
We apply \eqn{interaction} separately to $A$ and $B$. A sum over $U\in\side$ counts both positions even if $A=B$ almost surely.

\subsection{First Proof by Convexity}\label{sec:zyvar}

\begin{lemma}[Reduction to convexity]\label{lem:zyreduction}
Fix the channel $\mW$ of \eqn{reweight}. For each input distribution $\vr$ of $CD$ on $\supp\Pr_{CD}$, let
\begin{align*}
 g(\vr)&=2I_{\vr}(C;D)-H_{\vr}(CD),\\
 K(\vr)&=I_{\vr}(A;B)+I_{\vr}(C;D\given A)+I_{\vr}(C;D\given B).
\end{align*}
If $L=g-K$ is convex in $\vr$, then the conditional input rows and weights of \eqn{originalsplit} satisfy
\[
 g(\vq)-K(\vq)
 \le\sum_a\lambda_a\big[g(\rowa)-K(\rowa)\big]
 \le\sum_a\lambda_a g(\rowa).
\]
In particular, \eqn{strategy} holds.
\end{lemma}
\begin{IEEEproof}
For the decomposition $\vq=\sum_a\lambda_a\rowa$,
\begin{align*}
 g(\vq)-K(\vq)
 &\se{a}L\Big(\sum_a\lambda_a\rowa\Big)\\
 &\slt{b}\sum_a\lambda_a L(\rowa)\\
 &\se{c}\sum_a\lambda_a[g(\rowa)-K(\rowa)]\\
 &\slt{d}\sum_a\lambda_a g(\rowa).
\end{align*}
\why{a}Use the definition of $L$ and \eqn{bayesmatrix}.
\why{b}Apply Jensen's inequality to $L$.
\why{c}Evaluate $L$ at each input row with the same channel $\mW$.
\why{d}Each term of $K(\rowa)$ is nonnegative by \cite[Th.~2.34]{yeung08}.
\end{IEEEproof}

\begin{lemma}[Convexity at a fixed channel]\label{lem:fixedconvex}
Fix a channel $\mW$ from $CD$ to $AB$. On the simplex of input distributions $\vr$ supported on $\supp\Pr_{CD}$, the function
\[
 \boxed{L(\vr)=2I_{\vr}(C;D)-H_{\vr}(CD)-K(\vr)}
\]
is convex. More precisely, $L$ is the sum of three linear functions and five convex functions of $\vr$. Each of the five convex functions is a negative conditional entropy.
\end{lemma}
\begin{IEEEproof}
\emph{Step 1. Entropy decomposition.}
Temporarily suppress the subscript $\vr$. We have
\begin{align*}
 L(\vr)
 &\se{a}\sum_{U\in\side}I(C;D;U)-I(A;B)-H(CD)\\
 &\se{b}H(AB)-H(CD)+\sum_{U\in\side}H(U\given CD)\\
 &\quad-\sum_{U\in\side}\sum_{V\in\inp}H(U\given V).
\end{align*}
\why{a}Pair one copy of $I(C;D)$ with $I(C;D\given A)$ and the other with $I(C;D\given B)$.
\why{b}Use \eqn{interaction} for each output and replace $H(A)+H(B)-I(A;B)$ by $H(AB)$.

The concavity of $H(AB)$ and $H(CD)$ does not determine the curvature of their difference in (b). To express that difference in conditional entropies, expand $H(ABCD)$ in two orders.
\begin{align*}
 H(ABCD)&\se{c}H(AB)+H(CD\given AB)\\
        &\se{d}H(CD)+H(AB\given CD).
\end{align*}
\why{c}Take $AB$ first in the chain rule \cite[Prop.~2.24]{yeung08}.
\why{d}Take $CD$ first in the same rule. Hence
\[
 H(AB)-H(CD)\se{e}H(AB\given CD)-H(CD\given AB).
\]
\why{e}Subtract $H(CD)+H(CD\given AB)$ from both expansions.
Substituting into (b) and restoring the subscript $\vr$ gives
\begin{equation}
\begin{aligned}
 L(\vr)\se{f}{}& H_{\vr}(AB\given CD)\\
 &+H_{\vr}(A\given CD)+H_{\vr}(B\given CD)\\
 &-H_{\vr}(CD\given AB)\\
 &-H_{\vr}(A\given C)-H_{\vr}(A\given D)\\
 &-H_{\vr}(B\given C)-H_{\vr}(B\given D).
\end{aligned}\el{origL}
\end{equation}
\why{f}Use (e) in (b) and expand the sums over $U$ and $V$.

\prfhead{Step 2. Linearity of the three positive terms}
The channel fixes the law of $U$ at each $cd$. For $U\in\{AB,A,B\}$,
\begin{align*}
 H_{\vr}(U\given CD)
 &\se{a}\sum_{cd:\ir>0}\ir H_{\vr}(U\given CD=cd)\\
 &\se{b}\sum_{cd}\ir H(U\given CD=cd).
\end{align*}
\why{a}Use the definition of conditional entropy \cite[Def.~2.15]{yeung08}.
\why{b}For $\ir>0$ the conditional law is unchanged. At $\ir=0$ the original row entropy has weight zero. Only the weights vary.

\prfhead{Step 3. Convexity of the five negative terms}
Each term is $-H_{\vr}(U\given V)$ with $(U,V)$ equal to $(CD,AB)$, $(A,C)$, $(A,D)$, $(B,C)$, or $(B,D)$. The joint law of $UV$ is linear in $\vr$ in all five cases, so a single argument suffices.

Let $\vr^-,\vr^+$ be two input rows and set
$\bar{\vr}=(1-\tau)\vr^-+\tau\vr^+$, where $0\le\tau\le1$.
With $\mW$ fixed,
\begin{equation}
\begin{aligned}
 \mP_{\bar{\vr}}
 &\se{a}\big[(1-\tau)\mD_{\vr^-}+\tau\mD_{\vr^+}\big]\mW\\
 &\se{b}(1-\tau)\mP_{\vr^-}+\tau\mP_{\vr^+}.
\end{aligned}\el{mixlaw}
\end{equation}
\why{a}Use \eqn{reweight} and linearity of $\vr\mapsto\mD_{\vr}$. \why{b}Distribute the product and apply \eqn{reweight} again.
Marginalization preserves the same mixture. For example,
\[
 \Pr_{\bar{\vr}}(ac)
 \se{c}(1-\tau)\Pr_{\vr^-}(ac)+\tau\Pr_{\vr^+}(ac).
\]
\why{c}Fix $a,c$ and sum both sides of \eqn{mixlaw} over $b,d$.
The other marginals follow in the same way. For $(CD,AB)$ use \eqn{mixlaw} directly. For all five pairs,
\begin{equation}
\begin{aligned}
 -H_{\bar{\vr}}(U\given V)
 &\slt{d}-(1-\tau)H_{\vr^-}(U\given V)\\
 &\quad-\tau H_{\vr^+}(U\given V).
\end{aligned}\el{condconvex}
\end{equation}
\why{d}Proposition~\ref{prop:variation} states that $-H(U\given V)$ is convex in the joint law of $UV$. Take the endpoint laws to be the $UV$ laws at $\vr^-$ and $\vr^+$. By \eqn{mixlaw} their mixture is the $UV$ law at $\bar{\vr}$. Appendix~\ref{sec:variation} gives a self-contained proof by second variation. See also \cite[Lemma~2.1]{nedic}.

Adding \eqn{condconvex} for the five pairs and using Step~2 yields
\[
 L(\bar{\vr})\slt{e}(1-\tau)L(\vr^-)+\tau L(\vr^+).
\]
\why{e}Collect the eight terms in \eqn{origL}. This proves convexity on the entire simplex.
\end{IEEEproof}

\begin{corollary}[Zhang--Yeung inequality with a remainder]\label{cor:zyvar}
For every joint law of $A,B,C,D$ on finite alphabets,
\[
\begin{aligned}
 &2I(C;D)+\sum_a\lambda_a K(\rowa)\\
 &\quad\le I(A;B)+I(A;CD)\\
 &\qquad+3I(C;D\given A)+I(C;D\given B).
\end{aligned}
\]
In particular, Theorem~\ref{thm:zy} holds.
\end{corollary}
\begin{IEEEproof}
For the channel induced by the given law,
\begin{align*}
 &2I(A;C;D)-I(A;CD)\\
 &\quad\se{a}g(\vq)-\sum_a\lambda_a g(\rowa)\\
 &\quad\slt{b}K(\vq)-\sum_a\lambda_a K(\rowa)\\
 &\quad\slt{c}K(\vq).
\end{align*}
\why{a}Use \eqn{origJ}.
\why{b}Lemma~\ref{lem:fixedconvex} verifies the convexity hypothesis of Lemma~\ref{lem:zyreduction}. Rearrange the first inequality of that lemma.
\why{c}Use $K(\rowa)\ge0$ for each $a$.

Expanding (b) gives the stated bound. Two copies of $I(C;D\given A)$ come from $2I(A;C;D)$ and one from $K(\vq)$. Step (c) yields \eqn{target}, hence \eqn{zy}.
\end{IEEEproof}

Inequality~\eqn{zy} is \emph{balanced} in the sense of Chan~\cite{chan03}. After we move all terms to one side and expand in entropies, the coefficients of the entropies involving any given variable sum to zero. Among linear combinations of $H(C)$, $H(D)$, and $H(CD)$, precisely the multiples of $I(C;D)=H(C)+H(D)-H(CD)$ preserve balance on the left of \eqn{zy}. Corollary~\ref{cor:zycoefficient} shows how convexity determines the coefficient.

\begin{corollary}[Uniqueness of the coefficient for convexity]\label{cor:zycoefficient}
For $\alpha\in\mathbb R$, define
\[
 L_\alpha(\vr)=\alpha I_{\vr}(C;D)-H_{\vr}(CD)-K(\vr),
\]
where $K$ is as in Lemma~\ref{lem:zyreduction}. Then $L_\alpha$ is convex in the input distribution for every fixed finite channel from $CD$ to $AB$ if and only if $\alpha=2$.
\end{corollary}
\begin{IEEEproof}
Sufficiency follows from Lemma~\ref{lem:fixedconvex}. For necessity, let $\vr^-,\vr^+$ be two input rows and $\bar{\vr}=(\vr^-+\vr^+)/2$. Convexity for a fixed channel implies
\[
 L_\alpha(\bar{\vr})\slt{a}\tfrac12[L_\alpha(\vr^-)+L_\alpha(\vr^+)] .
\]
\why{a}Apply Jensen's inequality with equal weights. We evaluate this condition on the two binary mixtures preceding \eqn{twoaverages}.

\emph{Upper bound on $\alpha$.} Take the point masses at $00$ and $11$ and the channel $A=B=C$. At either endpoint all variables are constant. At the midpoint $A=B=C=D$ is a fair bit. Hence $I(C;D)$, $H(CD)$ and $K$ each equal $\log 2$ at the midpoint. Consequently,
\begin{align*}
 (\alpha-2)\log 2
 &\se{b}L_\alpha(\bar{\vr})\\
 &\slt{c}\tfrac12[L_\alpha(\vr^-)+L_\alpha(\vr^+)]
 \se{d}0 .
\end{align*}
\why{b}Substitute the midpoint values.
\why{c}Apply (a).
\why{d}Both endpoint values vanish.
Thus $\alpha\le2$.

\emph{Lower bound on $\alpha$.} Take the uniform laws on $\{00,11\}$ and $\{01,10\}$. At each $cd$ draw a fair bit $A$ and set $B=A\oplus c\oplus d$ modulo two. Each output separately is uniform for every input, hence independent of $CD$. Both conditional mutual informations in $K$ therefore equal $I(C;D)$.

At either endpoint the parity is fixed, so $B$ equals $A$ or its complement. Hence $I(A;B)=I(C;D)=H(CD)=\log 2$ and $K=3\log 2$. At the midpoint $C,D$ are independent fair bits. Their parity is fair and independent of $A$, so $A,B$ are independent as well. Thus $K=I(C;D)=0$ and $H(CD)=2\log 2$. It follows that
\begin{align*}
 -2\log 2
 &\se{e} L_\alpha(\bar{\vr})\\
 &\slt{f}\tfrac12[L_\alpha(\vr^-)+L_\alpha(\vr^+)]\\
 &\se{g}(\alpha-4)\log 2 .
\end{align*}
\why{e}Only the term $-H(CD)$ remains at the midpoint.
\why{f}Apply (a) to this channel.
\why{g}Each endpoint contributes $\alpha\log 2-\log 2-3\log 2$.
Thus $\alpha\ge2$. The two bounds imply $\alpha=2$.
\end{IEEEproof}

\subsection{A Short Guide to the Transport Argument}\label{sec:guide}
\newcommand{\trial}{\widetilde{\Pr}}
\newcommand{\tmean}{\widetilde{\E}}
\newcommand{\tinfo}{\widetilde I}
\newcommand{\abprod}{\Pr_A\otimes\Pr_B}
\newcommand{\xprod}{\textstyle\bigotimes_i\Pr_{X_i}}
We seek one contribution from each output. Rearranging
\eqn{target} gives the equivalent bound
\[
\ifarxiv
 I(A;B)\ge\sum_{U\in\side}\Big[I(A;C;D)-I(C;D\given U)-\tfrac12 I(A;CD)\Big].
\else
\begin{aligned}
 I(A;B)\ge\sum_{U\in\side}\Big[&I(A;C;D)-I(C;D\given U)\\
                              &-\tfrac12 I(A;CD)\Big].
\end{aligned}
\fi
\]
Each summand contains one copy of $I(A;C;D)$ and subtracts
half of $I(A;CD)$. We will bound $I(A;B)$ from below by the sum of two
averages, one over $acd$ and one over $bcd$.

\prfhead{\pdfbookmark[3]{What changes when the channel varies?}{reading1}%
Choosing the variable}
Fix $\Pr_{ACD}$ and $\Pr_{BCD}$. The first fixes $I(A;C;D)$,
$I(A;CD)$ and $I(C;D\given A)$. The second fixes $I(C;D\given B)$.
Only $I(A;B)$ can change. We need the same lower bound
for every joint law with these marginals.

Summing either given marginal over its output gives the
same input probability
\[
 q_{cd}=[\vq]_{cd}=\Pr(C=c,D=d).
\]
For each $cd$ with $q_{cd}>0$, division by $q_{cd}$
gives the two conditional distributions $\Pr(a\given cd)$
and $\Pr(b\given cd)$. We may still choose how to pair
the two outputs at this input.

Write $\Pr$ for the given law and $\trial$ for a candidate
law. At each such $cd$ we seek a joint distribution
$\trial(ab\given cd)$ with the prescribed marginals
\begin{align*}
 \sum_b\trial(ab\given cd)&=\Pr(a\given cd),\\
 \sum_a\trial(ab\given cd)&=\Pr(b\given cd).
\end{align*}
Such a joint distribution is called a \emph{coupling},
or a \emph{transport plan}. The two equations fix its row
and column totals when we tabulate the probabilities
with rows $a$ and columns $b$.

Conversely, choosing one coupling at each supported $cd$
determines a candidate law via
$\trial(abcd)=q_{cd}\trial(ab\given cd)$.
Summing over $b$ gives $q_{cd}\Pr(a\given cd)=\Pr(acd)$,
and summing over $a$ gives $\Pr(bcd)$. The total mass
is one because $\sum_{cd}q_{cd}=1$.

For $q_{cd}>0$ define
\[
 \Omega_{cd}=\{ab:\Pr(a\given cd)\Pr(b\given cd)>0\},
 \quad \Omega=\bigcup_{cd:q_{cd}>0}\Omega_{cd}.
\]
Every pair of positive probability under a coupling has
two positive marginal probabilities. Conversely, the product
coupling assigns positive probability to every pair in $\Omega_{cd}$.
Thus $\Omega$ consists exactly of the attainable pairs.

\prfhead{\pdfbookmark[3]{Kantorovich weak duality}{reading2}%
A lower bound for every coupling}
We first state the transport problem without conditioning.
Let $\mu$ and $\nu$ be probability distributions on finite
sets $\mathcal X$ and $\mathcal Y$. Write $\Pi(\mu,\nu)$ for
the set of all joint distributions $\pi$ with marginals
$\mu$ and $\nu$. For a cost $\mathsf{c}\colon
\mathcal X\times\mathcal Y\to\mathbb R$, the Kantorovich
problem \cite[Secs.~2.3 and~2.5]{ot} is to find
\begin{equation}
 \min_{\pi\in\Pi(\mu,\nu)}
 \int_{\mathcal X\times\mathcal Y}\mathsf{c}(x,y)\,d\pi(x,y).
 \el{basicOT}
\end{equation}
Each integral is a finite sum. For example,
$\int_{\mathcal X}\varphi\,d\mu=\sum_x\varphi(x)\mu(x)$.
The set $\Pi(\mu,\nu)$ contains the product law and is a
closed subset of the probability simplex. Thus the linear
objective attains its minimum on this compact set.

We can bound \eqn{basicOT} without finding a minimizer.
The key is to bound the cost from below by a sum of two
functions whose averages depend only on the marginals.

\begin{lemma}[Kantorovich weak duality {\cite[Prop.~1.5]{villani}}]\label{lem:weak}
Suppose the functions $\varphi\colon\mathcal X\to\mathbb R$
and $\psi\colon\mathcal Y\to\mathbb R$, called \emph{potentials},
satisfy
\begin{equation}
 \varphi(x)+\psi(y)\le\mathsf{c}(x,y)
 \quad\text{for all }(x,y)\in\mathcal X\times\mathcal Y.
 \el{basicpot}
\end{equation}
Then every $\pi\in\Pi(\mu,\nu)$ satisfies
\[
 \boxed{\int_{\mathcal X}\varphi\,d\mu+
        \int_{\mathcal Y}\psi\,d\nu
 \le \int_{\mathcal X\times\mathcal Y}\mathsf{c}\,d\pi.}
\]
\end{lemma}

\begin{IEEEproof}
Following Villani \cite[p.~21, eq.~(1.6)]{villani},
fix $\pi\in\Pi(\mu,\nu)$ and integrate \eqn{basicpot}.
\begin{align*}
 &\int_{\mathcal X}\varphi\,d\mu+\int_{\mathcal Y}\psi\,d\nu\\
 &\se{a}\int_{\mathcal X\times\mathcal Y}
       [\varphi(x)+\psi(y)]\,d\pi(x,y)\\
 &\slt{b}\int_{\mathcal X\times\mathcal Y}
       \mathsf{c}(x,y)\,d\pi(x,y).
\end{align*}
\why{a}The first marginal of $\pi$ is $\mu$ and the second
is $\nu$. Thus integrating each potential against $\pi$
gives its integral against the corresponding marginal.
\why{b}Integrate \eqn{basicpot} against $\pi$.
\end{IEEEproof}

Villani assumes a nonnegative cost. On finite sets the same
argument holds for any real-valued cost, including the
logarithmic cost in Lemma~\ref{lem:cost}.

For fixed potentials, changing the coupling can change the
average cost but leaves both marginal averages unchanged.
This is why a single pointwise inequality gives a lower
bound valid for every coupling.

\prfhead{\pdfbookmark[3]{Weak duality at a fixed input}{reading2app}%
Application at a fixed input}
Fix $cd$ with $q_{cd}>0$. Let $\pi$ be the conditional
joint law of $AB$ given $CD=cd$ under a candidate law $\trial$.
Thus $\pi(a,b)=\trial(ab\given cd)$. Table~\ref{tab:coupling}
uses the conditional supports, so $\mathcal X\times\mathcal Y=\Omega_{cd}$.
\begin{table}[!ht]
\caption{Applying Lemma~\ref{lem:weak} at $CD=cd$}
\label{tab:coupling}
\centering\small
\ifarxiv\renewcommand{\arraystretch}{1.12}\else\renewcommand{\arraystretch}{1.02}\fi
\begin{tabular}{@{}lll@{}}\toprule
Object & Lemma~\ref{lem:weak} & At $CD=cd$\\\midrule
Support of $A$ & $\mathcal X$ & $\{a:\Pr(a\given cd)>0\}$\\
Support of $B$ & $\mathcal Y$ & $\{b:\Pr(b\given cd)>0\}$\\
Fixed marginal of $A$ & $\mu(a)$ & $\Pr(a\given cd)$\\
Fixed marginal of $B$ & $\nu(b)$ & $\Pr(b\given cd)$\\
Candidate coupling & $\pi(a,b)$ & $\trial(ab\given cd)$\\
Cost & $\mathsf{c}(a,b)$ & $f(ab)$\\
Potential for $A$ & $\varphi(a)$ & $\phi_{A\given cd}(a)$\\
Potential for $B$ & $\psi(b)$ & $\phi_{B\given cd}(b)$\\\bottomrule
\end{tabular}
\end{table}

The row and column sums of $\pi$ give its two marginals.
\begin{align*}
 \sum_b\pi(a,b)&\se{a}\sum_b\trial(ab\given cd)
      \se{b}\Pr(a\given cd)\se{c}\mu(a),\\
 \sum_a\pi(a,b)&\se{d}\sum_a\trial(ab\given cd)
      \se{e}\Pr(b\given cd)\se{f}\nu(b).
\end{align*}
\why{a}and \why{d}Use the definition of $\pi$.
\why{b}and \why{e}Use the prescribed marginals $\Pr_{ACD}$
and $\Pr_{BCD}$, respectively.
\why{c}and \why{f}Use Table~\ref{tab:coupling}.
Thus $\pi\in\Pi(\mu,\nu)$.

For $U\in\side$, $\phi_{U\given cd}$ is a real-valued potential
on the conditional support of $U$. The bar marks the fixed
input $cd$. The potentials may vary with $cd$ and take either
sign. The same cost $f$ applies at every input. Thus
\eqn{basicpot} reads
\[
 \phi_{A\given cd}(a)+\phi_{B\given cd}(b)\le f(ab),
 \qquad ab\in\Omega_{cd}.
\]
Let $\tmean$ denote expectation under $\trial$. For any such potentials,
\begin{equation}
\ifarxiv
 \def\expectationline{\tmean[f(AB)\given CD=cd]}
 \def\secondmarginalbreak{}
\else
 \def\expectationline{&\tmean[f(AB)\given CD=cd]\\}
 \def\secondmarginalbreak{\\ &\qquad}
\fi
\begin{aligned}
 \expectationline
 &\se{a}\sum_{ab\in\Omega_{cd}}\trial(ab\given cd)f(ab)\\
 &\sgt{b}\sum_a\Pr(a\given cd)\phi_{A\given cd}(a)
 \secondmarginalbreak
 +\sum_b\Pr(b\given cd)\phi_{B\given cd}(b).
\end{aligned}\el{weakOT}
\end{equation}
\why{a}Expand the conditional expectation.
\why{b}Apply Lemma~\ref{lem:weak} with Table~\ref{tab:coupling}.
For fixed potentials, the lower bound depends only on the
prescribed marginals and holds for every coupling.

\prfhead{A binary example}
Fix $cd$ with $\Pr(A=1\given cd)=3/5$ and
$\Pr(B=1\given cd)=3/10$. To minimize disagreement take
$f(ab)=\mathbf 1_{\{a\ne b\}}$. The potentials
$\phi_{A\given cd}(a)=a$ and $\phi_{B\given cd}(b)=-b$ are feasible
since $a-b\le f(ab)$. Thus
\begin{align*}
 \trial(A\ne B\given cd)
 &\sgt{a}\Pr(A=1\given cd)-\Pr(B=1\given cd)\\
 &\se{b}\tfrac35-\tfrac3{10}\se{c}\tfrac3{10}.
\end{align*}
\why{a}Apply \eqn{weakOT}.
\why{b}Insert the prescribed masses.
\why{c}Subtract.
To attain the bound, pair all the mass at $B=1$ with
$A=1$. The remaining $3/10$ at $A=1$ must go to $B=0$.
The totals then determine the first row.
\[
 \begin{array}{c|cc|c}
 &B=0&B=1&\Pr(a\given cd)\\ \hline
 A=0&2/5&0&2/5\\
 A=1&3/10&3/10&3/5\\ \hline
 \Pr(b\given cd)&7/10&3/10&1
 \end{array}
\]
The two off-diagonal entries sum to $3/10$.

\prfhead{\pdfbookmark[3]{A lower bound for mutual information}{reading3}%
A lower bound for mutual information}
We seek a fixed cost whose mean bounds $\tinfo(A;B)$ from below.
For a candidate channel $[\wtW]_{ab\given cd}=\trial(ab\given cd)$,
the output law is
\begin{align*}
 \trial(ab)&\se{a}\sum_{cd}q_{cd}\trial(ab\given cd)
             \se{b}[\vq\wtW]_{ab}.
\end{align*}
\why{a}Use total probability.
\why{b}Multiply the input row by column $ab$ of the channel.

Averaging the prescribed marginals with weights $q_{cd}$ gives
$\trial_A=\Pr_A$ and $\trial_B=\Pr_B$. Hence
\[
 \tinfo(A;B)=\Dkl{\vq\wtW}{\abprod}.
\]
As $\wtW$ varies, the output probability $\trial(ab)=[\vq\wtW]_{ab}$
can change. We fix a reference table $\mQ$ on $AB$.
Its entry $[\mQ]_{a,b}$ need not equal $\trial(ab)$.

\begin{lemma}[A linear lower bound for mutual information]\label{lem:cost}
Let $\mQ$ be a probability table satisfying
\[
 \supp(\vq\wtW)\subseteq\supp\mQ
                  \subseteq\supp(\abprod).
\]
For each $ab\in\supp\mQ$, define
\[
 f(ab)=\log\frac{[\mQ]_{a,b}}{\Pr(a)\Pr(b)}.
\]
Then
\begin{equation}
\begin{aligned}
 \tinfo(A;B)
 &=\Dkl{\vq\wtW}{\mQ}+\tmean f(AB)\\
 &\ge\tmean f(AB).
\end{aligned}\el{DKLguide}
\end{equation}
\end{lemma}

\prfhead{\pdfbookmark[3]{How Lemma 4 leads to a transport bound}{reading4}%
How we use Lemma~\ref{lem:cost}}
For $\trial(ab)>0$, factor the ratio through $[\mQ]_{a,b}$ and take logarithms.
\[
 \log\frac{\trial(ab)}{\Pr(a)\Pr(b)}
 =\log\frac{\trial(ab)}{[\mQ]_{a,b}}
 +\underbrace{\log\frac{[\mQ]_{a,b}}{\Pr(a)\Pr(b)}}_{f(ab)}.
\]
Averaging under $\trial$ gives \eqn{DKLguide}. The first term
averages to a nonnegative divergence. The second gives a lower
bound linear in the output law since $f$ is fixed.
Condition on $CD$ to apply Lemma~\ref{lem:weak} at each input.
Section~\ref{sec:zyot} evaluates the two marginal averages.

\prfquestion{Why the support conditions?}
The first inclusion ensures $[\mQ]_{a,b}>0$ whenever
$\trial(ab)>0$, so $\Dkl{\vq\wtW}{\mQ}$ is finite.
The second ensures $\Pr(a)\Pr(b)>0$ on $\supp\mQ$,
so $f$ is finite there.

If $\trial(ab)>0$,
both marginals $\Pr(a)$ and $\Pr(b)$ are positive.
Thus $\mQ=\abprod$ always works, but gives $f=0$ and only
$\tinfo(A;B)\ge0$. Lemma~\ref{lem:cover} verifies both inclusions
for \eqn{origQ}. In the binary example of Section~\ref{sec:gap},
$[\mQ]_{1,0}=1/12$ although $\trial(10)=0$ for every feasible channel.

\prfhead{Combining the bounds}
We seek a lower bound on
\begin{equation}
 \boxed{V_2=\min_{\wtW}\tinfo(A;B)
           =\min_{\wtW}\Dkl{\vq\wtW}{\abprod}.}
 \el{origprimal}
\end{equation}
The feasible set is compact by closedness and boundedness.
Since $z\log z$ is continuous at zero and $\abprod$ is positive
on all attainable pairs, the minimum exists.
Taking $\wtW=\mW$ gives $V_2\le I(A;B)$.

Fix one $\mQ$ satisfying both inclusions for every feasible $\wtW$.
For its cost $f$, choose potentials satisfying \eqn{basicpot} at each
$cd$ as in Table~\ref{tab:coupling}. Keep them fixed as $\wtW$ varies. Then
\begin{align*}
 \tinfo(A;B)
 &\sgt{a}\tmean f(AB)\\
 &\se{b}\sum_{cd}q_{cd}\tmean[f(AB)\given CD=cd]\\
 &\sgt{c}\sum_{U\in\side}\sum_{cd,u}\Pr(cdu)\phi_{U\given cd}(u).
\end{align*}
\why{a}Use \eqn{DKLguide} with the cost defined by $\mQ$.
\why{b}Condition on $CD$, whose law is fixed.
\why{c}Apply \eqn{weakOT} at each supported $cd$ and use
$q_{cd}\Pr(u\given cd)=\Pr(cdu)$.

Only the prescribed marginals and fixed potentials remain in (c).
Minimizing over $\wtW$ gives $V_2$ on the left without changing
the right side. It suffices to show for each $U\in\side$
\ifarxiv\def\marginalbreak{}\else\def\marginalbreak{\\ &\quad}\fi
\begin{align*}
 \sum_{cd,u}\Pr(cdu)\phi_{U\given cd}(u)
 &\ge I(A;C;D)-I(C;D\given U)\marginalbreak
 -\tfrac12 I(A;CD).
\end{align*}
Adding the inequalities for $U=A$ and $U=B$ gives \eqn{target} since $V_2\le I(A;B)$.

To prove \eqn{target}, choose one reference table $\mQ$ satisfying
both support conditions in Lemma~\ref{lem:cost}. For its cost $f$, it
suffices to construct feasible potentials whose marginal averages
satisfy the two bounds above. We need not prove optimality.
Proposition~\ref{prop:dual} optimizes over costs and potentials with
the normalization $-\log Z_f$ in \eqn{partition}--\eqn{dual}.
We prove Lemma~\ref{lem:cost} after the main argument.
\subsection{Second Proof by Optimal Transport}\label{sec:zyot}
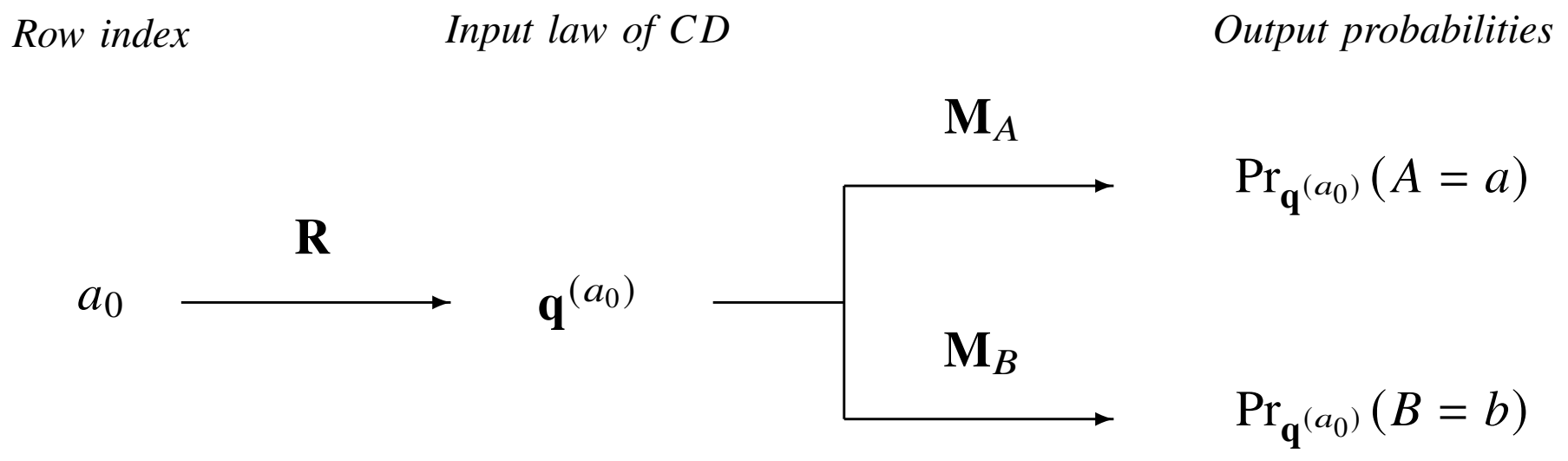
\begin{figure}[!ht]
\centering
\ifarxiv\setlength{\unitlength}{1.58pt}\else\setlength{\unitlength}{1pt}\fi
\begin{picture}(236,66)
 \put(18,60){\makebox(0,0){\footnotesize\itshape Row index}}
 \put(85,60){\makebox(0,0){\footnotesize\itshape Input law of $CD$}}
 \put(194,60){\makebox(0,0){\footnotesize\itshape Output probabilities}}
 \put(18,23){\makebox(0,0){$a_0$}}
 \put(85,23){\makebox(0,0){$\vq^{(a_0)}$}}
 \put(194,39){\makebox(0,0){$\Pr_{\vq^{(a_0)}}(A=a)$}}
 \put(194,7){\makebox(0,0){$\Pr_{\vq^{(a_0)}}(B=b)$}}
 \put(47,32){\makebox(0,0){$\mR$}}
 \put(139,48){\makebox(0,0){$\mM_A$}}
 \put(139,16){\makebox(0,0){$\mM_B$}}
 \linethickness{0.55pt}
 \put(29,23){\vector(1,0){37}}
 \put(102,23){\line(1,0){18}}
 \put(120,7){\line(0,1){32}}
 \put(120,39){\vector(1,0){37}}
 \put(120,7){\vector(1,0){37}}
\end{picture}
\caption{The two branches use the same distribution of $CD$.
Each branch averages over $cd$ separately. The product in
\eqn{origQ} is taken after both averages.}
\label{fig:two-marginals}
\end{figure}

\prfhead{\pdfbookmark[3]{The reference table, cost, and potentials}{reading5}%
The construction}
For each $a_0\in\mathcal A$ we need two output laws
to form $\mQ$ in \eqn{origQ}. Fix $a_0$ with $\lambda_{a_0}=\Pr(A=a_0)>0$.
By \eqn{originalsplit}, row $a_0$ of the reverse channel $\mR$
is the conditional input law
\[
 \vq^{(a_0)}=\Pr_{CD\given A=a_0}.
\]
We use this row as input to both $\mM_A$ and $\mM_B$ (Fig.~\ref{fig:two-marginals}).

Here $a_0$ selects the input distribution.
The output values $a\in\mathcal A$ and $b\in\mathcal B$ index
the columns of $\mM_A$ and $\mM_B$, respectively.
The new output $a$ may therefore differ from $a_0$.
For the upper branch take $(U,u)=(A,a)$ and for the lower
branch take $(U,u)=(B,b)$. In either case,
\begin{equation}
\begin{aligned}
 \Pr_{\vq^{(a_0)}}(u)
 &\se{a}\sum_{cd}[\vq^{(a_0)}]_{cd}\Pr(u\given cd)\\
 &\se{b}\sum_{cd}[\mR]_{cd\given a_0}[\mM_U]_{u\given cd}
 \se{c}[\mR\mM_U]_{u\given a_0}.
\end{aligned}\el{outrow}
\end{equation}
\why{a}Average the fixed marginal channel under $\vq^{(a_0)}$.
\why{b}Use \eqn{originalsplit} and the entries of $\mM_U$.
\why{c}Multiply row $a_0$ by column $u$.
The expression is independent of the choice of $\wtW$.

\prfquestion{Why can $a$ differ from $a_0$?}
Take $a_0=1$ in the numerical example of Section~\ref{sec:zyinput}.
The second row of $\mR\mM_A$ is $(1/2,1/2)$, so \eqn{outrow}
gives $\Pr_{\vq^{(1)}}(A=0)=1/2$. Conditioning the original
joint law on $A=1$ fixes $A$ and gives $\Pr(A=0\given A=1)=0$.

The following entropy difference will appear in the average
of the potential for output $U$.
\begin{equation}
 \Delta_U=H(U)-\sum_{a_0}\lambda_{a_0} H_{\vq^{(a_0)}}(U).\el{origM}
\end{equation}
\prfhead{The reference table and the potentials}
For fixed outputs $a,b$, multiply the two probabilities in
\eqn{outrow} for the same label $a_0$. Average these products
with weights $\lambda_{a_0}$ and apply Lemma~\ref{lem:cost}.
\begin{equation}
\begin{aligned}
 {}[\mQ]_{a,b}
 &=\sum_{a_0\in\mathcal A}\lambda_{a_0}\Pr_{\vq^{(a_0)}}(a)\Pr_{\vq^{(a_0)}}(b),\\
 f(ab)&=\log\frac{[\mQ]_{a,b}}{\Pr(a)\Pr(b)}
       \quad\text{on }\supp\mQ.
\end{aligned}\el{origQ}
\end{equation}
The cost is the same at every input. For the potentials at
a particular $cd$, weight the labels by $\Pr(a_0\given cd)$.
For $q_{cd}>0$ and $\Pr(u\given cd)>0$, set
\begin{equation}
\begin{aligned}
 \phi_{U\given cd}(u)
 &=\sum_{a_0:\Pr(a_0\given cd)>0}\Pr(a_0\given cd)\log\frac{\Pr_{\vq^{(a_0)}}(u)}{\Pr(u)}\\
 &\quad-\tfrac12\Dkl{\Pr_{A\given CD=cd}}{\Pr_A}.
\end{aligned}\el{origpot}
\end{equation}
Here $\Pr_{A\given CD=cd}$ has entries $\Pr(a_0\given cd)$.
Both \eqn{origQ} and \eqn{origpot} use only the given marginals.
Each potential subtracts half of the same divergence.
Averaging that divergence over $CD$ gives $I(A;CD)$,
as shown in the proof of Lemma~\ref{lem:pay}.

\prfhead{\pdfbookmark[3]{Feasibility, value, and comparison}{reading6}%
Three facts about the construction}
Lemma~\ref{lem:cover} verifies feasibility, Lemma~\ref{lem:pay} evaluates the
averages, and Lemma~\ref{lem:oneout} relates $\Delta_U$ to \eqn{target}.
We combine these lemmas before proving them.

\begin{lemma}[Feasibility]\label{lem:cover}
The table $\mQ$ in \eqn{origQ} is a probability table
with marginals $\Pr_A$ and $\Pr_B$. For every feasible
$\wtW$,
\[
 \supp(\vq\wtW)\subseteq\Omega\subseteq\supp\mQ
                      \subseteq\supp(\abprod).
\]
The potentials in \eqn{origpot} are finite on their
stated domains. For every $ab\in\Omega_{cd}$,
\begin{equation}
 \phi_{A\given cd}(a)+\phi_{B\given cd}(b)\le f(ab).
 \el{dual2}
\end{equation}
\end{lemma}

\begin{lemma}[Value of each marginal average]\label{lem:pay}
For $U\in\side$,
\begin{equation}
 \sum_{cd,u}\Pr(cdu)\phi_{U\given cd}(u)
 =\Delta_U-\tfrac12 I(A;CD).\el{origdual}
\end{equation}
\end{lemma}

\begin{lemma}[The contribution of one output]\label{lem:oneout}
For $U=A$ and for $U=B$ separately,
\begin{equation}
 I(A;C;D)\le I(C;D\given U)+\Delta_U.\el{origone}
\end{equation}
\end{lemma}

\pdfbookmark[3]{The Zhang--Yeung inequality from the three facts}{reading7}%
\begin{IEEEproof}[Second proof of Theorem~\ref{thm:zy}]
We first obtain a lower bound on $I(A;B)$ in terms of
$\Delta_A$ and $\Delta_B$. We then eliminate both entropy
differences to recover \eqn{target}.

\emph{Step 1. Evaluate the transport lower bound.}
Lemma~\ref{lem:cover} verifies the support conditions in Lemma~\ref{lem:cost}
and the pointwise bound in Lemma~\ref{lem:weak}. Thus
\begin{equation}
\begin{aligned}
 V_2
 &\sgt{a}\sum_{U\in\side}\sum_{cd,u}\Pr(cdu)\phi_{U\given cd}(u)\\
 &\se{b}\sum_{U\in\side}[\Delta_U-\tfrac12 I(A;CD)]\\
 &\se{c}\Delta_A+\Delta_B-I(A;CD).
\end{aligned}\el{origcert}
\end{equation}
\why{a}Apply steps (a)--(c) following \eqn{origprimal}
and minimize over the feasible channels.
\why{b}Apply Lemma~\ref{lem:pay} to each output.
\why{c}Add the two halves of $I(A;CD)$.

\emph{Step 2. Recover the information terms.}
Apply Lemma~\ref{lem:oneout} once to $A$ and once to $B$.
Adding the two inequalities introduces $\Delta_A+\Delta_B$,
which \eqn{origcert} bounds above by $V_2+I(A;CD)$.
\begin{equation}
\begin{aligned}
 2I(A;C;D)
 &\slt{d}\sum_{U\in\side}I(C;D\given U)+\Delta_A+\Delta_B\\
 &\slt{e}\sum_{U\in\side}I(C;D\given U)+V_2+I(A;CD)\\
 &\slt{f}\sum_{U\in\side}I(C;D\given U)+I(A;B)+I(A;CD).
\end{aligned}\el{origsum}
\end{equation}
\why{d}Add the two inequalities in Lemma~\ref{lem:oneout}.
\why{e}Rearrange \eqn{origcert}.
\why{f}Use $\wtW=\mW$ in \eqn{origprimal}.

Subtracting $I(A;CD)$ gives \eqn{target}. In the original
notation the same calculation reads
\begin{align*}
 2I(C;D)
 &\se{g}2I(A;C;D)+2I(C;D\given A)\\
 &\slt{h}I(A;B)+I(A;CD)+2I(C;D\given A)\\
 &\quad+\sum_{U\in\side}I(C;D\given U)\\
 &\se{i}I(A;B)+I(A;CD)\\
 &\quad+3I(C;D\given A)+I(C;D\given B).
\end{align*}
\why{g}Expand the three-way information.
\why{h}Substitute \eqn{origsum}.
\why{i}The $U=A$ term is the third occurrence of
$I(C;D\given A)$. This proves \eqn{zy}.
\end{IEEEproof}

\pdfbookmark[3]{The linear lower bound for mutual information}{reading8}%

\begin{IEEEproof}[Proof of Lemma~\ref{lem:cost}]
For every $ab\in\mathcal{AB}$ with $\trial(ab)>0$, the two
support inclusions in Lemma~\ref{lem:cost} give $[\mQ]_{a,b}>0$
and $\Pr(a)\Pr(b)>0$. Hence
\begin{align*}
 \log\frac{\trial(ab)}{\Pr(a)\Pr(b)}
 &\se{a}\log\frac{\trial(ab)}{[\mQ]_{a,b}}+f(ab),\\
 \tinfo(A;B)
 &\se{b}\sum_{a,b}\trial(ab)\log\frac{\trial(ab)}{[\mQ]_{a,b}}
          +\tmean f(AB)\\
 &\se{c}\Dkl{\vq\wtW}{\mQ}+\tmean f(AB)
 \sgt{d}\tmean f(AB).
\end{align*}
\why{a}Factor the ratio through $[\mQ]_{a,b}$.
\why{b}Average the first line under $\trial_{AB}$.
\why{c}Use $\trial_{AB}=\vq\wtW$.
\why{d}Apply nonnegativity of divergence \cite[Th.~2.31]{yeung08}.
\end{IEEEproof}

\pdfbookmark[3]{Proof of feasibility}{reading9}%
\begin{IEEEproof}[Proof of Lemma~\ref{lem:cover}]
We verify the marginals, check positivity wherever a
logarithm is used, and express the difference in
\eqn{dual2} as a divergence.

\emph{Step 1. Marginals of the reference table.}
Since the marginal channel is fixed,
\[
 \sum_{a_0}\lambda_{a_0}\Pr_{\vq^{(a_0)}}(u)
 \se{a}[\vl\mR\mM_U]_u
 \se{b}[\vq\mM_U]_u\se{c}\Pr(u).
\]
\why{a}Use \eqn{outrow}.
\why{b}Use \eqn{bayesmatrix}.
\why{c}Average over the original input.
All entries of $\mQ$ are nonnegative. Its matrix form is
$\mQ=(\mR\mM_A)^\top\mD_{\vl}(\mR\mM_B)$ by \eqn{outrow}.
The table has the prescribed marginals. For example,
\begin{align*}
 \sum_b[\mQ]_{a,b}
 &\se{a}\sum_{a_0}\lambda_{a_0}\Pr_{\vq^{(a_0)}}(a)
                    \sum_b\Pr_{\vq^{(a_0)}}(b)\\
 &\se{b}\sum_{a_0}\lambda_{a_0}\Pr_{\vq^{(a_0)}}(a)
 \se{c}\Pr(a).
\end{align*}
\why{a}Exchange the sums.
\why{b}Each component law of $B$ sums to one.
\why{c}Use the mixture identity above.
Summing over $a$ gives $\Pr(b)$ in the same way.
This proves $\supp\mQ\subseteq\supp(\abprod)$.
Either marginal sums to one, so $\mQ$ is a probability table.

\prfhead{Step 2. Positivity in \eqn{origQ} and \eqn{origpot}}
For $q_{cd}>0$, the product rule gives
\begin{equation}
 q_{cd}\Pr(a_0\given cd)
 \se{a}\Pr(a_0cd)
 \se{b}\lambda_{a_0}[\vq^{(a_0)}]_{cd}.
 \el{origgamma}
\end{equation}
\why{a}Condition on $CD$.
\why{b}Condition on $A$ using \eqn{originalsplit}.
If $\Pr(a_0\given cd)>0$ and $\Pr(u\given cd)>0$, then
\begin{align*}
 \Pr_{\vq^{(a_0)}}(u)
 &\sgt{a}[\vq^{(a_0)}]_{cd}\Pr(u\given cd)\\
 &\se{b}\frac{q_{cd}\Pr(a_0\given cd)}{\lambda_{a_0}}\Pr(u\given cd)
 \steprel{c}{>}0 .
\end{align*}
\why{a}Keep just the summand at $cd$.
\why{b}Use \eqn{origgamma}.
\why{c}All factors are positive by hypothesis.
Thus every logarithm of positive weight in \eqn{origpot} is finite.
\par Fix $ab\in\Omega_{cd}$ and choose $a_0$ with $\Pr(a_0\given cd)>0$.
Apply the bound first with $U=A,u=a$ and then with $U=B,u=b$. This gives
$\Pr_{\vq^{(a_0)}}(a)>0$ and $\Pr_{\vq^{(a_0)}}(b)>0$.
The $a_0$ term in \eqn{origQ} is positive, so $[\mQ]_{a,b}>0$.
This proves $\Omega\subseteq\supp\mQ$. The first inclusion
follows from the row constraints in Section~\ref{sec:guide}.

\prfhead{Step 3. The pointwise inequality}
Fix $ab\in\Omega_{cd}$. At input $cd$, label $a_0$ has
weight $\Pr(a_0\given cd)$ by \eqn{origgamma}. In \eqn{origQ},
the fraction of $[\mQ]_{a,b}$ contributed by the same label is
\[
 {}[\post]_{a_0\given ab}
 =\frac{\lambda_{a_0}\Pr_{\vq^{(a_0)}}(a)\Pr_{\vq^{(a_0)}}(b)}
              {[\mQ]_{a,b}} .
\]
These fractions sum to one by \eqn{origQ}. Write $\post_{ab}$
for their row. We will show that the cost minus the two potentials
is the divergence from $\Pr_{A\given CD=cd}$ to $\post_{ab}$.
For $\Pr(a_0\given cd)>0$, Step~2 makes all factors below positive.
\begin{align*}
 &\log\frac{\Pr(a_0\given cd)}{[\post]_{a_0\given ab}}\\
 &\se{a}\log\frac{\Pr(a_0\given cd)}{\lambda_{a_0}}
   +\log\frac{[\mQ]_{a,b}}
         {\Pr_{\vq^{(a_0)}}(a)\Pr_{\vq^{(a_0)}}(b)}\\
 &\se{b}\log\frac{\Pr(a_0\given cd)}{\Pr(a_0)}+f(ab)
          -\log\frac{\Pr_{\vq^{(a_0)}}(a)}{\Pr(a)}
          -\log\frac{\Pr_{\vq^{(a_0)}}(b)}{\Pr(b)} .
\end{align*}
\why{a}Insert the fraction defining $\post_{ab}$.
\why{b}Use $\lambda_{a_0}=\Pr(a_0)$. Multiply and divide the
second ratio by $\Pr(a)\Pr(b)$ and apply \eqn{origQ}.

Average (b) over $a_0$ with weights $\Pr(a_0\given cd)$. The cost is independent
of the label, so
\begin{align*}
 &\Dkl{\Pr_{A\given CD=cd}}{\post_{ab}}\\
 &\se{c}\Dkl{\Pr_{A\given CD=cd}}{\Pr_A}+f(ab)\\
 &\quad-\sum_{a_0}\Pr(a_0\given cd)\log\frac{\Pr_{\vq^{(a_0)}}(a)}{\Pr(a)}
\\
 &\quad-\sum_{a_0}\Pr(a_0\given cd)\log\frac{\Pr_{\vq^{(a_0)}}(b)}{\Pr(b)}\\
 &\se{d} f(ab)-\phi_{A\given cd}(a)-\phi_{B\given cd}(b).
\end{align*}
\why{c}The first log ratio on each side averages to a divergence.
\why{d}Split the divergence on the right in half and use
\eqn{origpot}. We have proved the exact difference
\begin{equation}
\begin{aligned}
 &f(ab)-\phi_{A\given cd}(a)-\phi_{B\given cd}(b)\\
 &\qquad\se{e}\Dkl{\Pr_{A\given CD=cd}}{\post_{ab}}
 \sgt{f}0 .
\end{aligned}\el{cellgap}
\end{equation}
\why{e}Read (c)--(d) in reverse.
\why{f}Use \cite[Th.~2.31]{yeung08} to conclude \eqn{dual2}.
\end{IEEEproof}

\pdfbookmark[3]{Proof of the two mean values}{reading10}%
\begin{IEEEproof}[Proof of Lemma~\ref{lem:pay}]
The two terms of \eqn{origpot} contribute $\Delta_U$
and $-\tfrac12 I(A;CD)$, respectively. We first write
$\Delta_U$ in the same logarithms as the potential.
With $\Pr_{\vq^{(a_0)},U}$ denoting the row of
probabilities $\Pr_{\vq^{(a_0)}}(u)$, we have
\begin{equation}
\begin{aligned}
 \Delta_U
 &\se{a}-\sum_u\Pr(u)\log\Pr(u)\\
 &\quad+\sum_{a_0}\lambda_{a_0}\sum_u\Pr_{\vq^{(a_0)}}(u)\log\Pr_{\vq^{(a_0)}}(u)\\
 &\se{b}\sum_{a_0}\lambda_{a_0}\sum_u\Pr_{\vq^{(a_0)}}(u)
                      \log\frac{\Pr_{\vq^{(a_0)}}(u)}{\Pr(u)}\\
 &\se{c}\sum_{a_0}\lambda_{a_0}\Dkl{\Pr_{\vq^{(a_0)},U}}{\Pr_U}.
\end{aligned}\el{outkl}
\end{equation}
\why{a}Expand both entropies in \eqn{origM}.
\why{b}Replace $\Pr(u)$ outside the logarithm by the
mixture in the proof of Lemma~\ref{lem:cover}. Collect the two sums.
\why{c}Use the definition of relative entropy.

\prfhead{The logarithmic term}
Fix a label $a_0$ and an output value $u$. Before the
logarithm in \eqn{origpot} is evaluated, its weight in the
left side of \eqn{origdual} is
\begin{align*}
 \sum_{cd}\Pr(cdu)\Pr(a_0\given cd)
 &\se{a}\sum_{cd}q_{cd}\Pr(u\given cd)\Pr(a_0\given cd)\\
 &\se{b}\lambda_{a_0}\sum_{cd}[\mR]_{cd\given a_0}\Pr(u\given cd)\\
 &\se{c}\lambda_{a_0}\Pr_{\vq^{(a_0)}}(u).
\end{align*}
\why{a}Factor $\Pr(cdu)$ at $cd$.
\why{b}Use $q_{cd}\Pr(a_0\given cd)=\lambda_{a_0}[\mR]_{cd\given a_0}$
from \eqn{origgamma}.
\why{c}Use \eqn{outrow}.
Consequently, the entire logarithmic contribution is
\begin{align*}
 &\sum_{cd,u}\Pr(cdu)\sum_{a_0}\Pr(a_0\given cd)
                   \log\frac{\Pr_{\vq^{(a_0)}}(u)}{\Pr(u)}\\
 &\se{d}\sum_{a_0,u}\lambda_{a_0}\Pr_{\vq^{(a_0)}}(u)
                   \log\frac{\Pr_{\vq^{(a_0)}}(u)}{\Pr(u)}
 \se{e}\Delta_U .
\end{align*}
\why{d}Exchange the finite sums and insert (c). Terms of
zero weight are omitted before evaluating the logarithm.
\why{e}Use line (b) of \eqn{outkl}.

\prfhead{The divergence term}
The second term of \eqn{origpot} depends on $cd$ alone.
To average it, first sum over $u$ and then expand the
divergence over labels $a_0$. Before multiplying by $-1/2$,
we obtain
\begin{align*}
 &\sum_{cd,u}\Pr(cdu)\Dkl{\Pr_{A\given CD=cd}}{\Pr_A}\\
 &\se{f}\sum_{cd}q_{cd}\Dkl{\Pr_{A\given CD=cd}}{\Pr_A}\\
 &\se{g}\sum_{cd,a_0}q_{cd}\Pr(a_0\given cd)
                          \log\frac{\Pr(a_0\given cd)}{\Pr(a_0)}\\
 &\se{h}\sum_{cd,a_0}\Pr(a_0cd)\log\frac{\Pr(a_0cd)}{q_{cd}\Pr(a_0)}
 \se{i}I(A;CD).
\end{align*}
\why{f}The divergence is constant in $u$ and $\sum_u\Pr(cdu)=q_{cd}$.
\why{g}Expand the divergence at $cd$.
\why{h}Use $q_{cd}\Pr(a_0\given cd)=\Pr(a_0cd)$ both outside
and inside the logarithm.
\why{i}Use the divergence formula for mutual information.
Subtracting half of (i) from (e) gives \eqn{origdual}.
\end{IEEEproof}

\prfhead{\pdfbookmark[3]{Proof of the single-output bound}{reading11}%
The single-output bound}
To prove \eqn{origone}, compare $\vq$ with the rows $\vq^{(a_0)}$.
We use concavity for $H(U\given C)$ and $H(U\given D)$
and linearity for $H(U\given CD)$.

\begin{IEEEproof}[Proof of Lemma~\ref{lem:oneout}]
Fix $U\in\side$. For $V=C,D$ or $CD$, the joint law
of $VU$ is a mixture with weights $\lambda_{a_0}$.
Indeed, changing $a_0$ changes the input row $\vq^{(a_0)}$
but leaves the probability $\Pr(u\given cd)$ fixed.
In particular, when $U=A$ we must still allow $u$ to differ
from $a_0$. We first verify the mixture identity for $CDU$.
\begin{align*}
 \sum_{a_0}\lambda_{a_0}\Pr_{\vq^{(a_0)}}(cdu)
 &\se{a}\Big[\sum_{a_0}\lambda_{a_0}[\vq^{(a_0)}]_{cd}\Big]\Pr(u\given cd)\\
 &\se{b}q_{cd}\Pr(u\given cd)\se{c}\Pr(cdu).
\end{align*}
\why{a}Factor out the fixed channel.
\why{b}By \eqn{bayesmatrix}, the weighted sum at $cd$ is $q_{cd}$.
\why{c}Use the product rule. Summing over $d$, $c$, or both yields
the corresponding mixtures for $CU$, $DU$, or $U$, respectively.

Consequently, for $V=C$ and $V=D$,
\begin{align*}
 \sum_{a_0}\lambda_{a_0} H_{\vq^{(a_0)}}(U\given V)
   &\slt{d} H(U\given V),\\
 \sum_{a_0}\lambda_{a_0} H_{\vq^{(a_0)}}(U\given CD)
   &\se{e}\sum_{cd}q_{cd}H(U\given CD=cd)\\
   &\se{f} H(U\given CD).
\end{align*}
\why{d}Apply Proposition~\ref{prop:variation} to the mixture of the joint
laws of $VU$ just obtained. It gives concavity of $H(U\given V)$.
\why{e}For each $cd$, all terms of positive weight use the same
$\Pr(u\given cd)$. Their weights $\lambda_{a_0}[\vq^{(a_0)}]_{cd}$
sum to $q_{cd}$ by \eqn{bayesmatrix}.
\why{f}Use the definition of conditional entropy.

Apply the entropy expansion of $I(C;D;U)$ in
\eqn{interaction} at each component input. It gives
\begin{align*}
 &\sum_{a_0}\lambda_{a_0} I_{\vq^{(a_0)}}(C;D;U)\\
 &\se{g}\sum_{a_0}\lambda_{a_0} H_{\vq^{(a_0)}}(U)+H(U\given CD)\\
 &\quad-\sum_{V\in\inp}\sum_{a_0}\lambda_{a_0} H_{\vq^{(a_0)}}(U\given V)\\
 &\sgt{h}H(U)-\Delta_U+H(U\given CD)
                       -\sum_{V\in\inp}H(U\given V)\\
 &\se{i}I(C;D;U)-\Delta_U .
\end{align*}
\why{g}Use \eqn{interaction} and (e)--(f).
\why{h}Use \eqn{origM} and both bounds in (d).
\why{i}Use \eqn{interaction} at $\vq$.

We can now compare $I(A;C;D)$ with the required
conditional mutual information.
\begin{align*}
 I(A;C;D)
 &\se{j}I(C;D)-\sum_{a_0}\lambda_{a_0} I_{\vq^{(a_0)}}(C;D)\\
 &\slt{k}I(C;D)-\sum_{a_0}\lambda_{a_0} I_{\vq^{(a_0)}}(C;D;U)\\
 &\slt{l}I(C;D)-I(C;D;U)+\Delta_U\\
 &\se{m} I(C;D\given U)+\Delta_U .
\end{align*}
\why{j}Expand $I(A;C;D)$ and apply \eqn{twoaverages}.
\why{k}Each difference $I_{\vq^{(a_0)}}(C;D)-I_{\vq^{(a_0)}}(C;D;U)$
equals $I_{\vq^{(a_0)}}(C;D\given U)\ge0$ by \eqn{interaction}
and \cite[Th.~2.34]{yeung08}.
\why{l}Subtract the lower bound in (i).
\why{m}Use the first identity in \eqn{interaction}.
\end{IEEEproof}

\prfhead{\pdfbookmark[3]{The remainder and the support correction}{reading12}%
The two discarded divergences}
Steps (a) and (c) after \eqn{origprimal} used two
inequalities. Keeping both differences gives
a correction that depends only on the prescribed marginals.

\begin{lemma}[Exact transport remainder]\label{lem:losses}
Take $\mQ$ from \eqn{origQ} and $\post_{ab}$ from Step~3
of the proof of Lemma~\ref{lem:cover}. For every feasible $\wtW$,
\begin{equation}
\begin{aligned}
 &\tinfo(A;B)-\Delta_A-\Delta_B+I(A;CD)\\
 &\quad=\Dkl{\vq\wtW}{\mQ}\\
 &\qquad+\sum_{cd,a,b}q_{cd}[\wtW]_{ab\given cd}
                     \Dkl{\Pr_{A\given CD=cd}}{\post_{ab}} .
\end{aligned}\el{otexact}
\end{equation}
\end{lemma}

Every feasible $\vq\wtW$ is supported on $\Omega$, but $\mQ$
may assign mass outside $\Omega$. Its mass on $\Omega$ alone
gives a lower bound on the first divergence in \eqn{otexact}.

\begin{corollary}[Correction for unattainable pairs]\label{cor:correct}
Put $Z=\sum_{ab\in\Omega}[\mQ]_{a,b}$. Then
\begin{equation}
\begin{aligned}
 2I(C;D)-\log Z\le{}& I(A;B)+I(A;CD)\\
 &+3I(C;D\given A)+I(C;D\given B).
\end{aligned}\el{zysupport}
\end{equation}
\end{corollary}
\begin{IEEEproof}
Normalize $\mQ$ on $\Omega$, then apply the improved lower
bound to the same feasible channels as in the proof of
Theorem~\ref{thm:zy}. By Lemma~\ref{lem:cover}, $\mQ$ is
positive on the nonempty set $\Omega$, so $0<Z\le1$.
Let $\mQ^\Omega$ have entries $[\mQ]_{a,b}/Z$ on $\Omega$
and zero elsewhere. For any feasible $\wtW$,
\begin{align*}
 \Dkl{\vq\wtW}{\mQ}
 &\se{a}\sum_{ab\in\Omega}\trial(ab)
        \log\frac{\trial(ab)}{Z[\mQ^\Omega]_{a,b}}\\
 &\se{b}\Dkl{\vq\wtW}{\mQ^\Omega}-\log Z
 \sgt{c}-\log Z.
\end{align*}
\why{a}The support of $\vq\wtW$ lies in $\Omega$.
\why{b}Separate $-\log Z$ and sum the weights to one.
\why{c}Drop the nonnegative divergence.
For the given channel $\wtW=\mW$, this gives
\begin{align*}
 I(A;B)
 &\sgt{d}\Delta_A+\Delta_B-I(A;CD)-\log Z\\
 &\sgt{e}2I(A;C;D)-\sum_{U\in\side}I(C;D\given U)\\
 &\quad-I(A;CD)-\log Z .
\end{align*}
\why{d}Apply (c) in \eqn{otexact} and drop the other
nonnegative divergence.
\why{e}Solve (d) of \eqn{origsum} for a lower bound on
$\Delta_A+\Delta_B$.
Expanding $2I(A;C;D)$ gives $2I(C;D)-2I(C;D\given A)$.
Combining the latter term with the $U=A$ term of the sum
gives the coefficient three in \eqn{zysupport}.
\end{IEEEproof}
Section~\ref{sec:gap} gives an example in which $Z=11/12$.

\begin{IEEEproof}[Proof of Lemma~\ref{lem:losses}]
By \eqn{DKLguide}, replacing $\tinfo(A;B)$ by the average
cost loses $\Dkl{\vq\wtW}{\mQ}$. At each input $cd$, the
remaining loss is the mean of the difference in \eqn{cellgap}.
Indeed,
\begin{align*}
 &\tmean[f(AB)\given CD=cd]
       -\sum_{U\in\side}\sum_u\Pr(u\given cd)\phi_{U\given cd}(u)\\
 &\se{a}\tmean\big[f(AB)-\phi_{A\given cd}(A)-\phi_{B\given cd}(B)
                                      \given CD=cd\big]\\
 &\se{b}\sum_{a,b}[\wtW]_{ab\given cd}
                \Dkl{\Pr_{A\given CD=cd}}{\post_{ab}} .
\end{align*}
\why{a}Use the prescribed marginals of row $cd$.
\why{b}Expand the conditional expectation and apply
\eqn{cellgap} for each $ab$ with $\trial(ab\given cd)>0$.
Multiply (b) by $q_{cd}$ and sum over $cd$.
The conditional costs average to $\tmean f(AB)$, which
cancels when we add the first loss. Evaluate the two
marginal averages by \eqn{origdual}.
This gives \eqn{otexact}.
\end{IEEEproof}

\section{From Four Variables to the MMRV Inequality}\label{sec:setup}
We now identify the two features of the four-variable
argument that persist with more outputs. First, the letter
$A$ played two roles. As an output, $A$ supplied one of the
two marginal channels. As a label, $A$ supplied the weights
and input rows in $\vq=\sum_a\lambda_a\rowa$. A separate
variable $T$ can supply these rows. The only identities
needed for the label are total probability, as in
\eqn{bayesmatrix}, and Bayes' rule, as in \eqn{origgamma}.

Second, the estimate \eqn{origone} is applied once to each
output. Summing $m$ estimates will produce $m$ copies of
$I(C;D;T)$. We need a replacement for $I(A;B)$ that still
measures dependence among all the outputs and can still
be written as a divergence from their product law.

\prfhead{The channel with $m$ outputs}
For $m\ge2$ put
\[
 X=X_1\cdots X_m,\qquad x=x_1\cdots x_m,\qquad
 \cX=\prod_{i=1}^m\cX_i .
\]
Here $X$ is the ordered tuple of outputs, $x$ a value of
that tuple, and $\cX_i$ the alphabet of $X_i$. Unless
indicated otherwise, $i$ runs from $1$ to $m$. The input
support is still $\supp\Pr_{CD}$, with $q_{cd}=\Pr(cd)$.
In the matrices of Section~\ref{sec:zyinput}, replace
column $ab$ by column $x$. In particular,
\[
\begin{aligned}
 \Pr(x\given cd)&=[\mW]_{x\given cd},\\
 \Pr(X_i=u\given cd)
   &\se{a}\sum_{x:x_i=u}[\mW]_{x\given cd}=[\mM_i]_{u\given cd}.
\end{aligned}
\]
\why{a}Sum over all tuples with $x_i=u$ to retain only output $i$.

For a trial input $\vr$ on
$\supp\Pr_{CD}$, \eqn{reweight} and marginalization give
\[
\begin{aligned}
 \Pr_{\vr}(cdx)&\se{a}\ir\Pr(x\given cd),\\
 \Pr_{\vr}(cdx_i)&\se{b}\ir\Pr(x_i\given cd),\\
 \Pr_{\vr}(x_i)&\se{c}\sum_{cd} \ir\Pr(x_i\given cd).
\end{aligned}
\]
\why{a}Use \eqn{reweight} with the joint channel.
\why{b}Sum over all output coordinates except $i$.
\why{c}Sum over $cd$.
Here $\Pr(x_i\given cd)$ means
$\Pr(X_i=x_i\given CD=cd)$. At $\vr=\vq$ we omit the
subscript as before.

\prfhead{The quantity replacing $I(A;B)$}
For two outputs the identity $I(A;B)=H(A)+H(B)-H(AB)$
compares the joint law with the product of its marginals.
For $m$ outputs let $\TC(X)$ denote the total correlation,
defined by the divergence below. Its entropy formula follows
by collecting terms that depend on just one coordinate.
\begin{equation}
\begin{aligned}
 \TC(X)&=\Dkl{\Pr_X}{\textstyle\bigotimes_i\Pr_{X_i}}\\
 &\se{a}\sum_x\Pr(x)\Big[\log\Pr(x)-\sum_i\log\Pr(x_i)\Big]\\
 &\se{b}-H(X)-\sum_i\sum_{x_i}\Pr(x_i)\log\Pr(x_i)\\
 &\se{c}\sum_i H(X_i)-H(X).
\end{aligned}\el{tc}
\end{equation}
\why{a}Split the logarithm in the divergence.
\why{b}For the $i$th logarithm sum over the other
coordinates of $x$. The first logarithm gives $-H(X)$.
\why{c}Use the definition of marginal entropy.

The analogues of $K$ and $g$ in Lemma~\ref{lem:zyreduction}
are now
\begin{align}
 K_{\mW}(\vr)&=\TC_{\vr}(X)+\sum_i I_{\vr}(C;D\given X_i),\el{cost}\\
 g(\vr)&=mI_{\vr}(C;D)-H_{\vr}(CD).\el{g}
\end{align}
In \eqn{cost} all output laws are obtained from $\vr$ by
the same channel $\mW$. In \eqn{g} we use only the input
law. At $m=2$, $X_1=A$, $X_2=B$, these definitions give
exactly the two functions of Section~\ref{sec:zyvar}.

\prfhead{\pdfbookmark[2]{The label supplying the input rows}{reading13}%
The label supplying the input rows}
Take a finite $T$ jointly distributed with $CD$. We reuse
$\vl$ and $\mR$ for its weights and conditional input laws.
For $t\in\supp\Pr_T$, put
\[
 \Pr(t)=\lambda_t,\qquad
 \Pr(cd\given t)=[\rowt]_{cd}=[\mR]_{cd\given t}.
\]
Total probability gives
\begin{equation}
 \vq\se{a}\vl\mR\se{b}\sum_t\lambda_t\rowt,\qquad \sum_t\lambda_t=1.
 \el{split}
\end{equation}
\why{a}Sum $\Pr(tcd)=\lambda_t[\mR]_{cd\given t}$ over $t$.
\why{b}Expand the matrix product by rows.

Conversely, given any decomposition \eqn{split} with
positive weights and probability rows, set
$\Pr(tcd)=\lambda_t[\rowt]_{cd}$. These entries are
nonnegative and their sum over $t$ is $q_{cd}$. Summing
further over $cd$ gives one. At each supported $cd$ the
conditional probability of a label is therefore
\[
 \Pr(t\given cd)\se{a}\frac{\Pr(tcd)}{q_{cd}}
                  \se{b}\frac{\lambda_t[\rowt]_{cd}}{q_{cd}} .
\]
\why{a}Condition on $cd$.
\why{b}Insert the joint mass just defined.
No output channel $\mM_i$ is needed to define these weights.

As in \eqn{origJ}, we compare $g$ at the original input with
its average over the component inputs. Write
\begin{equation}
 \Delta_g(\vl,\mR)=g(\vq)-\sum_t\lambda_t g(\rowt).
 \el{J}
\end{equation}

\begin{theorem}[MMRV in mixture form]\label{thm:main}
For every input $\vq$, channel $\mW$, and decomposition
$(\vl,\mR)$ as above,
\begin{equation}
 \Delta_g(\vl,\mR)\le K_{\mW}(\vq).
 \el{main}
\end{equation}
Equivalently, for every joint law of $CD,X,T$,
\begin{equation}
 mI(C;D)\le K_{\mW}(\vq)+I(T;CD)+mI(C;D\given T).
 \el{mmrv}
\end{equation}
\end{theorem}
\prfhead{\pdfbookmark[2]{Equivalence of the two statements}{reading14}%
Equivalence of the two statements}
The next identity converts the mixture form to the
information form. Both use only the two marginals
$\Pr_{CDT}$ and $\Pr_{CDX}$.

\begin{lemma}[The label identity]\label{lem:label}
For the decomposition induced by $T$,
\[
 \Delta_g(\vl,\mR)=mI(C;D;T)-I(T;CD).
\]
Conversely, every decomposition \eqn{split} and channel
$\mW$ admit a joint law of $CDXT$ with these two marginals.
\end{lemma}

\begin{IEEEproof}[Equivalence in Theorem~\ref{thm:main}]
Use Lemma~\ref{lem:label} for a given joint law. Then
\begin{align*}
 \Delta_g(\vl,\mR)\le K_{\mW}(\vq)
 &\steprel{a}{\iff} mI(C;D;T)\le K_{\mW}(\vq)+I(T;CD)\\
 &\steprel{b}{\iff}\text{\eqn{mmrv} holds}.
\end{align*}
\why{a}Insert the label identity and add $I(T;CD)$.
\why{b}Expand $I(C;D;T)$ and add $mI(C;D\given T)$.
The converse part of the lemma ensures that the same
calculation applies to every prescribed decomposition
and channel. Thus the two universal statements are equivalent.
\end{IEEEproof}

\prfhead{Recovering the four-variable case}
Set $m=2$, $X_1=T=A$ and $X_2=B$ in \eqn{mmrv}, as in
\cite[Th.~5]{zy}. On the right, \eqn{cost} contributes
$I(A;B)+I(C;D\given A)+I(C;D\given B)$. The two other
terms are $I(A;CD)$ and $2I(C;D\given A)$. Combining
the three occurrences of $I(C;D\given A)$ yields \eqn{zy}.

\begin{IEEEproof}[Proof of Lemma~\ref{lem:label}]
To recover the usual information inequality from
\eqn{main}, take the rows from a given joint law of $CDXT$.
The two averages needed in \eqn{J} are
\begin{align*}
 \sum_t\lambda_t I_{\rowt}(C;D)&\se{a}I(C;D\given T),\\
 \sum_t\lambda_t H_{\rowt}(CD)&\se{b}H(CD\given T).
\end{align*}
\why{a}The mutual information in row $t$ is computed from
$\Pr_{CD\given T=t}$. Apply the first identity in
\eqn{twoaverages} with $T$ as label.
\why{b}Use the second identity there.
On substituting these averages we obtain
\begin{align*}
 \Delta_g(\vl,\mR)
 &\se{c}mI(C;D)-H(CD)\\
 &\quad-mI(C;D\given T)+H(CD\given T)\\
 &\se{d}mI(C;D;T)-I(T;CD).
\end{align*}
\why{c}Insert \eqn{g} in \eqn{J} and use (a) and (b).
\why{d}Group the mutual informations and the entropies
separately. Use the sign convention of Section~\ref{sec:zy}.
Adding $mI(C;D\given T)+I(T;CD)$ to both sides of
\eqn{main} gives \eqn{mmrv}. Equivalently, substituting
\eqn{tc} and moving $H(X)$ to the left gives the form
of \cite[Th.~1]{mmrv},
\[
\begin{aligned}
 H(X)+mI(C;D;T)&\le\sum_i\big[H(X_i)+I(C;D\given X_i)\big]\\
 &\quad+ I(T;CD).
\end{aligned}
\]

For the converse, start with a decomposition and a channel.
We need a joint law to which \eqn{mmrv} applies. One choice is
\[
 \Pr(tcdx)=\lambda_t[\rowt]_{cd}[\mW]_{x\given cd}.
\]
Only two marginals enter \eqn{mmrv}. They are
\begin{align*}
 \sum_t\Pr(tcdx)
 &\se{a}[\mW]_{x\given cd}\sum_t\lambda_t[\rowt]_{cd}
 \se{b}\Pr(cdx),\\
 \sum_x\Pr(tcdx)
 &\se{c}\lambda_t[\rowt]_{cd}\sum_x[\mW]_{x\given cd}
 \se{d}\lambda_t[\rowt]_{cd}.
\end{align*}
\why{a}The channel does not depend on $t$.
\why{b}Use \eqn{split} and the channel factorization.
\why{c}The input weight does not depend on $x$.
\why{d}Each channel row sums to one.
The computation of $\Delta_g$ now runs in reverse and gives
\eqn{main}. The chosen joint law realizes the two marginals.
Every other joint law with these marginals gives exactly
the same inequality, including laws with $T=X_1$.
\end{IEEEproof}

\prfhead{\pdfbookmark[2]{Expressing the mixture difference by divergences}{reading15}%
A divergence formula for the same difference}
Section~\ref{sec:convex} will use the entropy form of
$\Delta_g$. For Section~\ref{sec:ot} we need to evaluate the
contribution of a single input row before averaging. For any
tuple $V$ of coordinates of $CDX$, put
\[
 d_V(\vr)=\Dkl{\Pr_{\vr,V}}{\Pr_V},
 \qquad \langle F\rangle=\sum_t\lambda_t F(\rowt).
\]
Here $\Pr_{\vr,V}$ is the marginal of the trial law on $V$.
The bracket averages a function of the input row.
For instance, $\langle d_V\rangle=\sum_t\lambda_t d_V(\rowt)$.
A trial mass at $cdx$ can be positive only if $q_{cd}>0$
and $[\mW]_{x\given cd}>0$. Hence $\supp\Pr_{\vr}\subseteq\supp\Pr$, and
every marginal divergence is finite.

For the second proof of Theorem~\ref{thm:main}, we shall
need just one identity for these divergences. Since
$g(\vr)=m[H_{\vr}(C)+H_{\vr}(D)]-(m+1)H_{\vr}(CD)$,
put
\begin{equation}
 \beta_g(\vr)=m[d_C(\vr)+d_D(\vr)]-(m+1)d_{CD}(\vr).\el{b}
\end{equation}

\begin{lemma}[Divergence form of the input difference]\label{lem:inputgap}
For every decomposition \eqn{split},
\begin{equation}
 \Delta_g(\vl,\mR)=\langle\beta_g\rangle .
 \el{bavg}
\end{equation}
\end{lemma}
\begin{IEEEproof}
The fixed channel ensures
$\sum_t\lambda_t\Pr_{\rowt}(v)=\Pr(v)$ by \eqn{split}
and marginalization. Thus the calculation in \eqn{outkl}
applies to $V$.
\begin{align*}
 \langle d_V\rangle
 &\se{a}\sum_{t,v}\lambda_t\Pr_{\rowt}(v)
                \log\frac{\Pr_{\rowt}(v)}{\Pr(v)}\\
 &\se{b}H(V)-\sum_t\lambda_t H_{\rowt}(V).
\end{align*}
\why{a}Expand the divergence in each component.
\why{b}The numerator contributes the negative mean component
entropy. The mixture identity makes the denominator contribute
$H(V)$.

Apply this formula to $C,D$ and $CD$. It follows that
\begin{align*}
 \Delta_g(\vl,\mR)&\se{c}m[\langle d_C\rangle+\langle d_D\rangle]
                         -(m+1)\langle d_{CD}\rangle\\
 &\se{d}\langle\beta_g\rangle .
\end{align*}
\why{c}Insert the entropy expression for $g$ in \eqn{J}
and use (b).
\why{d}Use \eqn{b} and linearity of averaging.
\end{IEEEproof}
In particular, $d_{CD}(\vr)=\Dkl{\vr}{\vq}$.

\section{Extending the Convexity Proof}\label{sec:convex}
The argument of Section~\ref{sec:zyvar} had two steps.
First find a convex function below $g$, then apply Jensen's
inequality to the input rows. For $m$ outputs the candidate is
\begin{equation}
 L_{\mW}(\vr)=g(\vr)-K_{\mW}(\vr).
 \el{L}
\end{equation}
Indeed $\TC_{\vr}(X)$ is a divergence, and every conditional
mutual information in \eqn{cost} is nonnegative. Hence
$K_{\mW}(\vr)\ge0$ and $L_{\mW}(\vr)\le g(\vr)$.
The question is whether this particular subtraction gives
convexity. We will see exactly where the choice of total
correlation enters.

\begin{lemma}[Convexity for $m$ outputs]\label{lem:var}
The function $L_{\mW}$ is convex on the probability simplex over
$\supp\Pr_{CD}$, including every face.
\end{lemma}

The lemma gives the first proof in a single application
of Jensen's inequality. We verify its hypothesis afterwards.
\begin{IEEEproof}[First proof of Theorem~\ref{thm:main}]
Use the mixture \eqn{split} in Lemma~\ref{lem:var}.
\begin{equation}
\begin{aligned}
 g(\vq)-K_{\mW}(\vq)
 &\se{a}L_{\mW}\Big(\sum_t\lambda_t\rowt\Big)\\
 &\slt{b}\sum_t\lambda_t L_{\mW}(\rowt)\\
 &\se{c}\langle g\rangle-\langle K_{\mW}\rangle\\
 &\slt{d}\langle g\rangle .
\end{aligned}\el{jensen}
\end{equation}
\why{a}Use \eqn{L} and \eqn{split}.
\why{b}Apply Jensen's inequality.
\why{c}Use \eqn{L} at each input and the definition of the
brackets.
\why{d}Every term of $\langle K_{\mW}\rangle$ is nonnegative.
Moving $\langle g\rangle$ to the left and $K_{\mW}(\vq)$
to the right gives \eqn{main} by \eqn{J}.
\end{IEEEproof}

\begin{IEEEproof}[Proof of Lemma~\ref{lem:var}]
Keep $\mW$ fixed. We first collect the entropy of the full
output tuple. We then separate the linear terms from the
negative conditional entropies, just as in \eqn{origL}.

\emph{Step 1. Collect the output entropies.}
Suppress the subscript $\vr$ in this step. Apply
\eqn{interaction} to each $X_i$ and sum to obtain
\begin{align*}
 \sum_i I(C;D;X_i)
 &\se{a}\sum_i H(X_i)+\sum_i H(X_i\given CD)\\
 &\quad-\sum_i\sum_{V\in\inp}H(X_i\given V),\\
 \sum_i H(X_i)-\TC(X)
 &\se{b}\sum_i H(X_i)-\Big[\sum_i H(X_i)-H(X)\Big]\\
 &\se{c}H(X).
\end{align*}
\why{a}For each $i$ use the last two lines of \eqn{interaction}.
\why{b}Insert \eqn{tc}.
\why{c}Cancel the two sums. Thus the $m$ marginal entropies
are replaced by exactly one joint entropy.

\prfhead{Step 2. Write the function in conditional entropies}
The same subscript convention gives
\begin{equation}
\begin{aligned}
 L_{\mW}(\vr)
 &\se{a}\sum_i I(C;D;X_i)-\TC(X)-H(CD)\\
 &\se{b}H(X)-H(CD)+\sum_i H(X_i\given CD)\\
 &\quad-\sum_i\sum_{V\in\inp}H(X_i\given V)\\
 &\se{c}H(X\given CD)+\sum_i H(X_i\given CD)\\
 &\quad-H(CD\given X)-\sum_i\sum_{V\in\inp}H(X_i\given V).
\end{aligned}\el{expansion}
\end{equation}
\why{a}Insert \eqn{cost} and \eqn{g} into \eqn{L}. Pair each
$I(C;D\given X_i)$ with one of the $m$ copies of $I(C;D)$.
\why{b}Use Step~1.
\why{c}The entropy chain rule gives
$H(X)+H(CD\given X)=H(CD)+H(X\given CD)$.
Subtracting $H(CD)+H(CD\given X)$ from both sides
replaces $H(X)-H(CD)$ by $H(X\given CD)-H(CD\given X)$.

\prfhead{Step 3. Check the dependence on the input}
For $U=X$ and each $U=X_i$, conditioning on the input gives
\[
 H_{\vr}(U\given CD)\se{a}\sum_{cd}\ir H(U\given CD=cd).
\]
\why{a}The channel fixes the conditional law at each
supported input. A row of weight zero contributes zero.
Thus each of the $m+1$ positive terms is linear in $\vr$.

The $1+2m$ remaining terms all have the form
$-H_{\vr}(U\given V)$, for $(U,V)=(CD,X)$, $(X_i,C)$
or $(X_i,D)$. Their joint distributions are linear in $\vr$.
Indeed \eqn{reweight} gives the full table, and, for example,
\[
 \Pr_{\vr}(cx_i)
 \se{a}\sum_d\Pr_{\vr}(cdx_i)
 \se{b}\sum_d\ir\Pr(x_i\given cd).
\]
\why{a}Sum out $D$.
\why{b}Use the fixed marginal channel.
Summing over $c$ instead gives the formula for $DX_i$.
By Proposition~\ref{prop:variation}, each negative
conditional entropy is convex in the joint distribution,
including its boundary. Composition with the linear
maps above preserves convexity, as in \eqn{mixlaw}--\eqn{condconvex}.
Adding the linear terms proves the lemma.
\end{IEEEproof}

\prfhead{\pdfbookmark[2]{Optimizing over decompositions}{reading16}%
Optimizing over decompositions}
For fixed $\vq$, the lower convex envelope
$(\operatorname{co}g)(\vq)$ is the infimum of
$\sum_t\lambda_t g(\rowt)$ over all finite decompositions
\eqn{split}. The left side of \eqn{jensen} is independent
of that decomposition. Hence, with the output alphabets fixed,
\begin{align*}
 g(\vq)-K_{\mW}(\vq)
 &\slt{a}(\operatorname{co}g)(\vq),\\
 g(\vq)-(\operatorname{co}g)(\vq)
 &\slt{b}K_{\mW}(\vq),\\
 g(\vq)-(\operatorname{co}g)(\vq)
 &\slt{c}\inf_{\mW}K_{\mW}(\vq).
\end{align*}
\why{a}Take the infimum of the last expression in \eqn{jensen}.
\why{b}Rearrange (a).
\why{c}The left side uses only the input distribution and $m$.
Take the infimum over channels on the right.

\subsection{The Exact Jensen Remainder}
We next ask when \eqn{main} is an equality. There are two
possible losses in \eqn{jensen}. Step (d) drops
$\langle K_{\mW}\rangle$. Step (b) replaces the value of
$L_{\mW}$ by its mean over the rows. The linear terms of
\eqn{expansion} have identical values in this comparison
after averaging. It remains to evaluate the difference for
one negative conditional entropy.

Keep the original input $\vq$ and the channel $\mW$ fixed.
Compare the conditional laws of $U$ given $V$ at inputs
$\vr$ and $\vq$ by setting
\begin{equation}
 J_{\vr}(U\given V)=
 \sum_{v,u}\Pr_{\vr}(vu)\log\frac{\Pr_{\vr}(u\given v)}{\Pr(u\given v)} .
 \el{condD}
\end{equation}
For each $v$ with $\Pr_{\vr}(v)>0$, factoring
$\Pr_{\vr}(vu)=\Pr_{\vr}(v)\Pr_{\vr}(u\given v)$ in
\eqn{condD} gives
\[
 J_{\vr}(U\given V)
 \se{a}\sum_v\Pr_{\vr}(v)
   \Dkl{\Pr_{\vr,U\given V=v}}{\Pr_{U\given V=v}}
 \sgt{b}0 .
\]
\why{a}Sum over $u$ at each $v$.
\why{b}Use the divergence inequality. Since $\supp\Pr_{\vr}\subseteq\supp\Pr$,
every term of positive weight is finite.
The negative terms in \eqn{expansion} specify the list of
conditional divergences to add. Put
\begin{equation}
\begin{aligned}
 J_{\mathrm{tot}}(\vr)&=J_{\vr}(CD\given X)\\
 &\quad+\sum_i [J_{\vr}(X_i\given C)+J_{\vr}(X_i\given D)] .
\end{aligned}
\el{rem}
\end{equation}
\begin{proposition}[The two contributions to the Jensen remainder]\label{prop:gap}
The slack in \eqn{main} is exactly
\begin{equation}
 K_{\mW}(\vq)-\Delta_g(\vl,\mR)=
 \langle K_{\mW}\rangle+\langle J_{\mathrm{tot}}\rangle.
 \el{slack}
\end{equation}
Equality holds precisely when, in every component, the $X_i$
are mutually independent, $C$ and $D$ are conditionally
independent given each $X_i$, and all conditional laws tested in
\eqn{rem} agree with the original laws on the component support.
\end{proposition}

The following identity computes every nonlinear term
in the remainder. We use it first and give its proof below.

\begin{lemma}[Loss for one conditional entropy]\label{lem:lossone}
For any pair $U,V$ in \eqn{rem},
\[
 \sum_t\lambda_t J_{\rowt}(U\given V)
 =H(U\given V)-\sum_t\lambda_t H_{\rowt}(U\given V).
\]
\end{lemma}

\begin{IEEEproof}[Proof of Proposition~\ref{prop:gap}]
Each of the $m+1$ linear terms in \eqn{expansion} has zero
Jensen difference. Therefore
\begin{align*}
 &K_{\mW}(\vq)-\Delta_g(\vl,\mR)\\
 &\se{a}\langle g\rangle-L_{\mW}(\vq)\\
 &\se{b}\langle K_{\mW}\rangle+
             \big[\langle L_{\mW}\rangle-L_{\mW}(\vq)\big]\\
 &\se{c}\langle K_{\mW}\rangle+\langle J_{\mathrm{tot}}\rangle.
\end{align*}
\why{a}Substitute \eqn{J} and combine $g(\vq)-K_{\mW}(\vq)$ using \eqn{L}.
\why{b}Insert $g=L_{\mW}+K_{\mW}$ in the average.
\why{c}Apply Lemma~\ref{lem:lossone} to the $1+2m$ negative conditional
entropies. Their divergences sum to \eqn{rem}.

\prfhead{Equality}
The weights $\lambda_t$ are positive and every summand
in (c) is nonnegative. In each component, vanishing of
\eqn{cost} requires the joint output law to equal the product
of its marginals and all $I_{\rowt}(C;D\given X_i)$ to
vanish. These are exactly the two independence requirements
\cite[Ths.~2.31 and~2.34]{yeung08}. By the divergence
formula following \eqn{condD}, the other contribution
vanishes exactly when each pair of conditional laws agrees
at all $v$ of positive component mass. Conversely those
conditions set every summand in (c) to zero.
\end{IEEEproof}

\begin{IEEEproof}[Proof of Lemma~\ref{lem:lossone}]
For any of the pairs $U,V$ in \eqn{rem} we have
\begin{align*}
 &\sum_t\lambda_t J_{\rowt}(U\given V)\\
 &\se{a}-\sum_t\lambda_t H_{\rowt}(U\given V)\\
 &\quad-\sum_{v,u}\Big[\sum_t\lambda_t\Pr_{\rowt}(vu)\Big]\log\Pr(u\given v)\\
 &\se{b}-\sum_t\lambda_t H_{\rowt}(U\given V)
              -\sum_{v,u}\Pr(vu)\log\Pr(u\given v)\\
 &\se{c}H(U\given V)-\sum_t\lambda_t H_{\rowt}(U\given V).
\end{align*}
\why{a}Split the logarithm in \eqn{condD}. The first
logarithm gives the negative component entropy. In the second
term the logarithm uses the original law, so we collect
the component probabilities first.
\why{b}Apply the mixture identity \eqn{split} to the $UV$
marginal of the fixed channel.
\why{c}Use the definition of conditional entropy.
\end{IEEEproof}

For four variables the equality conditions still refer to
the component inputs. Under full support a single conditional
divergence forces all those inputs to coincide, leaving a
criterion in the original variables alone.

\begin{corollary}[Equality under full support]\label{cor:eq}
If $\Pr_{ABCD}$ has full support on its product alphabet, equality
in \eqn{zy} holds exactly when
\[
 A\perp CD,\quad A\perp B,\quad C\perp D,\quad C\perp D\given B .
\]
\end{corollary}
\begin{IEEEproof}
Set $X=AB$ and $T=A$. The slack in \eqn{main} equals the
slack in \eqn{zy} by the specialization following
Theorem~\ref{thm:main}.

\emph{Step 1. Equality forces $A\perp CD$.}
Suppose equality holds. Proposition~\ref{prop:gap} gives
$J_{\rowa}(CD\given X)=0$ for every $a$. Fix a label $a$
and choose one $x$ with $\Pr_{\rowa}(x)>0$. At this $x$,
$\Pr_{\rowa}(cd\given x)=\Pr(cd\given x)$ for all $cd$.
Full support makes both this probability and
$\Pr(x\given cd)$ positive. For every $cd$,
\begin{align*}
 \frac{[\rowa]_{cd}}{q_{cd}}
 &\se{a}\frac{[\rowa]_{cd}\Pr(x\given cd)}
                {q_{cd}\Pr(x\given cd)}\\
 &\se{b}\frac{\Pr_{\rowa}(cdx)}{\Pr(cdx)}\\
 &\se{c}\frac{\Pr_{\rowa}(x)\Pr_{\rowa}(cd\given x)}
                {\Pr(x)\Pr(cd\given x)}\\
 &\se{d}\frac{\Pr_{\rowa}(x)}{\Pr(x)} .
\end{align*}
\why{a}Insert the same positive channel entry in both
numerator and denominator.
\why{b}Use \eqn{reweight}.
\why{c}Factor both probabilities with $X$ first.
\why{d}Cancel the equal positive conditional probabilities.
The last ratio is independent of $cd$. Multiplying by
$q_{cd}$ and summing over $cd$ makes the left side one
and leaves the last ratio unchanged. Thus the ratio is
one, so $\rowa=\vq$ for every $a$. By \eqn{originalsplit}
this is $A\perp CD$.

\prfhead{Step 2. Evaluate the remaining slack}
Whenever $A\perp CD$, each component input is $\vq$.
Consequently
\begin{align*}
 K_{\mW}(\vq)-\Delta_g(\vl,\mR)
 &\se{a}K_{\mW}(\vq)\\
 &\se{b}I(A;B)+I(C;D\given A)+I(C;D\given B)\\
 &\se{c}I(A;B)+I(C;D)+I(C;D\given B).
\end{align*}
\why{a}The difference in \eqn{J} is zero.
\why{b}Use \eqn{cost} at $m=2$.
\why{c}The conditional law of $CD$ is the same at every $a$.
Each term in (c) is nonnegative. Their simultaneous
vanishing is equivalent to the last three independences
\cite[Th.~2.34 and Prop.~2.37]{yeung08}. This proves
necessity and sufficiency.
\end{IEEEproof}

\prfhead{Why the support assumption matters}
Let $A=C=D$ be a fair bit and $B$ an independent fair bit.
Then $A$ determines $CD$, so $I(A;CD)=H(A)=\log 2$
and $I(C;D\given A)=0$. Independence gives $I(A;B)=0$
and $I(C;D\given B)=I(C;D)=\log 2$. Both sides of
\eqn{zy} equal $2\log 2$, although $A$ determines $CD$.
For a fixed output $x$, the channel entry in (a) of Step~1
can now vanish at some inputs.

\section{Extending the Transport Proof}\label{sec:ot}
Our goal remains \eqn{main}. This time fix the $m$ laws
of $CDX_i$ and the decomposition of $\vq$. Each term
$I(C;D\given X_i)$ and the entire left side of \eqn{main}
are fixed. Only the total correlation in \eqn{cost} can
vary. Thus the remaining question is how small the total
correlation can be.

We state the dual bound, give a feasible cost and potentials,
and apply two lemmas to prove Theorem~\ref{thm:main}.
Their proofs follow the theorem. Only the lower bound
in the dual formula is needed for this argument. We prove
attainment separately at the end of this section.

\prfhead{The feasible channels}
As in Section~\ref{sec:guide}, write $\trial$ for a
candidate law, $\tmean$ for its expectation and $\wtW$
for its channel. Now $x=x_1\cdots x_m$. At each supported
input $cd$, the entries $[\wtW]_{x\given cd}=\trial(x\given cd)$
are nonnegative. The prescribed marginals require
\[
 \sum_{x:x_i=u}[\wtW]_{x\given cd}
      =\Pr(X_i=u\given cd)
 \qquad(u\in\cX_i,\ 1\le i\le m).
\]
Summing over $u$ for one $i$ gives a row of total mass one.
For two outputs these constraints prescribe the row and
column totals of the table in Section~\ref{sec:guide}.

\prfhead{The objective}
The output law is $\trial_X=\vq\wtW$. Its $i$th marginal
satisfies
\begin{align*}
 \trial(X_i=u)
 &\se{a}\sum_{cd}q_{cd}\sum_{x:x_i=u}[\wtW]_{x\given cd}\\
 &\se{b}\sum_{cd}q_{cd}\Pr(X_i=u\given cd)\\
 &\se{c}\Pr(X_i=u).
\end{align*}
\why{a}Sum $q_{cd}[\wtW]_{x\given cd}$ over $cd$ and all $x$ with $x_i=u$.
\why{b}Use the $i$th marginal constraint at $cd$.
\why{c}Apply total probability.
Thus the product distribution $\xprod$ assigns the same
mass $\prod_i\Pr(x_i)$ to $x$ for every feasible channel.
By \eqn{tc} the minimum total correlation is
\begin{equation}
 V_m=\min_{\wtW}\Dkl{\vq\wtW}{\xprod}.
 \el{primal}
\end{equation}
The original channel $\mW$ is feasible and gives
$V_m\le\TC(X)$. The conditional product channel with
entries $\prod_i\Pr(x_i\given cd)$ is also feasible,
since each factor sums to one over its own coordinate.
The feasible set is a finite product of closed subsets
of probability simplices. The objective is continuous
as in \eqn{origprimal}, so the minimum is attained.
The divergence involves the average over $cd$. To
minimize separately at each input we need a linear cost.

\subsection{Duality on the Attainable Support}
To separate the inputs we will replace the divergence by
a linear cost. We first determine precisely where this cost
must be finite. This will allow us to use a logarithm even
when there are forbidden tuples.

\prfquestion{Which tuples can occur?}
Set
\[
 \Omega_{cd}=\prod_{i=1}^m\supp\Pr_{X_i\given CD=cd},
 \qquad \Omega=\bigcup_{cd}\Omega_{cd}.
\]
If $[\wtW]_{x\given cd}>0$, every marginal at $x_i$ includes
that positive summand. Thus $x\in\Omega_{cd}$, and $\trial_X$
vanishes off $\Omega$. Conversely, the conditional product
channel is positive at every $x\in\Omega_{cd}$.
Its output law is therefore positive on all of $\Omega$
since every input in the union has $q_{cd}>0$.

For $x\in\Omega_{cd}$ we have, for every coordinate,
\[
 \Pr(x_i)
 \se{a}\sum_{c'd'}q_{c'd'}\Pr(x_i\given c'd')
 \sgt{b}q_{cd}\Pr(x_i\given cd)\steprel{c}{>}0 .
\]
\why{a}Use total probability.
\why{b}Keep the term for $cd$.
\why{c}Use membership in $\Omega_{cd}$. It follows that
$\prod_i\Pr(x_i)>0$ on $\Omega$.

\prfhead{From a cost to a probability table}
Lemma~\ref{lem:cost} starts with a reference table and
takes a log ratio. Conversely, given any real cost $f$ on
$\Omega$, multiplying each mass $\prod_i\Pr(x_i)$ by $e^{f(x)}$ and normalizing
gives a reference table. Its normalizing constant is
\begin{equation}
 Z_f=\sum_{x\in\Omega}e^{f(x)}\prod_i\Pr(x_i).
 \el{partition}
\end{equation}
Every term is positive and $\Omega$ is finite and nonempty,
so $0<Z_f<\infty$. The normalization will contribute
$-\log Z_f$ to the lower bound.

\prfhead{The potentials}
For each $cd$ and $i$, let $\phi_{X_i\given cd}$ be a real function
on the support of $X_i$ at that input. The counterpart of
\eqn{basicpot} for $m$ marginals is
\begin{equation}
 \sum_i\phi_{X_i\given cd}(x_i)\le f(x),\qquad x\in\Omega_{cd} .
 \el{pot}
\end{equation}
For each feasible row the average of the $i$th potential is
\begin{align*}
 &\tmean[\phi_{X_i\given cd}(X_i)\given CD=cd]\\
 &\se{a}\sum_u\phi_{X_i\given cd}(u)\sum_{x:x_i=u}[\wtW]_{x\given cd}\\
 &\se{b}\sum_u\Pr(X_i=u\given cd)\phi_{X_i\given cd}(u).
\end{align*}
\why{a}Group the supported tuples by $x_i=u$.
\why{b}Use the $i$th marginal constraint.
Summing this value over $i$ and averaging with weights
$q_{cd}$ gives the fixed number
\[
 F(\phi)=\sum_{cd,i}\sum_{x_i:\Pr(x_i\given cd)>0}
             \Pr(cdx_i)\phi_{X_i\given cd}(x_i).
\]

The following proposition gives the best possible bound
over all costs and potentials. For a given feasible choice,
we use just the inequality $V_m\ge F(\phi)-\log Z_f$.

\begin{proposition}[Dual formula on the attainable support]\label{prop:dual}
The value in \eqn{primal} satisfies
\begin{equation}
 V_m=\max_{f,\phi\ {\rm satisfying}\ \eqn{pot}}
          \{ F(\phi)-\log Z_f\}.
 \el{dual}
\end{equation}
\end{proposition}
The proof of the lower bound and the separate argument
for attainment appear after the application to \eqn{main}.

\subsection{Explicit Potentials From a Decomposition}
For the decomposition in \eqn{split} we use the following
explicit choice. The input rows and the marginal channels
are fixed throughout.

For a fixed label $t$, the output $X_i$ has probabilities
\[
 \Pr_{\rowt}(x_i)\se{a}\sum_{cd} [\mR]_{cd\given t}\Pr(x_i\given cd)
                 \se{b}[\mR\mM_i]_{x_i\given t}.
\]
\why{a}Apply total probability under the input row $\rowt$.
\why{b}Multiply row $t$ by column $x_i$ of $\mM_i$.
Averaging over $t$ yields
\[
 \sum_t\lambda_t\Pr_{\rowt}(x_i)
 \se{a}[\vl\mR\mM_i]_{x_i}
 \se{b}[\vq\mM_i]_{x_i}\se{c}\Pr(x_i).
\]
\why{a}Use the matrix product above.
\why{b}Use \eqn{split}.
\why{c}Use the original input and marginal channel.
In particular the component laws and their averages are
the same for all feasible channels.

By the proof of Lemma~\ref{lem:inputgap}, the
entropy difference for $X_i$ is $\langle d_{X_i}\rangle$.
The deduction $I(T;CD)$ is $\langle d_{CD}\rangle$,
since $H(CD)-H(CD\given T)=I(T;CD)$. Thus the desired
sum of marginal averages is $\langle\beta\rangle$, where
\begin{equation}
 \beta(\vr)=\sum_i d_{X_i}(\vr)-d_{CD}(\vr).
 \el{beta}
\end{equation}
For $X_1=T=A$, $X_2=B$, its mean is
$\Delta_A+\Delta_B-I(A;CD)$.

\prfhead{A common cost}
For a fixed $t$ multiply the $m$ component marginals.
Then average over $t$, as in \eqn{origQ}. The resulting
reference law is
\[
 {}[\mQ]_x=\sum_t\lambda_t\prod_i\Pr_{\rowt}(x_i).
\]
To find its $i$th marginal, fix $x_i=u$ and sum over
all other coordinates. For each $t$ the other $m-1$
factors sum independently to one. The remaining mixture
is $\sum_t\lambda_t\Pr_{\rowt}(X_i=u)=\Pr(X_i=u)$ by the
calculation above. Hence $[\mQ]_x>0$ implies $\Pr(x_i)>0$ for every $i$.
On $\Omega$ use
\begin{equation}
 f(x)=\log\frac{[\mQ]_x}{\prod_i\Pr(x_i)}
     \se{a}\log\sum_t\lambda_t\prod_i
          \frac{\Pr_{\rowt}(x_i)}{\Pr(x_i)} .
 \el{costf}
\end{equation}
\why{a}Insert the mixture for $\mQ$ and distribute the denominator over the sum.
The following check ensures that the logarithm is finite.
For $x\in\Omega_{cd}$ and $\Pr(t\given cd)>0$,
\begin{align*}
 \Pr_{\rowt}(x_i)
 &\sgt{a}[\rowt]_{cd}\Pr(x_i\given cd)\\
 &\se{b}\frac{q_{cd}\Pr(t\given cd)}{\lambda_t}\Pr(x_i\given cd)
 \steprel{c}{>}0 .
\end{align*}
\why{a}Keep the $cd$ summand in the component law.
\why{b}Use Bayes' rule from Section~\ref{sec:setup}.
\why{c}All factors are positive by the choice of $t$ and $x$.
At least one such $t$ exists, and the same label works in
every coordinate. Hence $[\mQ]_x>0$ throughout $\Omega$.
The normalizing constant in \eqn{partition} is
\[
 Z_f\se{a}\sum_{x\in\Omega}\frac{[\mQ]_x}{\prod_i\Pr(x_i)}
                                     \prod_i\Pr(x_i)
 \se{b}\sum_{x\in\Omega}[\mQ]_x\slt{c}1 .
\]
\why{a}Use \eqn{costf}.
\why{b}The denominator is positive on $\Omega$.
\why{c}The reference law has mass one on the whole alphabet.
Its positivity on $\Omega$ also gives $Z_f>0$.

\prfhead{\pdfbookmark[3]{One potential for each coordinate}{reading19}%
One potential for each coordinate}
The identity $q_{cd}\Pr(t\given cd)=\lambda_t[\rowt]_{cd}$
again dictates the averaging weights at $cd$. Share the
label divergence equally among all $m$ coordinates. For
$\Pr(x_i\given cd)>0$ set
\begin{equation}
\begin{aligned}
 \phi_{X_i\given cd}(x_i)
 &=\sum_{t:\Pr(t\given cd)>0}\Pr(t\given cd)
       \log\frac{\Pr_{\rowt}(x_i)}{\Pr(x_i)}\\
 &\quad-\frac1m\Dkl{\Pr_{T\given CD=cd}}{\Pr_T}.
\end{aligned}
 \el{explicit}
\end{equation}
The support calculation just given applies whenever
$\Pr(t\given cd)>0$ and $\Pr(x_i\given cd)>0$.
Thus each displayed logarithm of positive weight is finite.

\begin{lemma}[Feasibility and value]\label{lem:cert}
The potentials in \eqn{explicit} satisfy \eqn{pot} and $F(\phi)=\langle\beta\rangle$. Consequently
\begin{equation}
 V_m\ge\langle\beta\rangle-\log Z_f\ge\langle\beta\rangle.\el{cert}
\end{equation}
\end{lemma}

The second lemma compares the value just obtained with
the left side of \eqn{main}.

\begin{lemma}[Comparison with the input difference]\label{lem:compare}
For the same decomposition,
\[
 \langle\beta_g\rangle-\langle\beta\rangle
 \le \sum_i I(C;D\given X_i).
\]
\end{lemma}

\prfhead{\pdfbookmark[3]{The MMRV inequality from the two bounds}{reading20}%
The information inequality}
The first lemma bounds the joint output term. The second
accounts for the remaining conditional mutual informations.
\begin{IEEEproof}[Second proof of Theorem~\ref{thm:main}]
We compare the original total correlation with the minimum
over all allowed couplings.
\begin{equation}
\begin{aligned}
 K_{\mW}(\vq)
 &\se{a}\TC(X)+\sum_i I(C;D\given X_i)\\
 &\sgt{b}V_m+\sum_i I(C;D\given X_i)\\
 &\sgt{c}\langle\beta\rangle-\log Z_f+\sum_i I(C;D\given X_i)\\
 &\sgt{d}\langle\beta_g\rangle-\log Z_f\\
 &\se{e}\Delta_g(\vl,\mR)-\log Z_f.
\end{aligned}\el{finaltransport}
\end{equation}
\why{a}Use \eqn{cost}.
\why{b}The original channel is feasible in \eqn{primal}.
\why{c}Use \eqn{cert} for the chosen decomposition.
\why{d}Apply Lemma~\ref{lem:compare}.
\why{e}Use \eqn{bavg}.
Since $0<Z_f\le1$, we have $-\log Z_f\ge0$.
Dropping this correction proves \eqn{main}.
\end{IEEEproof}

\prfhead{Specialization to $A,B$}
Let $X_1=T=A$ and $X_2=B$. The reference table in
\eqn{costf} is now \eqn{origQ}, and $Z_f=Z$.
By \eqn{origJ},
\[
 \Delta_g(\vl,\mR)=2I(C;D)-2I(C;D\given A)-I(A;CD).
\]
Subtracting $I(C;D\given A)+I(C;D\given B)$ from
the expressions on lines (a), (b) and (e) of \eqn{finaltransport}
gives
\begin{equation}
\begin{aligned}
 I(A;B)\sgt{a} V_2\sgt{b}{}&2I(C;D)-I(A;CD)\\
                 &-3I(C;D\given A)-I(C;D\given B)\\
                 &-\log Z .
\end{aligned}\el{concrete}
\end{equation}
\why{a}At $m=2$ the total correlation is $I(A;B)$.
\why{b}Combine the two negative copies of $I(C;D\given A)$
in $\Delta_g$ with the one just subtracted. Moving the
information terms to the opposite side gives \eqn{zysupport}.

\subsection{Verification of the Transport Bounds}
First we verify feasibility and compute the marginal means.
Then we prove the comparison with $\langle\beta_g\rangle$.

\begin{IEEEproof}[Proof of Lemma~\ref{lem:cert}]
For each $x\in\Omega_{cd}$ we compare the sum of the
potentials with the cost. We then average and compare
the result with $\langle\beta\rangle$.

\emph{Step 1. The pointwise inequality.}
At $x\in\Omega_{cd}$ the fraction of $[\mQ]_x$
contributed by label $t$ is
\[
 [\post]_{t\given x}=\frac{\lambda_t\prod_i\Pr_{\rowt}(x_i)}
                                {[\mQ]_x}.
\]
Write $\post_x$ for the row with these entries indexed by
$t$. They sum to one, and every label with
$\Pr(t\given cd)>0$ has positive $[\post]_{t\given x}$.
To identify the difference in \eqn{pot}, expand the log
ratio of $\Pr_{T\given CD=cd}$ to $\post_x$. For each
$t$ with $\Pr(t\given cd)>0$,
\begin{align*}
 \log\frac{\Pr(t\given cd)}{[\post]_{t\given x}}
 &\se{a}\log\frac{\Pr(t\given cd)}{\lambda_t}
             +\log\frac{[\mQ]_x}{\prod_i\Pr_{\rowt}(x_i)}\\
 &\se{b}\log\frac{\Pr(t\given cd)}{\lambda_t}+f(x)\\
 &\quad-\sum_i\log\frac{\Pr_{\rowt}(x_i)}{\Pr(x_i)}.
\end{align*}
\why{a}Insert the definition of $[\post]_{t\given x}$.
\why{b}Multiply and divide the second ratio by
$\prod_i\Pr(x_i)$ and use \eqn{costf}.

Averaging over $t$ now gives
\begin{align*}
 &\Dkl{\Pr_{T\given CD=cd}}{\post_x}\\
 &\se{c}\Dkl{\Pr_{T\given CD=cd}}{\Pr_T}+f(x)\\
 &\quad-\sum_i\sum_t\Pr(t\given cd)
                     \log\frac{\Pr_{\rowt}(x_i)}{\Pr(x_i)}\\
 &\se{d} f(x)-\sum_i\phi_{X_i\given cd}(x_i).
\end{align*}
\why{c}The first log ratio averages to the displayed
divergence and the cost is constant in $t$.
\why{d}Insert \eqn{explicit}. The $m$ shares of the label
divergence sum to the full divergence. Nonnegativity of
the left side gives \eqn{pot}.

\prfhead{Step 2. The marginal averages}
As in Lemma~\ref{lem:pay}, collect the coefficient of the
logarithm for a fixed $i,t,x_i$. It is
\begin{align*}
 \sum_{cd}\Pr(cdx_i)\Pr(t\given cd)
 &\se{a}\sum_{cd}q_{cd}\Pr(x_i\given cd)\Pr(t\given cd)\\
 &\se{b}\lambda_t\sum_{cd}[\rowt]_{cd}\Pr(x_i\given cd)\\
 &\se{c}\lambda_t\Pr_{\rowt}(x_i).
\end{align*}
\why{a}Factor the joint mass at $cd$.
\why{b}Use $q_{cd}\Pr(t\given cd)=\lambda_t[\rowt]_{cd}$.
\why{c}Use total probability under input $\rowt$.
For the deduction in \eqn{explicit}, summing out $x_i$
leaves $q_{cd}$ for each $i$. Thus
\begin{align*}
 F(\phi)
 &\se{d}\sum_{i,t,x_i}\lambda_t\Pr_{\rowt}(x_i)
                            \log\frac{\Pr_{\rowt}(x_i)}{\Pr(x_i)}\\
 &\quad-\sum_{cd}q_{cd}\Dkl{\Pr_{T\given CD=cd}}{\Pr_T}\\
 &\se{e}\sum_i\langle d_{X_i}\rangle-I(T;CD)\\
 &\se{f}\sum_i\langle d_{X_i}\rangle-\langle d_{CD}\rangle
 \se{g}\langle\beta\rangle .
\end{align*}
\why{d}Insert (c) and add the $m$ deductions of size $1/m$
times the same divergence.
\why{e}Group the first sum by $i,t$. The second sum is
the conditional divergence formula for $I(T;CD)$.
\why{f}Condition on $T$ instead. The input law at $t$ is
$\rowt$, so the same mutual information is
$\sum_t\lambda_t\Dkl{\rowt}{\vq}$.
\why{g}Average \eqn{beta}.
Evaluating \eqn{dual} at this feasible pair gives the first
inequality in \eqn{cert}. The second follows from $0<Z_f\le1$.
\end{IEEEproof}
\prfhead{The comparison for a single coordinate}
Lemma~\ref{lem:cert} bounds $V_m$ using $\langle\beta\rangle$,
whereas the left side of \eqn{main} is
$\langle\beta_g\rangle$ by \eqn{bavg}. It remains to show
that the fixed conditional mutual informations cover the
difference between these two averages. To see the required
comparison for a single coordinate, subtract \eqn{beta}
from \eqn{b}.
\begin{align*}
 &\beta_g(\vr)-\beta(\vr)\\
 &\se{a}m[d_C(\vr)+d_D(\vr)]-m d_{CD}(\vr)-\sum_i d_{X_i}(\vr)\\
 &\se{b}\sum_i\big[d_C(\vr)+d_D(\vr)-d_{CD}(\vr)-d_{X_i}(\vr)\big].
\end{align*}
\why{a}The coefficient of $d_{CD}$ is $-(m+1)+1=-m$.
\why{b}Distribute the first three terms over the $m$ outputs.

We want to compare each summand in (b) with a quantity
whose mixture average is $I(C;D\given X_i)$. For this
purpose we keep the following log ratio fixed and vary
only its averaging law. Define
\begin{equation}
 \ell_i(cdx_i)=\log\frac{\Pr(cd\given x_i)}
                             {\Pr(c\given x_i)\Pr(d\given x_i)}
 \el{ell}
\end{equation}
on $\Pr(cdx_i)>0$. The probabilities inside $\ell_i$ are
always evaluated under the original law. In particular
\begin{align*}
 \E\ell_i
 &\se{a}\sum_{x_i}\Pr(x_i)\sum_{cd}\Pr(cd\given x_i)
        \log\frac{\Pr(cd\given x_i)}{\Pr(c\given x_i)\Pr(d\given x_i)}\\
 &\se{b}I(C;D\given X_i).
\end{align*}
\why{a}Condition on $X_i$.
\why{b}Use the conditional divergence formula
\cite[Th.~2.34, eq.~(2.120)]{yeung08}.
Since $\supp\Pr_{\vr}\subseteq\supp\Pr$, the same function can be averaged
under $\Pr_{\vr}$. We write this average as $\E_{\vr}\ell_i$.
Replacing the law \emph{inside} the log ratio as well would
give $I_{\vr}(C;D\given X_i)$. The next lemma computes
the difference.

\begin{lemma}[The contribution of a single coordinate]\label{lem:one}
For every input distribution $\vr$ on $\supp\Pr_{CD}$,
\begin{equation}
\begin{aligned}
 &d_{X_i}(\vr)+\E_{\vr}\ell_i-d_C(\vr)-d_D(\vr)+d_{CD}(\vr)\\
 &\quad= I_{\vr}(C;D\given X_i)+J_{\vr}(X_i\given C)+J_{\vr}(X_i\given D).
\end{aligned}
 \el{single}
\end{equation}
\end{lemma}

Averaging this identity proves the required comparison.
We give the calculation before proving the identity itself.

\begin{IEEEproof}[Proof of Lemma~\ref{lem:compare}]
For each $\vr$, \eqn{single} has a nonnegative right side.
Rearranging and summing gives
\begin{align*}
 \sum_i\E_{\vr}\ell_i
 &\sgt{a}\sum_i\big[d_C(\vr)+d_D(\vr)-d_{CD}(\vr)-d_{X_i}(\vr)\big]\\
 &\se{b}\beta_g(\vr)-\beta(\vr).
\end{align*}
\why{a}Drop the conditional mutual information and both
conditional divergences for each $i$.
\why{b}Subtract \eqn{beta} from \eqn{b} as above.

We now average a single term on the left. For each $i$,
\begin{align*}
 \sum_t\lambda_t\E_{\rowt}\ell_i
 &\se{c}\sum_{cd,x_i}\Big[\sum_t\lambda_t\Pr_{\rowt}(cdx_i)\Big]
                       \ell_i(cdx_i)\\
 &\se{d}\sum_{cd,x_i}\Pr(cdx_i)\ell_i(cdx_i)\\
 &\se{e}I(C;D\given X_i).
\end{align*}
\why{c}Exchange sums. The function $\ell_i$ is independent of $t$.
\why{d}Each component uses the same conditional law of
$X_i$ given $cd$. Its input weights average to $q_{cd}$
by \eqn{split}.
\why{e}Use the calculation following \eqn{ell}.
We can now compare the two averages.
\begin{align*}
 \langle\beta_g\rangle-\langle\beta\rangle
 &\se{f}\sum_t\lambda_t[\beta_g(\rowt)-\beta(\rowt)]\\
 &\slt{g}\sum_i\sum_t\lambda_t\E_{\rowt}\ell_i\\
 &\se{h}\sum_i I(C;D\given X_i).
\end{align*}
\why{f}Use the definition of the brackets.
\why{g}Use (a)--(b) at each input $\rowt$ and exchange sums.
\why{h}Apply (c)--(e) separately to each $i$.
\end{IEEEproof}

\begin{IEEEproof}[Proof of Lemma~\ref{lem:one}]
First rewrite both log ratios using joint masses. Their
difference will have four terms. We will then use the chain
rule to express two of those terms as conditional divergences.

\emph{Step 1. Compare the two log ratios.}
Write $d_V=d_V(\vr)$ in this proof.
For a supported $cdx_i$,
\begin{align*}
 \ell_i(cdx_i)
 &\se{a}\log\frac{\Pr(cdx_i)/\Pr(x_i)}
        {[\Pr(cx_i)/\Pr(x_i)][\Pr(dx_i)/\Pr(x_i)]}\\
 &\se{b}\log\frac{\Pr(cdx_i)\Pr(x_i)}{\Pr(cx_i)\Pr(dx_i)}.
\end{align*}
\why{a}Expand the three conditional probabilities in \eqn{ell}.
\why{b}Cancel the common factor $1/\Pr(x_i)$.
To take the difference, use the same expression with
$\Pr_{\vr}$ in place of $\Pr$ and average both expressions
under $\Pr_{\vr}$. This gives
\begin{align*}
 &I_{\vr}(C;D\given X_i)-\E_{\vr}\ell_i\\
 &\se{c}\sum_{cd,x_i}\Pr_{\vr}(cdx_i)\left[
       \log\frac{\Pr_{\vr}(cdx_i)}{\Pr(cdx_i)}
       +\log\frac{\Pr_{\vr}(x_i)}{\Pr(x_i)}\right.\\
 &\hspace{38pt}\left.{}-\log\frac{\Pr_{\vr}(cx_i)}{\Pr(cx_i)}
       -\log\frac{\Pr_{\vr}(dx_i)}{\Pr(dx_i)}\right]\\
 &\se{d}d_{CDX_i}+d_{X_i}-d_{CX_i}-d_{DX_i}.
\end{align*}
\why{c}Subtract the two logarithms in the form (b).
The numerator contributes two plus signs and the denominator
two minus signs.
\why{d}For a term involving $V$, summing out the other
coordinates leaves
$\sum_v\Pr_{\vr}(v)\log(\Pr_{\vr}(v)/\Pr(v))=d_V$.

\prfhead{Step 2. Separate the conditional divergences}
For $V=CD,C,D$, factor the joint masses in $d_{VX_i}$.
\begin{align*}
 d_{VX_i}
 &\se{a}\sum_{v,x_i}\Pr_{\vr}(vx_i)\left[
       \log\frac{\Pr_{\vr}(v)}{\Pr(v)}
       +\log\frac{\Pr_{\vr}(x_i\given v)}{\Pr(x_i\given v)}\right]\\
 &\se{b}d_V+J_{\vr}(X_i\given V).
\end{align*}
\why{a}Factor the numerator and denominator at $v$.
\why{b}The first logarithm is constant in $x_i$ and the
second gives \eqn{condD}. At $V=CD$ the conditional law
is the fixed marginal channel, so its log ratio is zero.
Thus (d) of Step~1 becomes
\begin{align*}
 &I_{\vr}(C;D\given X_i)-\E_{\vr}\ell_i\\
 &\se{c}d_{CD}+d_{X_i}-d_C-J_{\vr}(X_i\given C)\\
 &\quad-d_D-J_{\vr}(X_i\given D).
\end{align*}
\why{c}Substitute (b) for the three joint divergences.
Move the two conditional divergences to the left and
$\E_{\vr}\ell_i$ to the right. This gives \eqn{single}.
\end{IEEEproof}

\subsection{Proof of the Dual Formula}
The preceding information inequality used only a feasible
choice of cost and potentials. We now prove the bound for
all choices and show that one of them attains $V_m$.
The supporting cost in the following lemma will give
equality in the dual formula.

\pdfbookmark[3]{A cost attaining the minimum}{reading17}%

\begin{lemma}[A supporting cost]\label{lem:tangent}
Let $\mW^*$ attain the minimum in \eqn{primal}. Its
output law $\Pr_X^*=\vq\mW^*$ is positive on $\Omega$.
For $x\in\Omega$ define
\[
 f^*(x)=\log\frac{\Pr^*(x)}{\prod_i\Pr(x_i)}.
\]
Then $\mW^*$ minimizes $\tmean f^*(X)$ over feasible
channels, and this minimum equals $V_m$.
\end{lemma}

\begin{IEEEproof}[Proof of Proposition~\ref{prop:dual}]
\emph{Step 1. Every feasible choice gives a lower bound.}
Let $f$ and $\phi$ satisfy \eqn{pot}. Define
\[
 {}[\mQ_f]_x=
 \begin{cases}
 e^{f(x)}\prod_i\Pr(x_i)/Z_f,&x\in\Omega,\\
 0,&x\notin\Omega .
 \end{cases}
\]
By \eqn{partition} the entries sum to one. On $\Omega$
the log ratio of $[\mQ_f]_x$ to $\prod_i\Pr(x_i)$ is
$f(x)-\log Z_f$. Every feasible output law $\trial_X$
is supported on this set. Hence
\begin{align*}
 &\Dkl{\vq\wtW}{\xprod}\\
 &\se{a}\Dkl{\trial_X}{\mQ_f}+
             \sum_x\trial(x)\log\frac{[\mQ_f]_x}{\prod_i\Pr(x_i)}\\
 &\se{b}\Dkl{\trial_X}{\mQ_f}+\tmean f(X)-\log Z_f\\
 &\sgt{c}\sum_{cd}q_{cd}\tmean[f(X)\given CD=cd]-\log Z_f\\
 &\sgt{d}\sum_{cd}q_{cd}\sum_i\tmean[\phi_{X_i\given cd}(X_i)\given CD=cd]
                                       -\log Z_f\\
 &\se{e}F(\phi)-\log Z_f .
\end{align*}
\why{a}Use $\trial_X=\vq\wtW$ and split the log ratio at
$\mQ_f$ as in \eqn{DKLguide}.
\why{b}Insert the log ratio above and use $\sum_x\trial(x)=1$.
\why{c}Drop the nonnegative divergence and condition on $CD$.
\why{d}Average \eqn{pot} at each input.
\why{e}Apply the marginal calculation following \eqn{pot}.
Minimizing the first line shows $V_m\ge F(\phi)-\log Z_f$.

\prfhead{Step 2. Choose a cost with no loss in Step~1}
For $f^*$ in Lemma~\ref{lem:tangent},
\begin{align*}
 Z_{f^*}&\se{a}\sum_{x\in\Omega}
                \frac{\Pr^*(x)}{\prod_i\Pr(x_i)}\prod_i\Pr(x_i)\\
 &\se{b}\sum_{x\in\Omega}\Pr^*(x)\se{c}1 .
\end{align*}
\why{a}Insert $f^*$ into \eqn{partition}.
\why{b}Cancel the positive product masses.
\why{c}The minimizing output law is supported on $\Omega$.
In particular $\mQ_{f^*}=\Pr_X^*$. For this cost,
\begin{align*}
 V_m
 &\se{d}\min_{\wtW}\tmean f^*(X)\\
 &\se{e}\min_{\wtW}\sum_{cd}q_{cd}\tmean[f^*(X)\given CD=cd]\\
 &\se{f}\sum_{cd}q_{cd}\min_{\text{feasible row at }cd}
                         \tmean[f^*(X)\given CD=cd].
\end{align*}
\why{d}Use Lemma~\ref{lem:tangent}. The first two minima
range over feasible channels.
\why{e}Apply total expectation.
\why{f}Each term is at least its individual minimum. Choosing
a minimizing row at each input attains the sum of these
minima because the marginal constraints are separate.

\prfhead{\pdfbookmark[3]{Deriving the local linear program and its dual}{reading18}%
Step 3. Attain each local minimum by potentials}
Fix $cd$. In this step write $p_x=[\wtW]_{x\given cd}$ on
$\Omega_{cd}$. The local linear program minimizes
$\sum_xp_x f^*(x)$ subject to $p_x\ge0$ and
$\sum_{x:x_i=u}p_x=\Pr(X_i=u\given cd)$ for each supported
$u$. To see the dual constraints, give these equalities
real multipliers $\phi_{X_i\given cd}(u)$ and collect the terms
multiplying each $p_x$. The Lagrangian is
\begin{align*}
 &\sum_x p_x f^*(x)
   +\sum_{i,u}\phi_{X_i\given cd}(u)\Big[\Pr(X_i=u\given cd)
                                -\sum_{x:x_i=u}p_x\Big]\\
 &\se{a}\sum_{i,u}\Pr(X_i=u\given cd)\phi_{X_i\given cd}(u)\\
 &\quad+\sum_x p_x\Big[f^*(x)-\sum_i\phi_{X_i\given cd}(x_i)\Big].
\end{align*}
\why{a}In the equality for coordinate $i$, the variable
$p_x$ occurs precisely at $u=x_i$.
After the equalities have been included in the Lagrangian
we minimize over unrestricted nonnegative $p_x$. A negative
bracket would give infimum $-\infty$ by increasing that
entry. For nonnegative brackets the last sum has minimum
zero at $p_x=0$ for all $x$. Thus the dual maximizes the
first sum subject to \eqn{pot} with $f=f^*$.

The local program is feasible by the conditional product
plan and has a finite minimum by compactness. Strong duality
for finite linear programs gives optimal multipliers
attaining this minimum. This is the finite transport duality
of \cite[Sec.~2.5]{ot} with one set of marginal constraints
for each coordinate. Let $\phi^*$ collect these local
maximizers. Inserting their values into (f) of Step~2 gives
\begin{align*}
 V_m
 &\se{b}\sum_{cd}q_{cd}\sum_{i,u}
      \Pr(X_i=u\given cd)\phi^*_{X_i\given cd}(u)\\
 &\se{c}F(\phi^*)\se{d} F(\phi^*)-\log Z_{f^*}.
\end{align*}
\why{b}Use the local dual optima just obtained.
\why{c}Use the definition of $F$.
\why{d}Step~2 gives $Z_{f^*}=1$.
This feasible pair attains the bound in Step~1, proving
\eqn{dual}.
\end{IEEEproof}

\begin{IEEEproof}[Proof of Lemma~\ref{lem:tangent}]
\emph{Step 1. Positivity of the minimizing output law.}
Let $\overline{\Pr}_X$ be the output law of the conditional
product channel. It is positive on $\Omega$. If $\Pr_X^*$
vanishes anywhere in $\Omega$, we can lower the divergence
by mixing in a small amount of $\overline{\Pr}_X$. To
see this, set
\begin{align*}
 N&=\{x\in\Omega:\Pr^*(x)=0\},\\
 \Pr_X^{(\varepsilon)}&=(1-\varepsilon)\Pr_X^*
                                 +\varepsilon\overline{\Pr}_X .
\end{align*}
This segment is attainable for $0\le\varepsilon\le1$.
Mix $\mW^*$ and the conditional product channel in the same
proportions. This preserves all marginal constraints and
multiplication by $\vq$ gives the stated output law.

On $N$ the new mass is exactly $\varepsilon\overline{\Pr}(x)$.
For each $x\in\Omega\setminus N$ the function
$z\log(z/\prod_i\Pr(x_i))$ has a bounded derivative near
$z=\Pr^*(x)>0$. Hence, as $\varepsilon\downarrow0$,
\begin{align*}
 &\Dkl{\Pr_X^{(\varepsilon)}}{\xprod}-\Dkl{\Pr_X^*}{\xprod}\\
 &\se{a}\sum_{x\in N}\varepsilon\overline{\Pr}(x)
     \log\frac{\varepsilon\overline{\Pr}(x)}{\prod_i\Pr(x_i)}
                 +O(\varepsilon)\\
 &\se{b}\varepsilon\log\varepsilon\sum_{x\in N}\overline{\Pr}(x)
                 +O(\varepsilon).
\end{align*}
\why{a}The old terms on $N$ vanish. On its complement in
$\Omega$ the mean value theorem bounds each change by
a constant times $\varepsilon$, and the sum is finite.
\why{b}Separate $\log\varepsilon$. The remaining logarithms
are finite constants multiplied by $\varepsilon$.
If $N$ were nonempty, the coefficient of
$\varepsilon\log\varepsilon$ would be positive. Dividing
by $\varepsilon>0$ would give a limit of $-\infty$,
contradicting the nonnegative change at a minimum.
Thus $\Pr_X^*$ is positive throughout $\Omega$. Individual
rows of $\mW^*$ can still have zero entries there.

\prfhead{Step 2. Optimality for the linear cost}
Mix $\mW^*$ with any feasible $\wtW$. The output law is
$\Pr_X^{(\tau)}=(1-\tau)\Pr_X^*+\tau\trial_X$ for
$0\le\tau\le1$. Write $\E^*$ for expectation under $\Pr_X^*$.
Step~1 guarantees finite derivatives at the initial point.
Consequently
\begin{align*}
 0&\slt{c}\left.\frac{d}{d\tau}
              \Dkl{\Pr_X^{(\tau)}}{\xprod}\right|_{0+}\\
 &\se{d}\sum_{x\in\Omega}(\trial(x)-\Pr^*(x))(1+f^*(x))\\
 &\se{e}\tmean f^*(X)-\E^* f^*(X).
\end{align*}
\why{c}The minimum is at the initial endpoint.
\why{d}At positive $z$ the derivative of $z\log(z/y)$
is $1+\log(z/y)$. Multiply by the derivative
$\trial(x)-\Pr^*(x)$ of the entry.
\why{e}The constant $1$ contributes
$\sum_x\trial(x)-\sum_x\Pr^*(x)=0$.
The last line shows that $\mW^*$ minimizes the expected
cost. Its value $\E^* f^*(X)$ equals
$\Dkl{\Pr_X^*}{\xprod}=V_m$ by the definition of $f^*$
and \eqn{primal}.
\end{IEEEproof}

\section{Comparison of the Proofs and Sharpness of the Transport Bound}\label{sec:gap}
\subsection{Comparison of the Remainders}
Fix $\mW$ and a decomposition $(\vl,\mR)$. The first
proof gave the exact slack in \eqn{slack}. To compare it
with the second proof, we keep the terms dropped in the
transport argument. First we separate the contribution of
the joint output law from the contributions of the individual
coordinates. We then locate the correction $-\log Z_f$
within the first contribution.

The value of the potentials in \eqn{cert} is
$F(\phi)=\langle\beta\rangle$. Add and subtract this value
in the slack. By \eqn{cost},
\begin{align*}
 &K_{\mW}(\vq)-\Delta_g(\vl,\mR)\\
 &\se{a}\big[\TC(X)-\langle\beta\rangle\big]\\
 &\quad+\Big[\langle\beta\rangle+\sum_i I(C;D\given X_i)
                         -\Delta_g(\vl,\mR)\Big].
\end{align*}
\why{a}Expand $K_{\mW}(\vq)$ and group the two copies of
$\langle\beta\rangle$ with opposite signs.
The next two identities give the values of the two
brackets. Together they recover exactly the remainder
of Proposition~\ref{prop:gap}.

\begin{lemma}[Joint output term]\label{lem:jointgap}
For the given channel and decomposition,
\begin{equation}
 \TC(X)-\langle\beta\rangle
  =\sum_t\lambda_t\big[\TC_{\rowt}(X)+J_{\rowt}(CD\given X)\big].
 \el{bridge}
\end{equation}
\end{lemma}

\begin{lemma}[Individual output terms]\label{lem:coordgap}
For the same channel and decomposition,
\begin{align*}
 &\langle\beta\rangle+\sum_i I(C;D\given X_i)-\Delta_g(\vl,\mR)\\
 &\quad=\sum_t\lambda_t\sum_i\Big[I_{\rowt}(C;D\given X_i)
                      +\sum_{V\in\inp}J_{\rowt}(X_i\given V)\Big].
\end{align*}
\end{lemma}

\prfhead{Comparison with the first proof}
Substitute the two lemmas in (a). Within each component
the total correlation and the $m$ conditional mutual
informations sum to $K_{\mW}(\rowt)$ by \eqn{cost}.
The remaining $1+2m$ conditional divergences sum to
$J_{\mathrm{tot}}(\rowt)$ by \eqn{rem}. Averaging gives
\eqn{slack}.

\prfhead{The four-variable case}
With $X=AB$ and $T=A$, the first bracket is the
difference between $I(A;B)$ and the explicit lower bound
in \eqn{origcert}. There is also a short way to verify
its sign. For any feasible $\wtW$, let
\[
 \Delta_{AB}=\sum_{a_0}\lambda_{a_0}\Dkl{\vq^{(a_0)}\wtW}{\vq\wtW}.
\]
This is the entropy of the joint output minus the mean
of the component output entropies, by the same expansion
as in \eqn{outkl}. Write $\tinfo_{\vq^{(a_0)}}(A;B)$ for the
mutual information computed under $\vq^{(a_0)}\wtW$. Then
\begin{align*}
 \Delta_{AB}
 &\slt{a}\sum_{a_0}\lambda_{a_0}\Dkl{\vq^{(a_0)}}{\vq}
   \se{b}I(A;CD),\\
 \tinfo(A;B)
 &\se{c}\Delta_A+\Delta_B-\Delta_{AB}\\
 &\quad+\sum_{a_0}\lambda_{a_0}\tinfo_{\vq^{(a_0)}}(A;B)\\
 &\sgt{d}\Delta_A+\Delta_B-I(A;CD).
\end{align*}
\why{a}Use data processing for relative entropy under
the common channel $\wtW$.
\why{b}Use $\vq^{(a_0)}=\Pr_{CD\given A=a_0}$.
\why{c}Expand each mutual information into three
entropies. The component marginals are fixed by
\eqn{outrow}, so their two entropy differences are
exactly \eqn{origM}.
\why{d}Use (a)--(b) and nonnegativity of the component
mutual informations. Taking the minimum gives \eqn{origcert}.
For arbitrary $m$, the conditional divergence in
\eqn{bridge} measures the loss in data processing.

\begin{IEEEproof}[Proof of Lemma~\ref{lem:jointgap}]
To derive \eqn{bridge}, we need to express $d_{CD}(\vr)$
in terms of the full output $X$. Factor the same joint
law in two orders. The divergence chain rule, expanded in
Step~2 of Lemma~\ref{lem:one}, gives
\begin{align*}
 d_{CDX}(\vr)
 &\se{a}d_{CD}(\vr)+J_{\vr}(X\given CD)
 \se{b}d_{CD}(\vr),\\
 d_{CDX}(\vr)
 &\se{c}d_X(\vr)+J_{\vr}(CD\given X).
\end{align*}
\why{a}Factor the joint mass at $CD$.
\why{b}The output channel $\mW$ is the same at both inputs.
\why{c}Factor at $X$ instead.
Thus $d_{CD}(\vr)=d_X(\vr)+J_{\vr}(CD\given X)$.
Substitute this into \eqn{beta} and average over the rows.
\begin{align*}
 \langle\beta\rangle
 &\se{d}\sum_i\langle d_{X_i}\rangle-\langle d_X\rangle
                 -\sum_t\lambda_t J_{\rowt}(CD\given X),\\
 \sum_i\langle d_{X_i}\rangle-\langle d_X\rangle
 &\se{e}\sum_i H(X_i)-H(X)\\
 &\quad-\sum_t\lambda_t\Big[\sum_i H_{\rowt}(X_i)-H_{\rowt}(X)\Big]\\
 &\se{f}\TC(X)-\sum_t\lambda_t\TC_{\rowt}(X).
\end{align*}
\why{d}Replace $d_{CD}$ by the sum just obtained.
\why{e}Use the entropy difference in the proof of Lemma~\ref{lem:inputgap}
for $X$ and for each $X_i$.
\why{f}Use \eqn{tc} first at $\vq$ and then at each $\rowt$.
Substituting (f) into (d) and moving $\langle\beta\rangle$
to the other side gives \eqn{bridge}.
\end{IEEEproof}

\begin{IEEEproof}[Proof of Lemma~\ref{lem:coordgap}]
For the second bracket we use the full equality in
\eqn{single}. For a single row, sum its left side over $i$.
The result is
\begin{align*}
 &\sum_i d_{X_i}(\vr)+\sum_i\E_{\vr}\ell_i
                    -m[d_C(\vr)+d_D(\vr)]+m d_{CD}(\vr)\\
 &\se{a}\beta(\vr)+\sum_i\E_{\vr}\ell_i-\beta_g(\vr).
\end{align*}
\why{a}Combine the coefficients of $d_{CD}$ in \eqn{beta}
and $-\beta_g$ from \eqn{b}. Their sum is $-1+(m+1)=m$.
Consequently
\begin{align*}
 &\langle\beta\rangle+\sum_i I(C;D\given X_i)-\Delta_g(\vl,\mR)\\
 &\se{b}\sum_t\lambda_t
     \Big[\beta(\rowt)+\sum_i\E_{\rowt}\ell_i-\beta_g(\rowt)\Big]\\
 &\se{c}\sum_t\lambda_t\sum_i\Big[I_{\rowt}(C;D\given X_i)
                      +\sum_{V\in\inp}J_{\rowt}(X_i\given V)\Big].
\end{align*}
\why{b}Use the mean of $\ell_i$ in the proof of
Lemma~\ref{lem:compare} and apply \eqn{bavg}.
\why{c}For each $t$, replace the sum of the left sides of
\eqn{single} by the sum of the right sides.
\end{IEEEproof}

\prfhead{\pdfbookmark[3]{Where the support correction enters}{reading21}%
Where the support correction enters}
In \eqn{bridge} the subtracted quantity is $F(\phi)$.
The dual objective in \eqn{dual} is larger by $-\log Z_f$.
To see which part of the first bracket accounts for that
improvement, return to the original channel.
Substitution of \eqn{costf} into the definition of
$\mQ_f$ gives $[\mQ_f]_x=[\mQ]_x/Z_f$ on $\Omega$,
with zero mass elsewhere. Then
\begin{equation}
\begin{aligned}
 &\TC(X)-\langle\beta\rangle\\
 &\se{a}\Dkl{\Pr_X}{\xprod}-F(\phi)\\
 &\se{b}\Dkl{\Pr_X}{\mQ_f}-\log Z_f+\E f(X)-F(\phi)\\
 &\se{c}\Dkl{\Pr_X}{\mQ_f}-\log Z_f\\
 &\quad+\sum_{cd,x}\Pr(cdx)\Big[f(x)-\sum_i\phi_{X_i\given cd}(x_i)\Big]\\
 &\se{d}\Dkl{\Pr_X}{\mQ_f}-\log Z_f\\
 &\quad+\sum_{cd,x}\Pr(cdx)\Dkl{\Pr_{T\given CD=cd}}{\post_x}.
\end{aligned}\el{bridgesupport}
\end{equation}
\why{a}Use \eqn{tc} and Lemma~\ref{lem:cert}.
\why{b}Use Step~1 of Proposition~\ref{prop:dual} with
$\wtW=\mW$, so that $\trial_X=\Pr_X$.
\why{c}Both averages can be taken under $\Pr_{CDX}$.
Summing over $cd$ gives the mean of $f$ and summing out
all outputs except $X_i$ gives the $i$th part of $F(\phi)$.
\why{d}Use the identity in Step~1 of Lemma~\ref{lem:cert}.
The two divergences in the last expression are nonnegative.
Since $Z_f=\mQ(\Omega)$, the term $-\log Z_f$ is positive
exactly when $\mQ$ puts positive mass outside $\Omega$.

\prfhead{\pdfbookmark[3]{A binary example with Z = 11/12}{reading22}%
A binary example with a strict correction}
We identify the output pair that no feasible channel can
produce and compute the probability $\mQ$ assigns to it.
Let $B=C=D$ be a fair bit. In the input order $00,11$
and output order $0,1$, choose
\[
 \vq=(1/2,1/2),\quad
 \mM_A=\begin{pmatrix}1&0\\1/2&1/2\end{pmatrix},\quad
 \mM_B=\begin{pmatrix}1&0\\0&1\end{pmatrix}.
\]
When $CD=00$ the only output is $00$. When $CD=11$
the output can be $01$ or $11$, each with probability
$1/2$. These choices exhaust all possible plans because
$B$ is determined by $CD$. With $A$ indexing the rows,
\[
 (\Pr(ab))_{a,b}
 \se{a}\tfrac12\begin{pmatrix}1&0\\0&0\end{pmatrix}
        +\tfrac12\begin{pmatrix}0&1/2\\0&1/2\end{pmatrix}
 \se{b}\begin{pmatrix}1/2&1/4\\0&1/4\end{pmatrix}.
\]
\why{a}Average the two conditional tables with the given
input weights.
\why{b}Add the entries. Only $ab=10$ has probability zero.

Use $T=A$. The row sums give $\vl=(3/4,1/4)$.
Since $B$ identifies $CD$, the columns also identify the
input. Normalizing each row yields
\[
 \mR\se{a}\begin{pmatrix}
 (1/2)/(3/4)&(1/4)/(3/4)\\ 0&(1/4)/(1/4)
 \end{pmatrix}
 \se{b}\begin{pmatrix}2/3&1/3\\0&1\end{pmatrix}.
\]
\why{a}Condition on each value of $A$.
\why{b}Evaluate the fractions.
The channel $\mM_B$ is the identity, so $\mR\mM_B=\mR$.
For the other output we obtain
\[
 \mR\mM_A
 \se{a}\begin{pmatrix}2/3+1/6&1/6\\1/2&1/2\end{pmatrix}
 \se{b}\begin{pmatrix}5/6&1/6\\1/2&1/2\end{pmatrix}.
\]
\why{a}The first row uses weights $2/3,1/3$ on the rows of
$\mM_A$, and the second selects its last row.
\why{b}Add the two terms in the first entry.

Now label $0$ gives positive probabilities to both $A=1$
and $B=0$. Taking the product within this label creates
mass at $10$. In fact,
\begin{align*}
 \mQ
 &\se{a}\tfrac34\begin{pmatrix}5/6\\1/6\end{pmatrix}
                      \begin{pmatrix}2/3&1/3\end{pmatrix}
   +\tfrac14\begin{pmatrix}1/2\\1/2\end{pmatrix}
                      \begin{pmatrix}0&1\end{pmatrix}\\
 &\se{b}\begin{pmatrix}5/12&5/24\\1/12&1/24\end{pmatrix}
             +\begin{pmatrix}0&1/8\\0&1/8\end{pmatrix}
 \se{c}\begin{pmatrix}5/12&1/3\\1/12&1/6\end{pmatrix}.
\end{align*}
\why{a}Apply \eqn{origQ} using the two output rows at each label.
\why{b}Multiply each pair of entries by the label weight.
In particular the first label contributes
$(3/4)(1/6)(2/3)=1/12$ at $10$.
\why{c}Add the tables. Removing the entry at $10$ leaves
$Z=1-1/12=11/12$. Hence the correction in
\eqn{zysupport} is $\log(12/11)>0$.

\subsection{Why Copy \texorpdfstring{$A$ over $CD$}{A over CD}?}\label{sec:copy}
Zhang and Yeung \cite[Sec.~III]{zy} used two auxiliary variables.
The proof of Dougherty, Freiling, and Zeger \cite[Sec.~III]{dfz}
uses just one. In our notation it introduces $A'$ satisfying
\[
 \Pr_{A'CD}=\Pr_{ACD},\qquad I(A';AB\given CD)=0.
\]
For $m=2$, $X_1=A$ and $X_2=B$, the two properties
follow from a single factorization.

\begin{lemma}[The law of the input label]\label{lem:labelcopy}
Draw $A'$ with weights $\vl$, use row $A'$ of $\mR$
for $CD$, and use $\mW$ for $AB$ given $CD$. Then
\[
 \Pr(a'cdab)=\lambda_{a'}[\mR]_{cd\given a'}\Pr(ab\given cd)
\]
preserves the given law of $ABCD$ and satisfies both
single-copy requirements above.
\end{lemma}

\prfhead{The choice of label}
Keep one of the three terms $I(C;D\given A)$ on the
right of \eqn{zy} to pair with $I(C;D\given B)$. Move
the other two terms and $I(A;CD)$ to the left. With
$g$ from \eqn{g2}, that side becomes
\begin{align*}
 &2I(C;D)-2I(C;D\given A)-I(A;CD)\\
 &\se{a}2I(C;D)-H(CD)
        -\big[2I(C;D\given A)-H(CD\given A)\big]\\
 &\se{b}g(\vq)-\sum_a\lambda_a g(\rowa).
\end{align*}
\why{a}Expand $I(A;CD)=H(CD)-H(CD\given A)$.
\why{b}Use the two averages in \eqn{twoaverages}.
The same $A$ supplies the conditioning in both averages.
Thus its law gives the weights and its conditional input
laws give the rows in precisely the difference we need.

\begin{IEEEproof}[Proof of Lemma~\ref{lem:labelcopy}]
The three factors are a probability row and two channels,
so the displayed masses are nonnegative and sum to one.
We reserve $a'$ for the row label and $a$ for the output.
To check the two prescribed marginals, sum first over
the label and then, separately, over the outputs.
\begin{align*}
 \sum_{a'}\Pr(a'cdab)
 &\se{a}\Pr(ab\given cd)\sum_{a'}\lambda_{a'}[\mR]_{cd\given a'}\\
 &\se{b}q_{cd}\Pr(ab\given cd)
 \se{c}\Pr(abcd),\\
 \sum_{a,b}\Pr(a'cdab)
 &\se{d}\lambda_{a'}[\mR]_{cd\given a'}\\
 &\se{e}\Pr(A=a',CD=cd).
\end{align*}
\why{a}Factor out the common channel entry.
\why{b}Use the $cd$ entry of \eqn{bayesmatrix}.
\why{c}Use the original channel factorization.
\why{d}The output row sums to one.
\why{e}Use \eqn{originalsplit} with $a'$ indexing the
input row. Thus the original law is preserved, and the
$A'CD$ marginal is the specified $ACD$ marginal.

\prfhead{The conditioning pair}
Divide the joint mass by $q_{cd}>0$. For each supported $cd$,
\begin{align*}
 \Pr(a'ab\given cd)
 &\se{a}\frac{\lambda_{a'}[\mR]_{cd\given a'}}{q_{cd}}
                    \Pr(ab\given cd)\\
 &\se{b}\Pr(A'=a'\given cd)\Pr(ab\given cd),\\
 \Pr(A'=a'\given cd)&\se{c}\frac{\lambda_{a'}[\mR]_{cd\given a'}}{q_{cd}}
                 \se{d}\Pr(A=a'\given cd).
\end{align*}
\why{a}Condition the constructed law on $cd$.
\why{b}The fraction is the $A'CD$ mass in (d) above
divided by the input mass.
\why{c}Divide the marginal in (d) above by $q_{cd}$.
\why{d}Apply \eqn{origgamma} with $a=a'$.
The factorization in (b) gives $I(A';AB\given CD)=0$
by \cite[Th.~2.34]{yeung08}, the second required property.
\end{IEEEproof}

In general both input coordinates matter. Drawing $A'$
from $C$ alone with independent randomness would force
$I(A';D\given C)=0$, whereas the required marginal gives
$I(A';D\given C)=I(A;D\given C)$. For example, take $A=D$
a fair bit independent of $C$. The latter value is $\log 2$.
Exchanging $C$ and $D$ gives the corresponding obstruction
to drawing $A'$ from $D$ alone.

In Section~\ref{sec:zyvar} the label selects the Jensen
inputs $\rowa$. In Section~\ref{sec:zyot} its conditional
distribution is exactly the row $\Pr_{A\given CD=cd}$ used in
\eqn{origpot}. These are the two appearances of the same
single-copy law.

\subsection{A Strict Gap for the Restricted Family}
The dual formula \eqn{dual} allows all feasible costs
and potentials. The explicit formulas
\eqn{costf}--\eqn{explicit} use only those obtained from
a decomposition of the input. We compare the two optima
on binary channels. All output pairs will be attainable,
so a strict gap here cannot be attributed to a missing
support correction.

\begin{proposition}[A strict gap on binary channels]\label{prop:strict}
Let $m=2$, let $C$ be a fair bit and $D$ be constant, and prescribe
both channels by
$\Pr(X_i\ne c\given C=c)=\epsilon$ on binary output alphabets
for each $c$, where
\[
 (1-1/\sqrt{2})/2\le\epsilon<1/4 .
\]
For the binary entropy $h(x)=-x\log x-(1-x)\log(1-x)$ one has
\begin{equation}
 \sup_{(\vl,\mR):\,\vl\mR=\vq}\langle\beta\rangle=0
 \quad\text{and}\quad
 V_2=\log 2-h(2\epsilon)>0 .
 \el{strict}
\end{equation}
Here $\Omega=\cX$, so $Z_f=1$ for every cost in \eqn{costf}.
\end{proposition}
We shall use two facts. The first computes the optimum
over all conditional couplings. The second bounds the
contribution of each row to the restricted family.

\begin{lemma}[Binary couplings]\label{lem:binarycouple}
Under the hypotheses of Proposition~\ref{prop:strict},
$u=\Pr(X_1\ne X_2)$ satisfies $u\le 2\epsilon$, with
equality attainable. Every feasible law has
$I(X_1;X_2)=\log 2-h(u)$.
\end{lemma}

\begin{lemma}[Binary component bound]\label{lem:binarycomponent}
Let $z=2\Pr_{\vr}(C=1)-1$ and $\sigma=1-2\epsilon$.
Write $d(z)$ for the divergence of a bit with probability
$(1+z)/2$ of one from a fair bit. Then
\[
 \beta(\vr)=2d(\sigma z)-d(z),\qquad
 d(\sigma z)\le\sigma^2 d(z).
\]
\end{lemma}

\begin{IEEEproof}[Proof of Proposition~\ref{prop:strict}]
By Lemma~\ref{lem:binarycouple}, the largest possible
disagreement is $2\epsilon<1/2$. The binary entropy is
strictly increasing up to $1/2$, since its derivative on
$(0,1/2)$ is $\log((1-u)/u)>0$. Thus the minimum is
$\log 2-h(2\epsilon)>0$. For the restricted family, take
any component and apply Lemma~\ref{lem:binarycomponent}.
\[
 \beta(\vr)
 \se{a}2d(\sigma z)-d(z)
 \slt{b}(2\sigma^2-1)d(z)
 \slt{c}0 .
\]
\why{a}Use the formula for $\beta$ in the lemma.
\why{b}Apply the bound for $d(\sigma z)$.
\why{c}The lower bound on $\epsilon$ gives
$\sigma\le1/\sqrt{2}$ and $d(z)$ is nonnegative.
Averaging cannot increase the upper bound zero. The
one-row decomposition $\vr=\vq$ has $z=0$, hence attains
zero. Finally, $\epsilon$ and $1-\epsilon$ are both
positive, so every output pair belongs to $\Omega_{cd}$
at each input. Therefore $\Omega=\cX$ and
$Z_f=\mQ(\cX)=1$ for every decomposition. This proves
\eqn{strict}.
\end{IEEEproof}

\begin{IEEEproof}[Proof of Lemma~\ref{lem:binarycouple}]
Each output is fair since
$\Pr(X_i=1)=(1-\epsilon)/2+\epsilon/2=1/2$.
Let $u=\Pr(X_1\ne X_2)$. Equal row and column totals
force the two off-diagonal entries to be equal. Since
their sum is $u$, the joint table is
\[
 \begin{pmatrix}
 (1-u)/2 & u/2\\ u/2 & (1-u)/2
 \end{pmatrix}.
\]
In either row the conditional probability of disagreement
is $u$. Thus
\begin{align*}
 I(X_1;X_2)
 &\se{a}H(X_2)-H(X_2\given X_1)\\
 &\se{b}\log 2-h(u).
\end{align*}
\why{a}Use the entropy expression for mutual information.
\why{b}The output $X_2$ is fair and both conditional
entropies equal $h(u)$.

To minimize this expression, bound the disagreement.
If $X_1\ne X_2$ at least one output differs from $C$.
Therefore
\begin{align*}
 u&\slt{c}\Pr(X_1\ne C)+\Pr(X_2\ne C)
   \se{d}2\epsilon\steprel{e}{<}\tfrac12,\\
 \log 2-h(u)&\sgt{f}\log 2-h(2\epsilon)\steprel{g}{>}0 .
\end{align*}
\why{c}Apply the union bound.
\why{d}Average each error probability over $C$.
\why{e}Use $\epsilon<1/4$.
\why{f}The derivative $h'(u)=\log((1-u)/u)$ is positive on
$(0,1/2)$, and $h$ is continuous at zero.
\why{g}Use $h(1/2)=\log 2$.

This bound is attained. Conditional on $C=c$, put masses
$1-2\epsilon,\epsilon,\epsilon$ on $(c,c)$, $(1-c,c)$,
and $(c,1-c)$, respectively. They sum to one. Each
coordinate has error probability $\epsilon$ and the two
single errors are disjoint. Thus $u=2\epsilon$, which
gives the stated $V_2$.
\end{IEEEproof}

\begin{IEEEproof}[Proof of Lemma~\ref{lem:binarycomponent}]
For an arbitrary input row let $\Pr_{\vr}(C=1)=(1+z)/2$,
where $-1\le z\le1$. Write $\sigma=1-2\epsilon$.
Under the prescribed channel,
\begin{align*}
 \Pr_{\vr}(X_i=1)
 &\se{a}(1-\epsilon)\tfrac{1+z}{2}
               +\epsilon\tfrac{1-z}{2}\\
 &\se{b}\tfrac{1+\sigma z}{2}.
\end{align*}
\why{a}Condition on the two values of $C$.
\why{b}Collect the coefficient of $z$.
The divergence of a bit of bias $z$ from a fair bit is
\[
 d(z)=\tfrac12\big[(1+z)\log(1+z)+(1-z)\log(1-z)\big].
\]
Indeed, division by the fair mass $1/2$ gives likelihood
ratios $1+z$ and $1-z$. Since $D$ is constant, we have
$d_{CD}(\vr)=d(z)$, and both output divergences equal
$d(\sigma z)$. Hence \eqn{beta} gives
$\beta(\vr)=2d(\sigma z)-d(z)$.

\prfhead{Comparison of the two divergences}
We will show $d(\sigma z)\le\sigma^2d(z)$. On $(-1,1)$,
differentiation gives
$d'(z)=\tfrac12\log((1+z)/(1-z))$ and
$d''(z)=1/(1-z^2)$. It follows that
\begin{align*}
 \frac{d^2}{dz^2}d(\sigma z)
 &\se{a}\frac{\sigma^2}{1-\sigma^2z^2}
 \slt{b}\frac{\sigma^2}{1-z^2}
 \se{c}\frac{d^2}{dz^2}[\sigma^2d(z)] .
\end{align*}
\why{a}Apply the chain rule twice.
\why{b}Use $0\le\sigma\le1$ and $|z|<1$.
\why{c}Use the formula for $d''$.
Thus $\sigma^2d(z)-d(\sigma z)$ is convex on $(-1,1)$.
Its derivative and value at zero are both zero, so the
tangent line at zero is the constant zero function.
Convexity puts the difference above that line. Continuity
extends the inequality to $z=\pm1$.
\end{IEEEproof}

\prfhead{\pdfbookmark[3]{Optimal potentials on binary channels}{reading23}%
The optimal potentials in this example}
We can see the gap in \eqn{strict} directly in the
dual problem. At the optimum of Lemma~\ref{lem:binarycouple}, the output
table has diagonal entries $(1-2\epsilon)/2$ and
off-diagonal entries $\epsilon$. Each entry of the product distribution
is $1/4$. Dividing by $1/4$ and taking logarithms as in
Lemma~\ref{lem:tangent} gives
\begin{align*}
 f^*(00)=f^*(11)&\se{a}\log\frac{(1-2\epsilon)/2}{1/4}
                      \se{b}\log[2(1-2\epsilon)],\\
 f^*(01)=f^*(10)&\se{c}\log\frac{\epsilon}{1/4}
                      \se{d}\log(4\epsilon).
\end{align*}
\why{a}Use the probability of $00$ or $11$.
\why{b}Divide by $1/4$.
\why{c}Use the probability of $01$ or $10$.
\why{d}Divide by $1/4$.
At input $cd$ we want equality in \eqn{pot} for the three
output pairs of positive probability under the optimal coupling.
Use the same potential for both coordinates. At $(c,c)$ each
potential must contribute half the diagonal cost. Equality at
$(1-c,c)$ fixes the other value. For $i=1,2$, this gives
\begin{align*}
 \phi^*_{X_i\given cd}(c)&=\tfrac12 f^*(00),\\
 \phi^*_{X_i\given cd}(1-c)&=f^*(01)-\tfrac12 f^*(00).
\end{align*}
Equality also holds at $(c,1-c)$. At the remaining pair
$(1-c,1-c)$ the sum is $2f^*(01)-f^*(00)$, at most
$f^*(00)$ since $4\epsilon<2(1-2\epsilon)$.
Thus the potentials are feasible. Their value is
\begin{align*}
 F(\phi^*)-\log Z_{f^*}
 &\se{a}F(\phi^*)\\
 &\se{b}(1-2\epsilon)f^*(00)+2\epsilon f^*(01)\\
 &\se{c}\log 2-h(2\epsilon).
\end{align*}
\why{a}Step~2 of Proposition~\ref{prop:dual} gives $Z_{f^*}=1$.
\why{b}For either input, the pairs $(c,c)$, $(1-c,c)$ and
$(c,1-c)$ have probabilities $1-2\epsilon,\epsilon,\epsilon$,
respectively. Equality holds in \eqn{pot} for all three,
so both inputs give the same expectation.
\why{c}Separate $\log 2$ in both costs. The remaining terms
are $(1-2\epsilon)\log(1-2\epsilon)+2\epsilon\log(2\epsilon)$.
These potentials attain the positive optimum in \eqn{strict},
while every choice in \eqn{costf}--\eqn{explicit} gives
a value at most zero.

\section{Countable Alphabets}\label{sec:countable}
The finite proofs use entropy differences, which can
be undefined on a countable alphabet. The final inequality
\eqn{mmrv}, however, can be written entirely as a comparison
of sums of nonnegative quantities. We will apply the finite
result to truncated variables and pass to this form of the
limit.

\begin{proposition}[Countable alphabets]\label{prop:countable}
Inequalities \eqn{mmrv} and \eqn{zy} hold for countably valued
variables with mutual information and total correlation defined
by relative entropy, allowing the value $+\infty$.
Conditional mutual information is the average of the
conditional divergences over the conditioning variable.
\end{proposition}
The order of the limits matters for this proof. Refining the
two variables whose mutual information we measure gives a
monotone sequence. Refining the variable we condition on
has no such general property. We therefore remove the
truncation of the conditioning variables first.
Enumerate each alphabet. Write $U^{[k]}$ for the variable
that keeps its first $k$ symbols separate and merges the
others into one extra symbol. If the alphabet is exhausted,
take $U^{[k]}=U$.

\begin{lemma}[Refining the measured variables]\label{lem:refine}
Let two probability laws on a countable set be grouped
by successive refinements of a partition. If every atom
is eventually isolated, the grouped divergences increase
to the original divergence, possibly infinite.
\end{lemma}

\begin{lemma}[Truncating the conditioning variable]\label{lem:tail}
Let $C_j=C^{[j]}$, $D_j=D^{[j]}$ and let $M_j$ be the
smaller of their alphabet sizes. For countable $U$, let
$\tau_k$ be the probability of its merged tail. Then
\[
 |I(C_j;D_j\given U^{[k]})-I(C_j;D_j\given U)|
 \le \tau_k\log M_j .
\]
\end{lemma}

\begin{IEEEproof}[Proof of Proposition~\ref{prop:countable}]
\prfhead{\pdfbookmark[2]{First limit -- conditioning variables}{reading24}%
Step 1. Remove truncation of the conditioning variables}
Fix $C_j=C^{[j]}$ and $D_j=D^{[j]}$. Write
$X^{[k]}=X_1^{[k]}\cdots X_m^{[k]}$. For each $k$ the
finite version of \eqn{mmrv} gives
\[
\begin{aligned}
 m I(C_j;D_j)
 &\le \TC(X^{[k]})+I(T^{[k]};C_jD_j)\\
 &\quad+\sum_i I(C_j;D_j\given X_i^{[k]})\\
 &\quad+m I(C_j;D_j\given T^{[k]}).
\end{aligned}
\]
By Lemma~\ref{lem:refine}, the first two terms on the right
converge to $\TC(X)$ and $I(T;C_jD_j)$. Indeed, truncation
of separate coordinates preserves product laws, and each
tuple is eventually isolated. For $U=X_i$ and $U=T$,
Lemma~\ref{lem:tail} gives convergence of each conditional
term since $j$ is fixed and $\tau_k\downarrow0$.
Thus taking $k\to\infty$ gives
\[
\begin{aligned}
 m I(C_j;D_j)
 &\le\TC(X)+I(T;C_jD_j)\\
 &\quad+\sum_i I(C_j;D_j\given X_i)
        +mI(C_j;D_j\given T).
\end{aligned}
\]

\prfhead{\pdfbookmark[2]{Second limit -- the input pair}{reading25}%
Step 2. Remove truncation of the input pair}
As $j$ increases, Lemma~\ref{lem:refine} gives convergence of $I(C_j;D_j)$
and $I(T;C_jD_j)$ to the corresponding untruncated
quantities. For every $u$ of positive probability the
same argument under $\Pr_{CD\given U=u}$ gives
$I(C_j;D_j\given U=u)\uparrow I(C;D\given U=u)$. Hence
\begin{align*}
 \lim_j I(C_j;D_j\given U)
 &\se{a}\lim_j\sum_u\Pr(u)I(C_j;D_j\given U=u)\\
 &\se{b}\sum_u\Pr(u)I(C;D\given U=u)\\
 &\se{c}I(C;D\given U).
\end{align*}
\why{a}Expand the conditional average.
\why{b}Use monotone convergence on the nonnegative summands.
\why{c}Use the divergence definition of conditional
mutual information. Passing to the limit in the bound
from Step~1 now gives \eqn{mmrv}. All sums have nonnegative
terms, so no subtraction of infinities occurs.
Setting $m=2$, $T=X_1=A$, $X_2=B$ and collecting the
three terms $I(C;D\given A)$ gives \eqn{zy}.
\end{IEEEproof}

\begin{IEEEproof}[Proof of Lemma~\ref{lem:refine}]
Let $p,q$ be probability laws on the same countable set.
A set $E$ in a partition may contain infinitely many atoms.
We prove the log-sum inequality using nonnegative terms
to cover $D(p\Vert q)=+\infty$. For $s=p(E)>0$ and
$t=q(E)>0$, put
\[
 \Psi(s,t)=s\log(s/t)-s+t.
\]
This quantity is nonnegative by $\log(t/s)\le t/s-1$.
Set $\Psi(0,t)=t$ for $t\ge0$ and $\Psi(s,0)=+\infty$
for $s>0$. Summing $\Psi$ over a partition gives the
divergence of the grouped laws. Indeed, the extra terms
$-s+t$ are absolutely summable with total zero, since
each law has mass one.

Split $E$ into finitely or countably many disjoint sets
$E_j$ with $s_j=p(E_j)$ and $t_j=q(E_j)$. For $s,t>0$,
\begin{align*}
 \Psi(s_j,t_j)
 &\se{a}s\Psi(s_j/s,t_j/t)\\
 &\quad+s_j\log(s/t)+(1-s/t)t_j,\\
 \sum_j\Psi(s_j,t_j)
 &\se{b}s\sum_j\Psi(s_j/s,t_j/t)+\Psi(s,t)\\
 &\sgt{c}\Psi(s,t).
\end{align*}
\why{a}Expand the right side. The logarithm in its first
term splits as $\log(s_j/t_j)-\log(s/t)$ for positive
masses. The conventions above give the same identity when
a part has zero mass under either law.
\why{b}The last two terms are absolutely summable. Their
sums are $s\log(s/t)$ and $t-s$.
\why{c}The remaining series has nonnegative terms.
If $s=0$, the contributions add to $\sum_j t_j=t$.
If $s>0$ and $t=0$, at least one part has positive
$s_j$ and zero $t_j$, giving infinite divergence on
both sides. Hence every refinement increases or preserves
divergence. Refining the partition into singletons
therefore bounds the grouped divergence above by $D(p\Vert q)$.

Consider refining partitions that eventually isolate every
atom. Once all atoms of a finite subset are isolated, the
sum of their nonnegative contributions is a lower bound
on the grouped divergence. Taking the supremum over all
finite subsets gives $D(p\Vert q)$ as a lower bound on
the limit. The upper bound above proves convergence.
Coordinatewise truncation has this isolation property.
It also sends a product law to the product of its truncated
marginals, since a product law assigns each rectangle the product of its marginal probabilities.
These observations apply to both mutual information and
total correlation in divergence form.
\end{IEEEproof}

\begin{IEEEproof}[Proof of Lemma~\ref{lem:tail}]
Let $E_k$ denote the merged tail event for $U$.
Thus $\tau_k=\Pr(E_k)$. If $\tau_k=0$
the two conditional averages already agree. Otherwise
the contributions from the first $k$ symbols cancel, giving
\begin{align*}
 &I(C_j;D_j\given U^{[k]})-I(C_j;D_j\given U)\\
 &\se{a}\tau_k I(C_j;D_j\given E_k)\\
 &\quad-\sum_{u\ {\rm in\ the\ tail}}\Pr(u)I(C_j;D_j\given U=u).
\end{align*}
\why{a}Expand both averages. The extra symbol of $U^{[k]}$
contributes the mutual information under the conditional
law given the event $E_k$.

Under any conditioning event of positive
probability the mutual information is at most the smaller
entropy, hence at most $\log M_j$ by
\cite[Prop.~2.19 and Th.~2.43]{yeung08}. Both nonnegative
tail terms in (a) are therefore at most $\tau_k\log M_j$.
It follows that
\begin{align*}
 &\big|I(C_j;D_j\given U^{[k]})-I(C_j;D_j\given U)\big|\\
 &\qquad\slt{b}\tau_k\log M_j\ \longrightarrow\ 0 .
\end{align*}
\why{b}Two numbers in $[0,\tau_k\log M_j]$ differ by at
most the length of this interval.
\end{IEEEproof}

\section{Conclusion}
Both proofs of the Zhang--Yeung inequality use the
decomposition $\vq=\sum_a\lambda_a\rowa$ of the law of
$CD$ into its conditional laws given $A=a$. In \eqn{zy},
retain one occurrence of
$I(C;D\given A)$ alongside $I(C;D\given B)$. Moving the other
two occurrences and $I(A;CD)$ to the left gives precisely
the difference $g(\vq)-\sum_a\lambda_a g(\rowa)$ in
\eqn{origJ}.

With the channel fixed, the conditional laws $\rowa$
are the points at which we evaluate the convex function
$L=g-K$. Convexity applies to the combination even though
$g$ itself need not be convex. With the two three-variable
marginals fixed, we pass the same input laws through the
marginal channels to construct the cost and potentials in
\eqn{origQ}--\eqn{origpot}. Averaging each potential against its
prescribed marginal gives the lower bound on $I(A;B)$
used in \eqn{origsum}.

Lemma~\ref{lem:labelcopy} makes the connection precise.
If we retain the label of the selected input law and pass
the input through the original channel, the label has
exactly the joint law required of the copy of $A$ over $CD$.
Thus the choice of auxiliary variable in the single-copy
proof can be read from the same decomposition that yields
the two proofs in Section~\ref{sec:zy}.

\appendices
\section{An Alternative Proof by a Weighted H\"older Inequality}
\label{sec:holder}
We give a third proof of \eqn{main} for finite alphabets.
The goal is to put an explicit quantity between
$\Delta_g(\vl,\mR)$ and $K_{\mW}(\vq)$. We first express
$K_{\mW}(\vq)$ as the expectation of a log likelihood ratio.
A weighted H\"older inequality will bound an exponential
of this log ratio. Taking logarithms will then give the
desired information inequality. The last part of the appendix
uses the same weighted inequality directly on a finite group.

\prfhead{The $m+1$ likelihood ratios}
The expression in \eqn{cost} contains one total correlation
and $m$ conditional mutual informations. At a supported
outcome $cdx$, define the corresponding random likelihood
ratios by their values
\begin{equation}
 \Lambda_0=\frac{\Pr(x)}{\prod_i\Pr(x_i)},\qquad
 \Lambda_i=\frac{\Pr(cd\given x_i)}
             {\Pr(c\given x_i)\Pr(d\given x_i)}.
 \el{ratios}
\end{equation}
All factors are positive at such an outcome. Set
$\ell=\log\Lambda_0+\sum_{i=1}^m\log\Lambda_i$. Then
\begin{align*}
 \E\ell
 &\se{a}\E\log\Lambda_0+\sum_i\E\log\Lambda_i\\
 &\se{b}\TC(X)+\sum_i I(C;D\given X_i)
 \se{c}K_{\mW}(\vq).
\end{align*}
\why{a}Use linearity of expectation.
\why{b}Apply \eqn{tc} to the first ratio. For each $i$,
$\log\Lambda_i$ is the function in \eqn{ell} averaged
under the original law.
\why{c}Use \eqn{cost}.

\prfhead{\pdfbookmark[2]{The weighted inequality}{reading26}%
Choosing the exponents}
The factor $e^{-\ell}$ is the product of the $m+1$ inverse
likelihood ratios. We will attach one copy of $u(C)v(D)$
to each of the $m$ conditional factors. Taking the
$(m+1)$st root therefore gives the exponent
$\theta=m/(m+1)$ on the product of the weights.

\begin{lemma}[A weighted H\"older inequality]\label{lem:holder}
For any nonnegative functions $u$ on the alphabet of $C$ and
$v$ on the alphabet of $D$,
\begin{equation}
 \E\!\left[e^{-\ell/(m+1)}(u(C)v(D))^\theta\right]
 \le(\E u(C)\,\E v(D))^\theta .
 \el{holder}
\end{equation}
\end{lemma}

We now convert the weighted inequality into an entropy
bound. Since $u(C)v(D)$ depends only on the input, we can
first average the exponential factor conditional on $CD$.
A negative logarithm returns the result to the scale of
$\ell$. This motivates the middle quantity below.

\begin{theorem}[A refinement by conditional averaging]\label{thm:weighted}
With $\ell$ as above, put
\begin{equation}
 \kappa(cd)=-(m+1)\log\E[e^{-\ell/(m+1)}\given CD=cd].
 \el{local}
\end{equation}
For every finite decomposition of $\vq$,
\begin{equation}
 \Delta_g(\vl,\mR)\le \sum_{cd} q_{cd} \kappa(cd)\le K_{\mW}(\vq).
 \el{refined}
\end{equation}
The second inequality is strict whenever $\ell$ fails to be
constant on some conditional support given $CD=cd$ of positive mass.
\end{theorem}

For the first inequality we use a bound at one input.
The second follows directly from conditional Jensen.
We give the proof of Theorem~\ref{thm:weighted} first.

\begin{lemma}[Bound at one input]\label{lem:rowholder}
For every input row $\vr$ on $\supp\Pr_{CD}$,
\[
 \beta_g(\vr)\le\sum_{cd}\ir\kappa(cd).
\]
\end{lemma}

\begin{IEEEproof}[Proof of Theorem~\ref{thm:weighted}]
\emph{Step 1. Average the row bounds.}
The function $\kappa$ uses the original law and is common
to all component rows. Hence
\begin{align*}
 \Delta_g(\vl,\mR)
 &\se{a}\sum_t\lambda_t\beta_g(\rowt)\\
 &\slt{b}\sum_t\lambda_t\sum_{cd}[\rowt]_{cd}\kappa(cd)\\
 &\se{c}\sum_{cd}\Big[\sum_t\lambda_t[\rowt]_{cd}\Big]\kappa(cd)\\
 &\se{d}\sum_{cd}q_{cd}\kappa(cd).
\end{align*}
\why{a}Use \eqn{bavg}.
\why{b}Apply Lemma~\ref{lem:rowholder} with $\vr=\rowt$.
\why{c}Exchange the two finite sums.
\why{d}Use \eqn{split}. This proves the first bound in \eqn{refined}.

\prfhead{Step 2. Compare with the original right side}
At each supported $cd$, strict convexity of
$z\mapsto e^{-z/(m+1)}$ gives
\[
 \E[e^{-\ell/(m+1)}\given CD=cd]
 \sgt{a}\exp\!\left(-\frac{\E[\ell\given CD=cd]}{m+1}\right).
\]
\why{a}Apply Jensen under the conditional law at $cd$.
Applying the decreasing function $y\mapsto-(m+1)\log y$
to both sides reverses the inequality. Thus
$\kappa(cd)\le\E[\ell\given CD=cd]$ by \eqn{local}.
Averaging over $cd$ gives
\begin{align*}
 \sum_{cd} q_{cd}\kappa(cd)
 &\slt{b}\sum_{cd}q_{cd}\E[\ell\given CD=cd]\\
 &\se{c}\E\ell\se{d}K_{\mW}(\vq).
\end{align*}
\why{b}Use the conditional bound just obtained.
\why{c}Use total expectation.
\why{d}Use the calculation after \eqn{ratios}.
If $\ell$ is nonconstant at any input of positive weight,
Jensen's inequality is strict there. That input contributes
a strict inequality to (b), proving the last assertion.
\end{IEEEproof}

\prfhead{Proofs of the two estimates}
First apply the weighted inequality to obtain the
bound at one input. We then prove the weighted inequality
itself by H\"older's inequality.

\begin{IEEEproof}[Proof of Lemma~\ref{lem:rowholder}]
\emph{\pdfbookmark[2]{From the weighted inequality to the row bound}{reading27}%
Step 1. Choose the two weights.}
Fix any input $\vr$ on $\supp\Pr_{CD}$. The two positive
terms in \eqn{b} involve the divergences of the $C$ and
$D$ marginals. To recover their log ratios, take
\[
 u(c)=\frac{\Pr_{\vr}(c)}{\Pr(c)},\qquad
 v(d)=\frac{\Pr_{\vr}(d)}{\Pr(d)}
\]
on the original marginal supports. Their means under the
original law are one. For example,
\[
 \E u(C)\se{a}\sum_{c:\Pr(c)>0}\Pr(c)\frac{\Pr_{\vr}(c)}{\Pr(c)}
       \se{b}\sum_c\Pr_{\vr}(c)\se{c}1 .
\]
\why{a}Average the chosen weight.
\why{b}Cancel $\Pr(c)$ and use $\supp\Pr_{\vr,C}\subseteq\supp\Pr_C$.
\why{c}The trial marginal is a probability law.
The calculation for $v(D)$ uses the $D$ marginal.

\prfhead{Step 2. Apply the weighted inequality}
For each supported $cd$ denote by $b_{cd}$ the contribution
of that input to the left side of \eqn{holder}. Thus
\begin{align*}
 b_{cd}
 &=q_{cd}[u(c)v(d)]^\theta\E[e^{-\ell/(m+1)}\given CD=cd]\\
 &\se{a}q_{cd} e^{-\kappa(cd)/(m+1)}[u(c)v(d)]^\theta,\\
 \sum_{cd} b_{cd}
 &\se{b}\E\!\left[e^{-\ell/(m+1)}(u(C)v(D))^\theta\right]\\
 &\slt{c}(\E u(C)\,\E v(D))^\theta\se{d}1.
\end{align*}
\why{a}Solve \eqn{local} for the conditional expectation.
\why{b}Apply total expectation over $CD$.
\why{c}Use Lemma~\ref{lem:holder}.
\why{d}Use Step~1.
Whenever $\ir>0$, both trial marginals are positive at
$c,d$, so $b_{cd}>0$ at that pair.

\prfhead{Step 3. Return to logarithms}
On the support of $\vr$ the definition of $b_{cd}$ gives
\[
 \log\frac{\ir}{b_{cd}}
 \se{a}\log\frac{\ir}{q_{cd}}+\frac{\kappa(cd)}{m+1}
                 -\theta[\log u(c)+\log v(d)].
\]
\why{a}Separate the three factors in Step~2(a).
Averaging with weights $\ir$ yields
\begin{align*}
 &\sum_{cd:\ir>0}\ir\log\frac{\ir}{b_{cd}}\\
 &\se{b}d_{CD}(\vr)+\frac{\sum_{cd}\ir\kappa(cd)}{m+1}
               -\theta[d_C(\vr)+d_D(\vr)]\\
 &\se{c}\frac{\sum_{cd}\ir\kappa(cd)-\beta_g(\vr)}{m+1}.
\end{align*}
\why{b}The first average is $\Dkl{\vr}{\vq}$. In the term
containing $\log u(c)$, sum $\ir$ over $d$ to obtain
$\Pr_{\vr}(c)$. The resulting average of the marginal
log ratio is $d_C(\vr)$ by the choice of $u$ in Step~1.
For $\log v(d)$, sum over $c$ to obtain $\Pr_{\vr}(d)$.
This gives $d_D(\vr)$ in the same way.
\why{c}Use $\theta=m/(m+1)$ and collect terms using \eqn{b}.

Although the $b_{cd}$ may sum to less than one, the log-sum
inequality still gives the sign we need.
\begin{align*}
 \sum_{cd:\ir>0}\ir\log\frac{\ir}{b_{cd}}
 &\sgt{d}-\log\sum_{cd:\ir>0}b_{cd}\\
 &\sgt{e}-\log\sum_{cd}b_{cd}\sgt{f}0 .
\end{align*}
\why{d}Apply \cite[Th.~2.32]{yeung08} and use
$\sum_{cd:\ir>0}\ir=1$.
\why{e}Include all nonnegative $b_{cd}$ in the sum.
The negative logarithm is decreasing.
\why{f}Use Step~2.
By (c) the numerator is therefore nonnegative, proving
$\beta_g(\vr)\le\sum_{cd}\ir\kappa(cd)$.
\end{IEEEproof}

\begin{IEEEproof}[Proof of Lemma~\ref{lem:holder}]
We split the integrand into $m+1$ factors. Each of the
first $m$ can be bounded by conditioning on one output,
while the last uses only the joint output law.
We start with strictly positive $u,v$ and take a limit
at the end.

\emph{Step 1. Factor the integrand.}
For the moment let $a_i$ be any strictly positive function
of $x_i$. Introduce
\[
 Z_i=\frac{u(C)v(D)}{\Lambda_i a_i(X_i)}
 \quad(1\le i\le m),\qquad
 Z_0=\frac{\prod_i a_i(X_i)}{\Lambda_0}.
\]
The freedom to choose the $a_i$ will allow us to balance
the bounds on the individual factors. Their product satisfies
\begin{align*}
 \prod_{j=0}^m Z_j
 &\se{a}\frac{[u(C)v(D)]^m}{\Lambda_0\prod_i\Lambda_i}
 \se{b} e^{-\ell}[u(C)v(D)]^m .
\end{align*}
\why{a}The $a_i(X_i)$ in $Z_0$ cancel those in the other factors.
\why{b}Use the definition of $\ell$. Raising the product to
$1/(m+1)$ gives the integrand in \eqn{holder}.

\prfhead{Step 2. Bound a conditional factor}
At each supported $x_i$, division by $\Lambda_i$ cancels the
conditional joint mass. More explicitly,
\begin{align*}
 &\E[u(C)v(D)/\Lambda_i\given X_i=x_i]\\
 &\se{a}\sum_{cd:\Pr(cd\given x_i)>0}u(c)v(d)
                              \Pr(c\given x_i)\Pr(d\given x_i)\\
 &\slt{b}\sum_c u(c)\Pr(c\given x_i)\sum_d v(d)\Pr(d\given x_i)\\
 &\se{c}\E[u(C)\given X_i=x_i]\,\E[v(D)\given X_i=x_i].
\end{align*}
\why{a}In the conditional expectation divide the mass
$\Pr(cd\given x_i)$ by the ratio in \eqn{ratios}.
\why{b}Include the remaining nonnegative terms over all
pairs and factor the double sum.
\why{c}Recognize the two conditional means.
The inequality in (b) allows for pairs missing from the
conditional support.

We want the bound after division by $a_i(x_i)$ to equal
$a_i(x_i)$ itself. Thus choose
\[
 a_i(x_i)=\sqrt{\E[u(C)\given X_i=x_i]\,\E[v(D)\given X_i=x_i]} .
\]
This is positive by the initial assumption on $u,v$. Now
\begin{align*}
 \E[Z_i\given X_i=x_i]
 &\slt{d}a_i(x_i)^2/a_i(x_i)\se{e}a_i(x_i),\\
 \E Z_i&\slt{f}\E a_i(X_i).
\end{align*}
\why{d}Divide the bound in (c) by $a_i(x_i)$.
\why{e}Cancel one factor.
\why{f}Average over $x_i$.

\prfhead{Step 3. Bound the factor using all outputs}
The remaining likelihood ratio cancels the joint mass
of $X$ in exactly the same way.
\begin{align*}
 \E Z_0
 &\se{a}\sum_{x:\Pr(x)>0}\Pr(x)
                    \frac{\prod_i a_i(x_i)}{\Pr(x)/\prod_i\Pr(x_i)}\\
 &\se{b}\sum_{x:\Pr(x)>0}\prod_i\Pr(x_i)a_i(x_i)\\
 &\slt{c}\prod_i\sum_{x_i}\Pr(x_i)a_i(x_i)
 \se{d}\prod_i\E a_i(X_i).
\end{align*}
\why{a}Use the definition of $Z_0$.
\why{b}Cancel $\Pr(x)$ on its support.
\why{c}Include the missing nonnegative terms on the
product of the marginal supports, and factor the sum.
\why{d}Use the marginal expectations.

\prfhead{Step 4. Combine the estimates}
Each mean $\E a_i(X_i)$ will occur twice, once in
Step~2 and once in Step~3. Its square satisfies
\begin{align*}
 (\E a_i(X_i))^2
 &\slt{a}\E\big[\E[u(C)\given X_i]\big]\,
                    \E\big[\E[v(D)\given X_i]\big]\\
 &\se{b}\E u(C)\,\E v(D).
\end{align*}
\why{a}Apply Cauchy--Schwarz to the two square roots in
$a_i(X_i)$.
\why{b}Apply total expectation to each conditional mean.
We can now finish the estimate.
\begin{align*}
 &\E[e^{-\ell/(m+1)}(u(C)v(D))^\theta]\\
 &\quad\se{c}\E\left[\prod_{j=0}^m Z_j^{1/(m+1)}\right]\\
 &\quad\slt{d}\prod_{j=0}^m(\E Z_j)^{1/(m+1)}\\
 &\quad\slt{e}\left(\prod_{i=1}^m(\E a_i(X_i))^2\right)^{1/(m+1)}\\
 &\quad\slt{f}(\E u(C)\,\E v(D))^{m/(m+1)} .
\end{align*}
\why{c}Use Step~1.
\why{d}Apply H\"older to the $m+1$ functions
$Z_j^{1/(m+1)}$ with all exponents equal to $m+1$.
Their reciprocal exponents sum to one.
\why{e}Use Steps~2 and~3.
\why{f}Use (a)--(b) for each of the $m$ factors.
For nonnegative $u,v$ apply the bound to $u+\varepsilon$
and $v+\varepsilon$ and let $\varepsilon\downarrow0$.
Both sides of \eqn{holder} are finite sums or continuous
functions of finite sums, so the limit gives the claim.
\end{IEEEproof}

\prfhead{\pdfbookmark[2]{The four-variable correction}{reading28}%
The four-variable correction}
Set $m=2$, $X_1=A$, $X_2=B$ in \eqn{refined} and use
\eqn{originalsplit}. By \eqn{origJ} the slack in \eqn{zy} is
\begin{align*}
 &K_{\mW}(\vq)-\Delta_g(\vl,\mR)\\
 &\quad\sgt{a}K_{\mW}(\vq)-\sum_{cd}q_{cd}\kappa(cd)\\
 &\quad\se{b}\E\ell+3\sum_{cd}q_{cd}\log\E[e^{-\ell/3}\given CD=cd]
 \sgt{c}0.
\end{align*}
\why{a}Use the first bound in \eqn{refined}.
\why{b}Use $\E\ell=K_{\mW}(\vq)$ and \eqn{local}.
\why{c}Use the second bound in \eqn{refined}.
Thus we can add (b) to the left side of \eqn{zy}.

For a case where this correction is positive, take
$A,C,D$ to be independent fair bits and obtain $B$ by
flipping $A$ independently with probability
$\varepsilon\in(0,1/2)$. The pair $CD$ is independent of
$AB$, and $C$ and $D$ are independent. In \eqn{ratios}
this gives $\Lambda_1=\Lambda_2=1$. Since both outputs are
fair, we have
\[
 \Lambda_0
 \se{a}\frac{\Pr(ab)}{1/4}
 \se{b}\begin{cases}
     2(1-\varepsilon),&a=b,\\
     2\varepsilon,&a\ne b.
 \end{cases}
\]
\why{a}Each marginal mass is $1/2$.
\why{b}The joint mass of a given pair is $(1-\varepsilon)/2$
when the bit is unchanged and $\varepsilon/2$ when it flips.
Both cases occur at every $cd$, so $\ell=\log\Lambda_0$
takes two distinct values there. The strictness assertion
of Theorem~\ref{thm:weighted} applies.

\subsection*{Finite groups}
Let $G_1,\ldots,G_4$ be subgroups of a finite group
$G$ of order $n$. For each nonempty index set $J$, write
$G_J=\bigcap_{j\in J}G_j$ and $n_J=|G_J|$. For example,
$n_{34}=|G_3\cap G_4|$. We recover \cite[Th.~1.2]{np} in the form
\begin{equation}
 n_{34}^3n_{13}^3n_{14}^3n_{23}n_{24}
 \le n_1n_3^2n_4^2n_{12}n_{134}^4n_{234}.
 \el{group}
\end{equation}
\pdfbookmark[2]{Finite groups}{reading29}%
Take $\Xi$ uniform on $G$ and set $X_1=A=\Xi G_1$,
$X_2=B=\Xi G_2$, $C=\Xi G_3$ and $D=\Xi G_4$.
Let $\mathcal E$ and $\mathcal F$ be the sets of values of
$C$ and $D$, respectively, when $\Xi$ ranges over $G_1$.
We need two counts to apply \eqn{holder}.

\begin{lemma}[Coset probabilities and likelihood ratios]\label{lem:cosets}
Every attainable coset tuple indexed by $J$ has
probability $n_J/n$. In particular, the product of the
three ratios of \eqn{ratios} is constant and equals
\[
 \Lambda_0\Lambda_1\Lambda_2
 =\frac{n\,n_{12}n_{134}n_{234}}{n_{13}n_{14}n_{23}n_{24}}.
\]
\end{lemma}

\begin{lemma}[A rectangle of cosets]\label{lem:rectangle}
Under the uniform law on $G$,
\begin{align*}
 \Pr(C\in\mathcal E)&=\frac{n_1n_3}{n\,n_{13}},\qquad
 \Pr(D\in\mathcal F)=\frac{n_1n_4}{n\,n_{14}},\\
 \Pr(C\in\mathcal E,D\in\mathcal F)&\ge\frac{n_1 n_{34}}{n\,n_{134}}.
\end{align*}
\end{lemma}

\begin{IEEEproof}[Proof of \eqn{group}]
Use $u=\chi_{\mathcal E}$ and $v=\chi_{\mathcal F}$ in
\eqn{holder} with $m=2$. The $2/3$ power of the rectangle
indicator is the same indicator. Thus
\[
 \frac{\Pr(C\in\mathcal E,D\in\mathcal F)}
      {(\Lambda_0\Lambda_1\Lambda_2)^{1/3}}
 \slt{a}\big[\Pr(C\in\mathcal E)\Pr(D\in\mathcal F)\big]^{2/3}.
\]
\why{a}Factor out the constant $e^{-\ell/3}$ and take
expectations of the indicators. Cubing gives
\begin{align*}
 &\frac{n_1^3 n_{34}^3}{n^3 n_{134}^3}
 \slt{b}\Pr(C\in\mathcal E,D\in\mathcal F)^3\\
 &\quad\slt{c}\Lambda_0\Lambda_1\Lambda_2
              \Pr(C\in\mathcal E)^2\Pr(D\in\mathcal F)^2\\
 &\quad\se{d}\frac{n\,n_{12}n_{134}n_{234}}{n_{13}n_{14}n_{23}n_{24}}
  \cdot\frac{n_1^4n_3^2n_4^2}{n^4n_{13}^2n_{14}^2}.
\end{align*}
\why{b}Cube the lower bound in Lemma~\ref{lem:rectangle}.
\why{c}Cube (a) and clear the denominator.
\why{d}Use the product in Lemma~\ref{lem:cosets}
and the two marginal probabilities in Lemma~\ref{lem:rectangle}.
Cancel $n_1^3/n^3$ to obtain
\[
 \frac{n_{34}^3}{n_{134}^3}
 \slt{e}\frac{n_1 n_3^2 n_4^2 n_{12}n_{134}n_{234}}
                  {n_{13}^3n_{14}^3n_{23}n_{24}} .
\]
\why{e}Combine the fractions in (d) before cancelling.
Multiply by $n_{134}^3n_{13}^3n_{14}^3n_{23}n_{24}$ to get
\eqn{group}. Every factor is positive since each subgroup
contains the identity.
\end{IEEEproof}

\begin{IEEEproof}[Proof of Lemma~\ref{lem:cosets}]
\emph{Step 1. Count the fibers.}
For $h,h'\in G$ and nonempty $J$,
\begin{align*}
 hG_j=h'G_j\ \text{for all }j\in J
 &\steprel{a}{\iff}h^{-1}h'\in G_J\\
 &\steprel{b}{\iff}h'\in hG_J.
\end{align*}
\why{a}Two left cosets of $G_j$ are equal precisely when
$h^{-1}h'\in G_j$. Intersect these conditions over $J$.
\why{b}Multiply on the left by $h$.
Thus every attainable tuple of cosets indexed by $J$
has $n_J$ preimages and probability $n_J/n$ \cite{chan}.

\prfhead{Step 2. Compute the three ratios}
At each supported outcome and for $i=1,2$, we have
\begin{align*}
 \Pr(cd\given x_i)&\se{a}\frac{n_{i34}/n}{n_i/n}
                      \se{b}\frac{n_{i34}}{n_i},\\
 \Pr(c\given x_i)&\se{c}\frac{n_{i3}}{n_i},\qquad
 \Pr(d\given x_i)\se{d}\frac{n_{i4}}{n_i}.
\end{align*}
\why{a}Use Step~1 with $J=\{i,3,4\}$ and $J=\{i\}$.
\why{b}Cancel $1/n$.
\why{c}Use $J=\{i,3\}$ in the numerator.
\why{d}Use $J=\{i,4\}$ in the numerator.
Substitution in \eqn{ratios} gives
\begin{align*}
 \Lambda_0&\se{e}\frac{n_{12}/n}{(n_1/n)(n_2/n)}
            \se{f}\frac{n\,n_{12}}{n_1n_2},\\
 \Lambda_i&\se{g}\frac{n_{i34}/n_i}{(n_{i3}/n_i)(n_{i4}/n_i)}
            \se{h}\frac{n_i n_{i34}}{n_{i3}n_{i4}}.
\end{align*}
\why{e}Use Step~1 for $AB$, $A$, and $B$.
\why{f}Clear the denominator $n^2$.
\why{g}Use (a)--(d).
\why{h}Clear the denominator $n_i^2$.
Multiply (f) and both instances of (h) to obtain
\[
 \Lambda_0\Lambda_1\Lambda_2
 \se{i}\frac{n\,n_{12}n_{134}n_{234}}{n_{13}n_{14}n_{23}n_{24}}.
\]
\why{i}Cancel $n_1$ and $n_2$.
\end{IEEEproof}

\begin{IEEEproof}[Proof of Lemma~\ref{lem:rectangle}]
Fix $A=G_1$, so $\Xi\in G_1$. Including index $1$ in
the fiber count of Lemma~\ref{lem:cosets} gives sizes
$n_{13},n_{14},n_{134}$ for $C,D,CD$, respectively.
Dividing $n_1$ by these sizes gives $n_1/n_{13}$ values of $C$,
$n_1/n_{14}$ values of $D$, and exactly $n_1/n_{134}$ pairs.

Under the original uniform law on $G$, the rectangle
$\mathcal E\times\mathcal F$ contains these pairs and
possibly others. Hence
\begin{align*}
 &\Pr(C\in\mathcal E)\se{a}\frac{n_1}{n_{13}}\frac{n_3}{n},
 \quad \Pr(D\in\mathcal F)\se{b}\frac{n_1}{n_{14}}\frac{n_4}{n},\\
 &\Pr(C\in\mathcal E,D\in\mathcal F)
 \sgt{c}\frac{n_1}{n_{134}}\frac{n_{34}}{n}.
\end{align*}
\why{a}Each coset in $\mathcal E$ has probability $n_3/n$.
\why{b}Each coset in $\mathcal F$ has probability $n_4/n$.
\why{c}Count only the pairs attained in $G_1$, each with
unconditional probability $n_{34}/n$ by Lemma~\ref{lem:cosets}.
\end{IEEEproof}

\section{Second Variation of Conditional Entropy}\label{sec:variation}
To justify \eqn{condconvex}, we restrict the function to
an arbitrary line segment of joint laws, compute its second
derivative in the interior, and use continuity at the endpoints.
\begin{proposition}[Convexity of negative conditional entropy]\label{prop:variation}
For random variables $U,V$ on finite alphabets, $-H(U\given V)$ is a convex function of the joint distribution of $UV$.
\end{proposition}
\begin{IEEEproof}
Let $\Pr_0,\Pr_1$ be arbitrary joint laws of $UV$ on the same alphabets. For $0\le\tau\le1$, set
\[
 \Pr_\tau(uv)=(1-\tau)\Pr_0(uv)+\tau\Pr_1(uv).
\]
Write $H_\tau$ for entropy under $\Pr_\tau$. By the definition of convexity, it suffices to show that $-H_\tau(U\given V)$ is convex in $\tau$ along every such segment.

Write $z_{vu}=\Pr_\tau(U=u,V=v)$ and $z_v=\sum_u z_{vu}$. These probabilities are affine in $\tau$. On the open segment each is positive or identically zero. Omit identically zero entries and rows. Then
\begin{align*}
 -H_\tau(U\given V)
 &\se{a}\sum_{v,u}z_{vu}\log\frac{z_{vu}}{z_v}\\
 &\se{b}\sum_{v,u}z_{vu}\log z_{vu}-\sum_v z_v\log z_v .
\end{align*}
\why{a}Use the definition of conditional entropy.
\why{b}Split the logarithm and sum over $u$ in the second term.
With dots denoting derivatives in $\tau$, we obtain
\begin{equation}
\begin{aligned}
 &\frac{d^2}{d\tau^2}\big[-H_\tau(U\given V)\big]\\
 &\quad\se{c}\sum_{v,u}\frac{\dot z_{vu}^{\,2}}{z_{vu}}
              -\sum_v\frac{\dot z_v^{\,2}}{z_v}\\
 &\quad\se{d}\sum_{v,u}z_{vu}
 \left(\frac{\dot z_{vu}}{z_{vu}}-\frac{\dot z_v}{z_v}\right)^2
 \sgt{e}0 .
\end{aligned}\el{variance}
\end{equation}
\why{c}For positive affine $z$, the second derivative of $z\log z$ is $\dot z^2/z$.
\why{d}Expand the square. For each $v$ the cross term sums to $-2\dot z_v^2/z_v$ and the last term to $\dot z_v^2/z_v$, since $\sum_u\dot z_{vu}=\dot z_v$.
\why{e}All retained weights are positive.
Continuity of $z\log z$ at zero in (b) extends convexity to the endpoints. Hence
\[
 -H_\tau(U\given V)\slt{f}-(1-\tau)H_0(U\given V)-\tau H_1(U\given V).
\]
\why{f}Apply convexity in $\tau$ between $0$ and $1$. Since $\Pr_0,\Pr_1$ were arbitrary, this is convexity in the joint distribution.
\end{IEEEproof}

\prfhead{Equality in \eqn{variance}}
The second derivative vanishes at an interior point precisely when $\dot z_{vu}z_v-z_{vu}\dot z_v=0$ for every retained entry. This expression is constant in $\tau$ because $z_{vu}$ and $z_v$ are affine. By the quotient rule, it vanishes precisely when $z_{vu}/z_v$ is constant throughout the open segment. Omitted entries in a positive row have conditional probability zero throughout.

\section*{Acknowledgment}
OpenAI's Codex was used to develop and check the derivations,
search the literature, perform numerical consistency checks, and
draft and typeset the manuscript.

\end{document}